\documentclass[aps,reprint,amsmath,amssymb,prl,superscriptaddress,floatfix,longbibliography]{revtex4-2}
\pdfoutput=1
\PassOptionsToPackage{hyphens}{url}
\usepackage[usenames,dvipsnames]{xcolor}
\usepackage{graphicx}
\usepackage{times}
\usepackage{dcolumn}
\usepackage{bm}
\usepackage[ colorlinks = true,
             linkcolor = violet,
             urlcolor  = violet,
             citecolor = ForestGreen,
             anchorcolor = ForestGreen,
]{hyperref}
\usepackage{amsmath,amssymb,amsthm,mathtools,mathrsfs}
\allowdisplaybreaks
\usepackage{pifont}
\usepackage{bbm}
\usepackage{physics}
\definecolor{stblue}{RGB}{0,92,138}
\definecolor{stgray}{RGB}{94,103,112}
\usepackage{dsfont}
\usepackage{enumerate}
\usepackage[skins,breakable]{tcolorbox}

\makeatletter
\renewcommand*\env@matrix[1][\arraystretch]{%
  \edef\arraystretch{#1}%
  \hskip -\arraycolsep
  \let\@ifnextchar\new@ifnextchar
  \array{*\c@MaxMatrixCols c}}
\makeatother

\theoremstyle{plain}

\theoremstyle{definition}
\newtheorem{theorem}{Theorem}
\newtheorem{lemma}{Lemma}
\newtheorem{proposition}{Proposition}

\newtheorem{definition}{Definition}

\newtheorem{example}{Example}

\newcommand{\EMname}{Appendix}
\newcommand{\EMref}[1]{\hyperref[#1]{\EMname}}
\newcommand{\SMref}[1]{\hyperref[#1]{SM Sec.~\ref*{#1}}}

\newcommand{\mcal}[1]{\mathcal{#1}}

\newcommand{\mds}[1]{\mathds{#1}}

\newcommand{\jami}{Jamio{\l}kowski }
\newcommand{\swap}{\text{SWAP}}
\newcommand{\T}{\mathsf{T}} %

\newcommand{\id}{\mathrm{id}}

\newcommand{\cD}{\mathcal{D}}
\newcommand{\cE}{\mathcal{E}}
\newcommand{\cF}{\mathcal{F}}

\newcommand{\cI}{\mathcal{I}}

\newcommand{\cM}{\mathcal{M}}
\newcommand{\cN}{\mathcal{N}}

\newcommand{\cU}{\mathcal{U}}
\newcommand{\cV}{\mathcal{V}}
\newcommand{\cW}{\mathcal{W}}

\newcommand{\bC}{\mathbb{C}}

\newcommand{\bQ}{\mathbb{Q}}

\newcommand{\loc}{\text{loc}}

\DeclareMathAlphabet{\mathpzc}{OT1}{pzc}{m}{it}
\DeclareFontFamily{OT1}{pzc}{}
\DeclareFontShape{OT1}{pzc}{m}{it}{ <-> s*[1.2] pzcmi7t }{}
\DeclareMathAlphabet{\mathpzc}{OT1}{pzc}{m}{it}
\newcommand{\Alg}[1]{\mathpzc{#1}}

\newlength{\faqhang}
\newcommand{\faqbadge}[1]{\raisebox{-5.86789pt}{%
    \includegraphics[page=#1]{figures/faq-badges.pdf}}}
\newcommand{\faqQ}{\faqbadge{\thetcbcounter}}
\newtcolorbox{faqnote}{enhanced,sharp corners,boxrule=0pt,frame hidden,
    colback=stblue!8,left=7pt,right=7pt,top=4pt,bottom=4pt,
    before skip=4pt plus 2pt,after skip=4pt plus 2pt,
    before upper={\noindent\faqbadge{18}\hspace{0.6em}}}
\tcbset{cartoon/.style={sidebyside,sidebyside align=center seam,
    sidebyside gap=5mm,righthand width=#1,lower separated=false,
    halign lower=flush center}}
\newtcolorbox[auto counter]{faq}[2][]{enhanced,breakable,arc=3.5pt,boxrule=0.5pt,titlerule=0.4pt,
    colframe=stgray!55,colback=white,colbacktitle=stblue!8,coltitle=black,
    fonttitle=\bfseries,left=7pt,right=7pt,top=5pt,bottom=5pt,
    toptitle=3.5pt,bottomtitle=3.5pt,
    before skip=9pt plus 2pt,after skip=9pt plus 2pt,
    before upper={\setlength{\parindent}{1em}\widowpenalty=10000
        \clubpenalty=10000 \noindent},
    title={\settowidth{\faqhang}{\faqQ\hspace{0.45em}}%
        \ifdim\faqhang<2.35em\setlength{\faqhang}{2.35em}\fi
        \hangindent=\faqhang\hangafter=1\relax
        \makebox[\faqhang][l]{\faqQ}#2},#1}
\newcommand{\faqcartoon}[2][]{\resizebox{\linewidth}{!}{#2}%
    \if\relax\detokenize{#1}\relax\else\par\vspace{3pt}%
    {\footnotesize\itshape\color{stgray!85!black}#1\par}\fi}
\newsavebox{\faqsidebox}
\newcount\faqsidelines
\newcount\faqsidecount
\NewDocumentCommand{\faqbeside}{smmm}{\par\begingroup
    \sbox\faqsidebox{\begin{minipage}[t]{#2}\vspace{0pt}%
        \centering#4\end{minipage}}%
    \faqsidelines=\numexpr(\dimexpr\ht\faqsidebox+\dp\faqsidebox+6pt\relax
        +\baselineskip/2-1)/\baselineskip\relax
    \def\faqsidepens{}\faqsidecount=1
    \loop\ifnum\faqsidecount<\faqsidelines
        \edef\faqsidepens{\faqsidepens 10000 }\advance\faqsidecount 1 \repeat
    \interlinepenalties=\faqsidelines \faqsidepens 0
    \hangindent=-\dimexpr#2+5mm\relax \hangafter=-\faqsidelines
    \IfBooleanTF{#1}{\noindent\def\faqsideshift{0pt}}
        {\indent\def\faqsideshift{\parindent}}%
    \makebox[0pt][l]{\hspace*{\dimexpr\linewidth-#2-\faqsideshift\relax}%
        \smash{\raisebox{\fontcharht\font`X}{\usebox\faqsidebox}}}%
    \ignorespaces#3\par
    \ifnum\prevgraf<\faqsidelines
        \nobreak\vskip\dimexpr\baselineskip*\numexpr\faqsidelines-\prevgraf\relax\relax
        \penalty0
    \fi\endgroup}

\newcommand{\sectiongraphic}[1]{\par\nobreak
    {\centering#1\par}\nobreak\medskip}

\def\B{\Alg{B}}

\def\E{\mathcal{E}}
\def\H{\mathcal{H}}

\begin{document}

\title{Testing temporal order, memory, and entanglement with quantum states over spacetime}
\author{Seok Hyung Lie}
\email{seokhyung@unist.ac.kr}
\affiliation{
 Department of Physics, Ulsan National Institute of Science and Technology (UNIST), Ulsan 44919, Republic of Korea
}

\begin{abstract}
A quantum state over spacetime extends the density operator from coexisting systems to quantum systems localized anywhere in spacetime, called events, as an operator on their joint Hilbert space determined by interferometry. Without assuming a causal relation between two events, we characterize when their spacetime state admits a realization in a specified temporal order. When non-Markovian memory is allowed, such a realization exists precisely when a matrix convex-linear in the state is positive semidefinite, and its factorization yields a compatible evolution. A two-qubit family with a single varying coherence separates spacetime states by causal structure. Successive thresholds rule out a fixed order with classical memory, any fixed order, any mixture of orders, and any process matrix, yet tests assisted by shared entanglement still give valid probabilities just beyond the last. We extend ordinary separability to general spacetime states as well and show that even a classical system can be temporally entangled with the quantum system whose measurement outcome it records. Finally, we prove a spacetime monogamy relation for three events of equal dimension. If two pure maximally entangled marginals share an event, the remaining marginal is a mixture of a unitary evolution and its reverse, even when the three events have no common causal realization.
\end{abstract}

\maketitle
A joint probability distribution describes the correlations of two classical variables before one asks whether either variable influenced the other. In quantum mechanics, however, the description usually starts with that choice. Two coexisting systems have a joint density operator, while successive observations of a system are described by an initial state and a channel. When the causal relation is unknown, what can the observed correlations themselves tell us about how they could have arisen?

These correlations can be described by an operator on the Hilbert spaces of the observed systems themselves, just as those of coexisting systems are described by a density operator. Quantum states over time (QSOTs) \cite{Leifer2006QuantumDynamicsConditionalProbability,LeiferSpekkens2013CausallyNeutral,HorsmanEtAl2017StateOverTime,FullwoodParzygnat2022OnQSOT,LieNg2024QSOTUnique,LieFullwood2025MultipartiteQSOT} and pseudo-density operators \cite{FitzsimonsJonesVedral2015PDM,ZhaoEtAl2018GeometrySpaceTime,Fullwood2025QuantumDynamicsPDM,LiuQiuDahlstenVedral2025LightTouch} are operators of this kind, with related approaches in consistent histories and multiple-time states \cite{Griffiths1984ConsistentHistories,AharonovBergmannLebowitz1964TimeSymmetry,AharonovEtAl2009MultipleTimeStates}. Quantum combs, process tensors, and process matrices instead describe how an experiment responds to local interventions \cite{ChiribellaDArianoPerinotti2008Supermaps,ChiribellaDArianoPerinotti2009QuantumNetworks,OreshkovCostaBrukner2012NoCausalOrder,OreshkovGiarmatzi2016CausalProcesses,PollockEtAl2018NonMarkovian,MilzModi2021QuantumStochasticProcesses}, and superdensity and doubled density operators likewise encode correlations in the space of operations at the events \cite{CotlerEtAl2018Superdensity,JiaKaszlikowski2024DoubledDensity}. Mappings between these descriptions identify which correlations can be recovered from the more detailed intervention statistics \cite{FullwoodParzygnat2024OperatorRepresentation,SongEtAl2024CausalClassification,JiaSongKaszlikowski2023SpaceTimeMarginal,LiuEtAl2024Unification}.

\begin{figure}[t]
    \centering
    \includegraphics{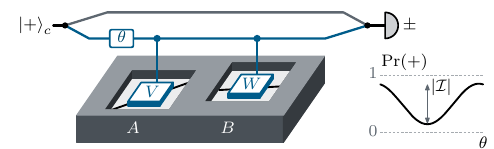}
    \caption{Interferometric probing of a quantum process.
    The probe arm (blue) of a control in $\ket{+}_c$ acquires a phase $\theta$
    and applies the local unitaries $V$ at $A$ and $W$ at $B$. The reference
    arm (gray) leaves both events undisturbed.
    The box conceals how the events are connected, leaving their causal
    relation unspecified.
    Measuring the control in the $\ket{\pm}$ basis gives a fringe whose
    visibility and phase offset are the modulus and argument of
    Eq.~\eqref{eqn:interference_term}.
    Varying $V$ and $W$ determines the spacetime state $\rho_{AB}$.}
    \label{fig:interferometric-process-layers}
\end{figure}

To describe events whose causal relation is unknown, a state must be measurable without first deciding which event precedes the other. Interferometry provides such a measurement (Fig.~\ref{fig:interferometric-process-layers}). Its fringes determine a single operator on the joint Hilbert space of the events, their quantum state over spacetime~\cite{LieKwon2025Interferometry}, or spacetime state~\cite{DiazMateraRossignoli2025PathIntegrals,DiazRossignoli2026SpacetimeQM}, which is the ordinary density operator when the events coexist and need not be Hermitian when one follows the other. Once the state is known, we can test a proposed temporal order. In particular, an environment that retains information about the preparation can affect a later observation even when the observed input state is fixed. We determine which states admit a given temporal order when such non-Markovian memory is allowed, and which require it in every realization of that order. A two-qubit family with a single varying coherence then separates, at exact thresholds, states admitting a fixed order with classical memory, a fixed order, a mixture of orders, and a process matrix, and those valid under tests assisted by shared entanglement.

Extending separability to spacetime states lets us ask whether local preparations coordinated by shared randomness can reproduce the observed correlations. A classical measurement record already gives an example of temporal entanglement that can be detected in a single interference fringe. For three events, entanglement constrains the allowed marginals. If the marginal of one event with each of the other two is pure and maximally entangled, we determine the exact family of states allowed for the remaining pair, even when the full state admits no mixture of definite temporal orders.
\paragraph{States of events in spacetime---}
We study finite-dimensional quantum systems localized in spacetime, which we call \emph{events}. For example, the input $A$ and output $B$ of a channel $\E:A\to B$ are distinct events with their own Hilbert spaces. When continuity between events is clear, we may reuse a system label \footnote{An event is a relative notion, like a step in a protocol, rather than a fixed point in spacetime: the event `collision of electron $e$ and positron $p$' may occur at a different time and place in every run of the experiment.}. See the \EMref{EM:tensor_convention} for our convention for tensor products.

How can the same probe measure spatial and temporal correlations? For a single system in state $\rho$, coherently applying $V$ in one arm of an interferometer gives an \emph{interference term} $\Tr[V\rho]$, which determines $\rho$ as $V$ varies. For two events the control selects between leaving both events undisturbed and applying $V$ at $A$ and $W$ at $B$ (Fig.~\ref{fig:interferometric-process-layers}). The control can be distributed across the events or encounter them in an unspecified order. In either case the two arms are brought together in the common future of $A$ and $B$, where the control is measured in the $\ket{\pm}$ basis. The probabilities depend on the complex interference term
\begin{equation}\label{eqn:interference_term}
\cI_{\rho}(V,W)=\Tr\!\big[(V\otimes W)\rho_{AB}\big]
\end{equation}
for an operator $\rho_{AB}$ on $AB$~\cite{LieKwon2025Interferometry}. Varying the phase $\theta$ of the probe arm relative to the reference arm gives the interference fringe $\Pr(\pm)=(1\pm\Re[e^{i\theta}\cI_\rho(V,W)])/2$. At $\theta=0$ and $\theta=-\pi/2$, the difference $\Pr(+)-\Pr(-)$ gives the real and imaginary parts of $\cI_\rho(V,W)$, respectively. Since products of local unitaries span the operators on $AB$, repeating these measurements for a basis of such products determines $\rho_{AB}$ and hence the correlator $\Tr[(X\otimes Y)\rho_{AB}]$ for arbitrary local operators $X$ and $Y$. Valid probabilities at every phase require $|\cI_\rho(V,W)|\leq1$, while at $\theta=0$ setting both unitaries to the identity makes the two arms coincide and fixes $\Tr\rho_{AB}=1$.

\begin{definition} \label{def:interfero_state}~\cite{LieKwon2025Interferometry}
    A bipartite operator $\rho_{AB}$ is a quantum state over spacetime, or \emph{spacetime state} for short, on events $A$ and $B$ if $\Tr \rho_{AB}=1$ and $|\cI_\rho(V,W)|\leq 1$ in Eq.~\eqref{eqn:interference_term} for all unitary operators $V$ on $A$ and $W$ on $B$.
\end{definition}
Probing either event alone yields a marginal state as an ordinary density operator. Indeed, setting $W=\mds{1}_B$ bounds the trace norm $\norm{\rho_A}_1=\max_V|\Tr[V\rho_A]|$ by one. Since $\Tr\rho_A=1$, this is possible only if $\rho_A$ is positive, and the same argument applies at $B$. For the joint state, however, the probes test only products of local unitaries, so $\rho_{AB}$ itself can be non-Hermitian. Section~\ref{SM:localized_norm} of the Supplemental Material (SM) gives a norm characterization of this convex set, denoted by $\mathfrak S(AB)$.

Suppose $A$ precedes $B$, with input $\rho_A$ and channel $\cE:A\to B$. Applying $V$ in one arm gives the off-diagonal control block $V\rho_A/2$. The channel then carries this coherence to $B$, where inserting $W$ gives $\cI_\rho(V,W)=\Tr[W\cE(V\rho_A)]$. For the identity channel and Hermitian unitaries $V$ and $W$, for example, the imaginary part of $\cI_\rho(V,W)$ is the expectation of $[W,V]/(2i)$ in $\rho_A$.

The operator that gives these ordered correlators in Eq.~\eqref{eqn:interference_term} is the \emph{left product} $\cE\star_L\rho_A=(\rho_A\otimes\mds{1}_B)J[\cE]$ \cite{LieNg2024QSOTUnique,LieKwon2025Interferometry}. Here $J[\cE]:=\sum_{i,j}\dyad{i}{j}_A\otimes\cE(\dyad{j}{i})_B$ is the \jami operator \cite{Jamiolkowski1972LinearTransformations,Choi1975CompletelyPositive}, and the two marginals are the input $\rho_A$ and the output $\cE(\rho_A)$. Time-symmetrized products describe related probes, including the sequential measurements used in temporal compatibility tests \cite{SongParzygnat2025BipartiteCausalExplanation}. The products and their conventions are given in the \EMref{EM:QSOT_products}.

An environment initially independent of the input can be absorbed into the channel $\cE$ (\EMref{EM:QSOT_products}). By contrast, a hidden classical label $i$ selecting both the preparation $\rho_A^{(i)}$ and the subsequent channel $\cE_i$ is a simple source of non-Markovian memory~\cite{LieKwon2025Interferometry,PollockEtAl2018NonMarkovian}. The interference term then averages $\Tr[W\cE_i(V\rho_A^{(i)})]$ over $i$, whereas averaging states and channels separately would pair preparations with channels that never followed them. More generally, allowing the environment to be initially correlated with the system includes quantum as well as classical memory.

\begin{definition} \label{def:directed_qsot}
A bipartite operator $\rho_{AB}$ is an $A\to B$ spacetime state on events $A$ and $B$ if there exist a density operator $\varrho_{AE_A}$ and a quantum channel $\mathcal{N}:AE_A \to BE_B$ such that $\rho_{AB}=\Tr_{E_AE_B}[\mathcal{N}\star_L \varrho]$ for some environment systems $E_A$ and $E_B$.
\end{definition}

The $A\to B$ states form a convex set because the environment can store the label of an ensemble of dynamics. We call a state \emph{directed} if it admits at least one of the two orders and \emph{bidirected} ($A\rightleftarrows B$) if it admits both. A further possibility is classical uncertainty about the order.

\begin{definition} \label{def:causal_states}
A bipartite operator $\rho_{AB}$ is a \emph{causal spacetime state} or a \emph{quantum state over time} on $AB$ if it can be expressed as a convex sum of $A\to B$ and $B\to A$ spacetime states.
\end{definition}

We speak of a state over time when the events are timelike separated~\cite{LieKwon2025Interferometry}, as for the QSOTs of earlier work (\EMref{EM:QSOT_products}). We write $\mathfrak C(AB)$ for the causal states and call a spacetime state outside $\mathfrak C(AB)$ \emph{acausal}. Note that every ordinary density operator is bidirected because either share of a spatial state can be held for the later event (\EMref{EM:common_past}).

\paragraph{Temporal direction and reconstruction---}
Positivity characterizes the states of two coexisting systems at unit trace, irrespective of their preparation. Is there a comparable characterization of the states that can arise from an evolution from $A$ to $B$? Such a characterization has been sought since the introduction of pseudo-density operators~\cite{FitzsimonsJonesVedral2015PDM,SongEtAl2024CausalClassification,LiuQiuDahlstenVedral2025LightTouch,SongParzygnat2025BipartiteCausalExplanation}. For spacetime states, the question was answered for the cases where the environment was initially independent of $A$~\cite{LieKwon2025Interferometry,Sheng2026NoCommonProcess}. If $\rho_A$ has full rank, the data fix the Choi matrix of any candidate channel on the system alone,
\begin{equation}\label{eqn:uncorrelated_choi}
    C_\rho=\big[(\rho_A^{-1}\otimes\mds{1}_B)\rho_{AB}\big]^{\T_A},
\end{equation}
where $\T_A$ denotes partial transposition on $A$. Since $\Tr_B C_\rho=\mds{1}_A$ follows from the input marginal, an initially uncorrelated realization exists precisely when $C_\rho\geq O$. For an input of lower rank one checks whether the undetermined entries can be chosen to give a physical channel (\SMref{SM:memory_compatibility}). Hence, failure of either test certifies that every realization in the specified direction requires initial system--environment correlations, but leaves open whether one exists.

Lie and Kwon posed this question for an input that may already be correlated with its environment~\cite{LieKwon2025Interferometry}. It amounts to testing compatibility with an ordered quantum comb that reproduces the given state~\cite{GoswamiBarvarBera2026MultiTimeStates}. An ordered comb specifies the response to arbitrary interventions at the events, so the search over combs ranges over responses left undetermined by the interferometric data. For two events, however, Theorem~\ref{thm:directed_QSOT_charac} tests compatibility with the proposed order directly from those data. It requires positivity of one block matrix whose diagonal blocks contain the marginals and whose off-diagonal blocks encode the measured correlators through the \emph{reshuffling} $\rho^R_{AB}:B'B\to A'A$~\cite{SudarshanMathewsRau1961StochasticDynamics,ZyczkowskiBengtsson2004Duality,BengtssonZyczkowski2017Geometry,ChenWu2003Realignment,Rudolph2005CrossNorm} of $\rho_{AB}$, illustrated in Fig.~\ref{fig:reshuffling} (\EMref{EM:reshuffling}). Here, we group the two $A$ indices of $\rho_{AB}$ into a row index and the two $B$ indices into a column index, with $A',B'$ copies in the chosen bases.
\begin{theorem} \label{thm:directed_QSOT_charac}
A bipartite operator $\rho_{AB}$ is an $A\to B$ spacetime state if and only if its marginals $\rho_A$ and $\rho_B$ are density operators and
\begin{equation} \label{eqn:block_positivity}
\begin{pmatrix}
    \rho_{A'} \otimes \mathds{1}_{A} & \rho^R_{AB} \\
    \rho^{R\dag}_{AB} & \rho_{B'} \otimes \mathds{1}_{B}
\end{pmatrix} \geq O.
\end{equation}
\end{theorem}
It is remarkable that Eq.~\eqref{eqn:block_positivity} tests positivity of a matrix convex-linear in the state, much as one tests positivity of an ordinary density operator. Thus, a negative eigenvalue rules out the proposed direction for every channel and every initial environment, which applies even when a marginal is singular. Moreover, a direct factorization of the given spacetime state gives a compatible evolution. Indeed, Eq.~\eqref{eqn:block_positivity} is equivalent to
\begin{equation} \label{eqn:contraction_cond}
    \rho_{AB}^R = (\rho_{A'}^{1/2} \otimes \mds{1}_A) K (\rho_{B'}^{1/2} \otimes \mds{1}_B),
\end{equation}
with $\norm{K}_\infty\leq1$. Inverting the marginal square roots on their supports gives $K$, and a unitary dilation of $K^{\T}$ acting on the canonical purification of $\rho_A$ then realizes the state in Definition~\ref{def:directed_qsot} (\SMref{SM:directed_charac_proof}). For equal local dimensions $d$, environments of dimension $2d$ suffice. Testing the block matrix of Eq.~\eqref{eqn:block_positivity}, of order $2d^2$, and reconstructing the unitary take $O(d^6)$ arithmetic operations in total. By contrast, the comb search runs over matrices of order $d^3$, where one dense diagonalization already takes $O(d^9)$ operations (\SMref{SM:reconstruction_cost}). For a mixture of orders, this convex-linearity gives a semidefinite program that splits the state into two weighted components passing the respective directional tests [Eq.~\eqref{eqn:causal_completion_sdp} of the SM].

\paragraph{Causal compatibility and process shadows---}%
However, there are more quantum processes beyond ordered dynamics with memory~\cite{OreshkovCostaBrukner2012NoCausalOrder}.
Which states can arise when the interferometer probes such an underlying quantum process? A process matrix assigns probabilities to the outcomes of arbitrary local quantum instruments~\cite{OreshkovCostaBrukner2012NoCausalOrder}. Restricting those statistics to the interferometric measurements of Eq.~\eqref{eqn:interference_term} gives a spacetime state, the \emph{shadow} of the process~\cite{LieKwon2025Interferometry}. The shadow is a linear projection of the process matrix that governs the first-order response of the process to any coherently weak disturbance of the events. A weak measurement reads it only after neglecting higher orders, whereas the interferometer measures it exactly, by an operation that is implemented deterministically (\SMref{SM:shadow_map}).

A process with $A$ before $B$ admits a realization by an initial state and a channel with memory, precisely the resources in Definition~\ref{def:directed_qsot}. Conversely, every such realization defines an ordered process. The causal states are therefore exactly the shadows of \emph{causally separable} processes, those admitting a mixture of definite orders (\SMref{SM:ordered_shadows}).

\begin{figure}[tbp]
    \centering
    \includegraphics{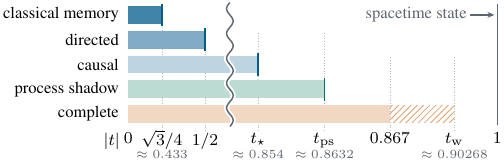}\hspace*{2.25pt}
    \caption{The family~\eqref{eqn:t_family} separates directed states with classical memory, directed states, causal states, process shadows, complete states, and spacetime states along a schematic $|t|$ axis, broken at the wavy line and magnified to its right. Solid fill denotes proven membership and blank space on the right denotes proven exclusion. The first four boundaries are exact. The hatched interval contains the completeness boundary. Completeness holds through $|t|=0.867$ and fails for $|t|>t_{\rm w}$.}
    \label{fig:state-classification}
\end{figure}

To distinguish the roles of environmental memory, temporal order, and compatibility with a process matrix, as Werner states do for entanglement and Bell nonlocality~\cite{Werner1989EPRHiddenVariable}, we construct a family of two-qubit spacetime states in which just one coherence varies (Fig.~\ref{fig:state-classification}),
\begin{equation} \label{eqn:t_family}
    \zeta_{AB}^{(t)} = \frac{\mds{1}_{AB}}{4} + t\dyad{01}{10}_{AB},
\end{equation}
for $-1\leq t\leq1$ (\SMref{SM:acausal_example}). Both marginals stay maximally mixed, and applying the Pauli bit flip $X$ at each event reads out $t$ directly, $\cI_{\zeta^{(t)}}(X,X)=t$. For $0<|t|\leq1/2$ the state admits either temporal direction (\EMref{EM:bidirected_neutral}). With a maximally mixed input, however, any channel acting on the system alone gives a Hermitian spacetime state. The non-Hermitian coherence in Eq.~\eqref{eqn:t_family} thus certifies non-Markovian memory in every realization with either fixed order throughout this interval. Classical memory suffices only up to $|t|=\sqrt{3}/4$, beyond which the environment must be entangled with the input (\SMref{SM:memoryless_mixtures}). Some $|t|$ larger than $1/2$ are compatible with a mixture of the two orders, and we can determine exactly when that explanation fails.
\begin{example} \label{ex:acausal_state}
    Let $t_\star:=(2+\sqrt{2})/4$. The state $\zeta^{(t)}_{AB}$ is causal if and only if $|t|\leq t_\star$, and is acausal for $t_\star<|t|\leq 1$.
\end{example}
Every causal state obeys an inequality giving $|t|\leq t_\star$, and at $|t|=t_\star$ the state is a mixture of $A\to B$ and $B\to A$ states (\SMref{SM:acausal_example}). Process shadows extend beyond $t_\star$. The state $\zeta^{(t)}$ has a process extension if and only if $|t|\leq t_{\rm ps}\simeq0.86320065$, an algebraic number with no expression in radicals (Fig.~\ref{fig:state-classification}, \SMref{SM:acausal_shadow}). An acausal shadow certifies causal nonseparability of its process. However, the converse fails. The Oreshkov--Costa--Brukner process violates a causal inequality~\cite{OreshkovCostaBrukner2012NoCausalOrder}, yet its shadow is bidirected, so that its interferometric probabilities can all be reproduced with either event first (\SMref{SM:shadow_map}).

A process matrix is characterized by assigning valid probabilities to all local instruments, even those assisted by shared entanglement~\cite{OreshkovCostaBrukner2012NoCausalOrder}. Let the laboratories share an ancilla $\eta_{X_AX_B}$ prepared independently of $AB$. Each probes its event and its share with a joint unitary. We call $\rho_{AB}$ \emph{complete} if $\rho_{AB}\otimes\eta_{X_AX_B}$ remains a spacetime state on $AX_A$ and $BX_B$ for every such $\eta$ of arbitrary dimension. Every process shadow is complete because the probes and the ancilla define an experiment on its process. Does every complete state admit a process matrix extension?

At $|t|=0.867$, beyond the shadow boundary $t_{\rm ps}$, a sum-of-squares identity still yields legitimate interferometric outcome probabilities for every shared ancilla and every pair of local unitaries (\SMref{SM:shadow_separation}). This gives a complete spacetime state with no process matrix extension. Completeness tests the state against channels on $AB$ obtained by discarding the shared ancilla after the local unitaries. These channels cannot signal between the laboratories. A process shadow, however, must pass the same test for every no-signaling channel (\SMref{SM:ns_test}), including those that admit no such local implementation~\cite{BeckmanEtAl2001CausalLocalizable}.

For sufficiently large $|t|$, even completeness fails. At the endpoint $t=1$, the fringe for the two bit flips has unit visibility. With the ancillary pair $(9\ket{00}+4\ket{11})/\sqrt{97}$, the joint unitaries in \SMref{SM:shared_ancillas} give the interference term $104/97$. At zero relative phase this predicts the unphysical probability $\Pr(-)=-7/194$. In fact, optimizing this two-qubit test excludes completeness for $|t|>t_{\rm w}$, with $t_{\rm w}\simeq0.902680$ (\SMref{SM:shared_ancillas}).

\paragraph{Temporal entanglement---}
Consider a source in the common past of Alice's event $A$ and Bob's event $B$. It draws a classical label and, conditional on its value, independently prepares one carrier for Alice and another for Bob. Regardless of the causal relation of Alice and Bob, one should expect that for each draw the interference term factors into the two local terms (\EMref{EM:common_past}). Thus, we call a spacetime state $\rho_{AB}$ \emph{separable} if such a preparation can reproduce its correlations. Equivalently, there must exist probabilities $p_i$ and density operators $\rho_A^{(i)},\sigma_B^{(i)}$ such that
\begin{equation} \label{eqn:separable}
    \rho_{AB}=\sum_i p_i \rho^{(i)}_A\otimes\sigma^{(i)}_B,
\end{equation}
and we call the state \emph{entangled} if no such decomposition exists. Temporal entanglement has been studied for Hermitian pseudo-density operators~\cite{MarlettoEtAl2019OpenTimelikeCurves,MarlettoEtAl2021TemporalTeleportation,DiPietraEtAl2025TemporalEntanglementWitnesses,StamatovaVedral2025ComplexHeatCapacity}, where Eq.~\eqref{eqn:separable} also defines temporal separability~\cite{KuEtAl2018HierarchyTemporal,ComarEtAl2026SpatiotemporalBornRule}, and through entropic measures of non-Hermitian operators~\cite{MilekhinAdamskaPreskill2025EntanglementInTime,Guo2026SpacetimeDensityMatrix}.

Since every preparation in Eq.~\eqref{eqn:separable} gives a positive operator, a non-positive or non-Hermitian state over time immediately implies entanglement even when one of the two events is classical. For example, prepare a qubit $A$ in the equal superposition $\ket{+}_A=(\ket{0}_A+\ket{1}_A)/\sqrt{2}$, measure it in the computational basis, and record the result in a classical system $B$. This process can be represented as $\cD\star_L\dyad{+}$ with a dephasing channel $\cD(M):=\sum_{i=0}^1 \dyad{i}M\dyad{i}$ from $A$ to $B$. Each value $x$ of the record labels a diagonal block at $B$, with operator $\dyad{+}\dyad{x}$ on $A$ (\SMref{SM:classical_systems}). Since the input and measurement projectors do not commute, the joint state is non-Hermitian even though the record is classical.

This measurement breaks entanglement between its output and any external reference. Temporal separability instead asks whether a shared classical label could reproduce the correlations between the input before measurement and the later record. A single interference fringe rules out that explanation. Indeed, for $\rho_{AB}=\cD\star_L\dyad{+}$ and Pauli operators $Y$ and $Z$,
\begin{equation}\label{eqn:classical_record_witness}
    \Tr[(Y_A\otimes Z_B)\rho_{AB}]=-i.
\end{equation}
The same correlator is real for every separable state, since each term in Eq.~\eqref{eqn:separable} gives a product of real expectation values. At relative phase $\theta=\pi/2$ a separable state therefore gives the two signs with equal probability, whereas Eq.~\eqref{eqn:classical_record_witness} gives the plus sign with certainty. Dephasing the input before the $Y_A$ insertion restores the balanced fringe and leaves the record probabilities unchanged. The interference thus reveals coherence at the earlier event through a record-dependent phase $Z_B$, acquired by the probe arm without any superposition of records (\SMref{SM:classical_probe}). More generally, every entangled spacetime state admits a witness, extending the usual separation criterion to non-Hermitian states (\SMref{SM:classical_record}).

\begin{figure}[tbp]
    \centering
    \includegraphics{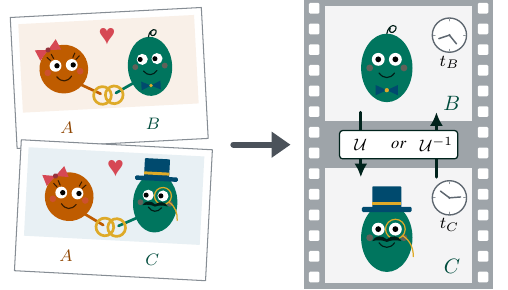}%
    \caption{Spacetime monogamy. The photographs depict pure maximally entangled $AB$ and $AC$ marginals of an arbitrary spacetime state $\rho_{ABC}$. They constrain the temporal relation between $B$ and $C$ while leaving their order open. The $BC$ correlations admit a mixture of the two readings of the film, from $B$ to $C$ under $\cU$ and from $C$ to $B$ under $\cU^{-1}$ (Theorem~\ref{thm:monogamy}).}
    \label{fig:spacetime-monogamy}
\end{figure}

\paragraph{Spacetime entanglement monogamy---}%
In space, pure maximal entanglement of $A$ with $B$ precludes maximal entanglement of $A$ with $C$ \cite{CoffmanKunduWootters2000DistributedEntanglement}. Monogamy inequalities for temporal correlations have also been derived for measurement outcomes forming a Markov chain, and their violation witnesses non-Markovianity~\cite{CapelaEtAl2020MonogamyTemporal}. In spacetime, however, the two marginals can coexist. For example, Marletto \emph{et al.}\ gave a three-qubit pseudo-density operator with two singlet marginals and a third marginal describing the identity evolution of a maximally mixed qubit \cite{MarlettoEtAl2019OpenTimelikeCurves}. If only the two maximally entangled marginals are specified, what temporal relation between the remaining events is forced?

To answer it, Definition~\ref{def:interfero_state} can be extended to the multipartite setting~\cite{LieKwon2025Interferometry}: $\rho_{A_1\dots A_n}$ is a spacetime state if it has unit trace and satisfies
\[
    \abs{\Tr\!\qty[\qty(\bigotimes_{i=1}^n V_{A_i})\rho_{A_1\dots A_n}]}\leq1
\]
for arbitrary local unitaries. Similarly, a multipartite state is causal if it is a mixture of states with a definite temporal order. See \SMref{SM:multipartite_states} for more technical definitions and details.

\begin{theorem}[Entanglement monogamy in spacetime] \label{thm:monogamy}
    Let $\rho_{ABC}$ be any spacetime state on $d$-dimensional events $A$, $B$, and $C$ whose marginals $\rho_{AB}$ and $\rho_{AC}$ are pure maximally entangled states. Then $\rho_{BC}$ is causal. More precisely, there exist a unitary channel $\cU:B\to C$, a probability $p$, and density operators $\sigma_B$ and $\tau_C$ such that
    \begin{equation}\label{eqn:universal_monogamy}
        \rho_{BC}=p\,\cU\star_L\sigma_B+(1-p)\,\cU^{-1}\star_L\tau_C,
    \end{equation}
    a mixture of the unitary temporal dynamics $\cU$ from $B$ to $C$ and its reverse $\cU^{-1}$ from $C$ to $B$, with $p\,\sigma_B+(1-p)\,\cU^{-1}(\tau_C)=\pi_B$, the maximally mixed state on $B$. If $\rho_{ABC}$ is causal, then $\rho_{BC}=\cU\star_L\pi_B$.
\end{theorem}
Note that the two entangled marginals are themselves bidirected and extremal among the causal states (\SMref{SM:pure_extreme}). Figure~\ref{fig:spacetime-monogamy} shows the two directions in Eq.~\eqref{eqn:universal_monogamy}. In the causal case $\cU\star_L\pi_B=\cU^{-1}\star_L\pi_C$, so either direction gives the same unitary state.

Even when $\rho_{ABC}$ is acausal, the real part of every $BC$ correlator of Hermitian observables is fixed,
\begin{equation}\label{eqn:monogamy_hermitian_part}
    \frac{\rho_{BC}+\rho_{BC}^\dag}{2}=\cU\star_L\pi_B.
\end{equation}
For example, if $AB$ and $AC$ are qubit singlets, the $X\otimes X$, $Y\otimes Y$, and $Z\otimes Z$ correlators on $BC$ sum to three, while their sum is at most one for any two-qubit density operator.

A nonzero imaginary part of any such correlator certifies an acausal triple. Theorem~\ref{thm:directed_QSOT_charac} then rules out either fixed direction for $BC$, even with environmental memory, so both directions in Eq.~\eqref{eqn:universal_monogamy} are needed. However, an acausal triple can have exactly the same $BC$ marginal as a causal one. The proof and examples realizing every allowed marginal are in \SMref{SM:monogamy_proof}.

\paragraph{Conclusions---}%
Answering a question posed in Ref.~\cite{LieKwon2025Interferometry}, we derived a matrix positivity characterization for a specified temporal order with environmental memory and constructed a compatible evolution directly from the spacetime state. A two-qubit family with a single varying coherence separates directed states with classical memory, directed states, causal states, process shadows, and complete states, with exact thresholds for the first four. We also showed that a classical measurement record can be temporally entangled with the measured system. Finally, for three events of equal dimension, we proved that two pure maximally entangled marginals sharing one event constrain the remaining pair to a mixture of a unitary evolution and its reverse, even for an acausal triple. The exact completeness threshold for our family and a monogamy bound for imperfect entanglement remain open.

\begin{acknowledgments}
S.H.L. appreciates the fruitful discussions with James Fullwood and Hyukjoon Kwon. This work is supported by the start-up fund and the 2026 Research Fund (1.250007.01, 1.260015.01) of Ulsan National Institute of Science and Technology (UNIST), Institute of Information and Communications Technology Planning and Evaluation (IITP) Grants (RS-2025-02283189), and National Research Foundation of Korea (RS-2025-25464492, RS-2026-25520808, RS-2025-02317602). I used OpenAI Codex (GPT-6 and 6.2 Astra) and Anthropic Claude Code (Fable 5.1--5.2 and Opus 5.5) as an assistant in deriving the mathematical results and writing the manuscript. In particular, Codex suggested extending the monogamy theorem to acausal states. All the models were used for exploring and independently verifying the analytical and numerical bounds of Fig.~\ref{fig:state-classification}. Notably, the arguments of \SMref{SM:acausal_shadow}, \SMref{SM:shadow_arithmetic} and \SMref{SM:shadow_polynomial} were independently suggested by both 6.2 Astra and Fable 5.2. Claude Code helped implement my figure designs in TikZ and Python. 
\end{acknowledgments}
\bibliography{references}

\begin{thebibliography}{74}%
\makeatletter
\providecommand \@ifxundefined [1]{%
 \@ifx{#1\undefined}
}%
\providecommand \@ifnum [1]{%
 \ifnum #1\expandafter \@firstoftwo
 \else \expandafter \@secondoftwo
 \fi
}%
\providecommand \@ifx [1]{%
 \ifx #1\expandafter \@firstoftwo
 \else \expandafter \@secondoftwo
 \fi
}%
\providecommand \natexlab [1]{#1}%
\providecommand \enquote  [1]{``#1''}%
\providecommand \bibnamefont  [1]{#1}%
\providecommand \bibfnamefont [1]{#1}%
\providecommand \citenamefont [1]{#1}%
\providecommand \href@noop [0]{\@secondoftwo}%
\providecommand \href [0]{\begingroup \@sanitize@url \@href}%
\providecommand \@href[1]{\@@startlink{#1}\@@href}%
\providecommand \@@href[1]{\endgroup#1\@@endlink}%
\providecommand \@sanitize@url [0]{\catcode `\\12\catcode `\$12\catcode
  `\&12\catcode `\#12\catcode `\^12\catcode `\_12\catcode `\%12\relax}%
\providecommand \@@startlink[1]{}%
\providecommand \@@endlink[0]{}%
\providecommand \url  [0]{\begingroup\@sanitize@url \@url }%
\providecommand \@url [1]{\endgroup\@href {#1}{\urlprefix }}%
\providecommand \urlprefix  [0]{URL }%
\providecommand \Eprint [0]{\href }%
\providecommand \doibase [0]{https://doi.org/}%
\providecommand \selectlanguage [0]{\@gobble}%
\providecommand \bibinfo  [0]{\@secondoftwo}%
\providecommand \bibfield  [0]{\@secondoftwo}%
\providecommand \translation [1]{[#1]}%
\providecommand \BibitemOpen [0]{}%
\providecommand \bibitemStop [0]{}%
\providecommand \bibitemNoStop [0]{.\EOS\space}%
\providecommand \EOS [0]{\spacefactor3000\relax}%
\providecommand \BibitemShut  [1]{\csname bibitem#1\endcsname}%
\let\auto@bib@innerbib\@empty
\bibitem [{\citenamefont
  {Leifer}(2006)}]{Leifer2006QuantumDynamicsConditionalProbability}%
  \BibitemOpen
  \bibfield  {author} {\bibinfo {author} {\bibfnamefont {M.~S.}\ \bibnamefont
  {Leifer}},\ }\bibfield  {title} {\bibinfo {title} {Quantum dynamics as an
  analog of conditional probability},\ }\href
  {https://doi.org/10.1103/PhysRevA.74.042310} {\bibfield  {journal} {\bibinfo
  {journal} {Phys. Rev. A}\ }\textbf {\bibinfo {volume} {74}},\ \bibinfo
  {pages} {042310} (\bibinfo {year} {2006})}\BibitemShut {NoStop}%
\bibitem [{\citenamefont {Leifer}\ and\ \citenamefont
  {Spekkens}(2013)}]{LeiferSpekkens2013CausallyNeutral}%
  \BibitemOpen
  \bibfield  {author} {\bibinfo {author} {\bibfnamefont {M.~S.}\ \bibnamefont
  {Leifer}}\ and\ \bibinfo {author} {\bibfnamefont {R.~W.}\ \bibnamefont
  {Spekkens}},\ }\bibfield  {title} {\bibinfo {title} {Towards a formulation of
  quantum theory as a causally neutral theory of {B}ayesian inference},\ }\href
  {https://doi.org/10.1103/PhysRevA.88.052130} {\bibfield  {journal} {\bibinfo
  {journal} {Phys. Rev. A}\ }\textbf {\bibinfo {volume} {88}},\ \bibinfo
  {pages} {052130} (\bibinfo {year} {2013})}\BibitemShut {NoStop}%
\bibitem [{\citenamefont {Horsman}\ \emph {et~al.}(2017)\citenamefont
  {Horsman}, \citenamefont {Heunen}, \citenamefont {Pusey}, \citenamefont
  {Barrett},\ and\ \citenamefont {Spekkens}}]{HorsmanEtAl2017StateOverTime}%
  \BibitemOpen
  \bibfield  {author} {\bibinfo {author} {\bibfnamefont {D.}~\bibnamefont
  {Horsman}}, \bibinfo {author} {\bibfnamefont {C.}~\bibnamefont {Heunen}},
  \bibinfo {author} {\bibfnamefont {M.~F.}\ \bibnamefont {Pusey}}, \bibinfo
  {author} {\bibfnamefont {J.}~\bibnamefont {Barrett}},\ and\ \bibinfo {author}
  {\bibfnamefont {R.~W.}\ \bibnamefont {Spekkens}},\ }\bibfield  {title}
  {\bibinfo {title} {Can a quantum state over time resemble a quantum state at
  a single time?},\ }\href {https://doi.org/10.1098/rspa.2017.0395} {\bibfield
  {journal} {\bibinfo  {journal} {Proc. R. Soc. A}\ }\textbf {\bibinfo {volume}
  {473}},\ \bibinfo {pages} {20170395} (\bibinfo {year} {2017})}\BibitemShut
  {NoStop}%
\bibitem [{\citenamefont {Fullwood}\ and\ \citenamefont
  {Parzygnat}(2022)}]{FullwoodParzygnat2022OnQSOT}%
  \BibitemOpen
  \bibfield  {author} {\bibinfo {author} {\bibfnamefont {J.}~\bibnamefont
  {Fullwood}}\ and\ \bibinfo {author} {\bibfnamefont {A.~J.}\ \bibnamefont
  {Parzygnat}},\ }\bibfield  {title} {\bibinfo {title} {On quantum states over
  time},\ }\href {https://doi.org/10.1098/rspa.2022.0104} {\bibfield  {journal}
  {\bibinfo  {journal} {Proc. R. Soc. A}\ }\textbf {\bibinfo {volume} {478}},\
  \bibinfo {pages} {20220104} (\bibinfo {year} {2022})}\BibitemShut {NoStop}%
\bibitem [{\citenamefont {Lie}\ and\ \citenamefont
  {Ng}(2024)}]{LieNg2024QSOTUnique}%
  \BibitemOpen
  \bibfield  {author} {\bibinfo {author} {\bibfnamefont {S.~H.}\ \bibnamefont
  {Lie}}\ and\ \bibinfo {author} {\bibfnamefont {N.~H.~Y.}\ \bibnamefont
  {Ng}},\ }\bibfield  {title} {\bibinfo {title} {Quantum state over time is
  unique},\ }\href {https://doi.org/10.1103/PhysRevResearch.6.033144}
  {\bibfield  {journal} {\bibinfo  {journal} {Phys. Rev. Res.}\ }\textbf
  {\bibinfo {volume} {6}},\ \bibinfo {pages} {033144} (\bibinfo {year}
  {2024})}\BibitemShut {NoStop}%
\bibitem [{\citenamefont {Lie}\ and\ \citenamefont
  {Fullwood}(2025)}]{LieFullwood2025MultipartiteQSOT}%
  \BibitemOpen
  \bibfield  {author} {\bibinfo {author} {\bibfnamefont {S.~H.}\ \bibnamefont
  {Lie}}\ and\ \bibinfo {author} {\bibfnamefont {J.}~\bibnamefont {Fullwood}},\
  }\bibfield  {title} {\bibinfo {title} {Multipartite quantum states over time
  from two fundamental assumptions},\ }\href
  {https://doi.org/10.1103/lbf3-snp8} {\bibfield  {journal} {\bibinfo
  {journal} {Phys. Rev. Lett.}\ }\textbf {\bibinfo {volume} {135}},\ \bibinfo
  {pages} {230204} (\bibinfo {year} {2025})}\BibitemShut {NoStop}%
\bibitem [{\citenamefont {Fitzsimons}\ \emph {et~al.}(2015)\citenamefont
  {Fitzsimons}, \citenamefont {Jones},\ and\ \citenamefont
  {Vedral}}]{FitzsimonsJonesVedral2015PDM}%
  \BibitemOpen
  \bibfield  {author} {\bibinfo {author} {\bibfnamefont {J.~F.}\ \bibnamefont
  {Fitzsimons}}, \bibinfo {author} {\bibfnamefont {J.~A.}\ \bibnamefont
  {Jones}},\ and\ \bibinfo {author} {\bibfnamefont {V.}~\bibnamefont
  {Vedral}},\ }\bibfield  {title} {\bibinfo {title} {Quantum correlations which
  imply causation},\ }\href {https://doi.org/10.1038/srep18281} {\bibfield
  {journal} {\bibinfo  {journal} {Sci. Rep.}\ }\textbf {\bibinfo {volume}
  {5}},\ \bibinfo {pages} {18281} (\bibinfo {year} {2015})}\BibitemShut
  {NoStop}%
\bibitem [{\citenamefont {Zhao}\ \emph {et~al.}(2018)\citenamefont {Zhao},
  \citenamefont {Pisarczyk}, \citenamefont {Thompson}, \citenamefont {Gu},
  \citenamefont {Vedral},\ and\ \citenamefont
  {Fitzsimons}}]{ZhaoEtAl2018GeometrySpaceTime}%
  \BibitemOpen
  \bibfield  {author} {\bibinfo {author} {\bibfnamefont {Z.}~\bibnamefont
  {Zhao}}, \bibinfo {author} {\bibfnamefont {R.}~\bibnamefont {Pisarczyk}},
  \bibinfo {author} {\bibfnamefont {J.}~\bibnamefont {Thompson}}, \bibinfo
  {author} {\bibfnamefont {M.}~\bibnamefont {Gu}}, \bibinfo {author}
  {\bibfnamefont {V.}~\bibnamefont {Vedral}},\ and\ \bibinfo {author}
  {\bibfnamefont {J.~F.}\ \bibnamefont {Fitzsimons}},\ }\bibfield  {title}
  {\bibinfo {title} {Geometry of quantum correlations in space-time},\ }\href
  {https://doi.org/10.1103/PhysRevA.98.052312} {\bibfield  {journal} {\bibinfo
  {journal} {Phys. Rev. A}\ }\textbf {\bibinfo {volume} {98}},\ \bibinfo
  {pages} {052312} (\bibinfo {year} {2018})}\BibitemShut {NoStop}%
\bibitem [{\citenamefont {Fullwood}(2025)}]{Fullwood2025QuantumDynamicsPDM}%
  \BibitemOpen
  \bibfield  {author} {\bibinfo {author} {\bibfnamefont {J.}~\bibnamefont
  {Fullwood}},\ }\bibfield  {title} {\bibinfo {title} {Quantum dynamics as a
  pseudo-density matrix},\ }\href {https://doi.org/10.22331/q-2025-04-24-1719}
  {\bibfield  {journal} {\bibinfo  {journal} {Quantum}\ }\textbf {\bibinfo
  {volume} {9}},\ \bibinfo {pages} {1719} (\bibinfo {year} {2025})}\BibitemShut
  {NoStop}%
\bibitem [{\citenamefont {Liu}\ \emph {et~al.}(2025{\natexlab{a}})\citenamefont
  {Liu}, \citenamefont {Qiu}, \citenamefont {Dahlsten},\ and\ \citenamefont
  {Vedral}}]{LiuQiuDahlstenVedral2025LightTouch}%
  \BibitemOpen
  \bibfield  {author} {\bibinfo {author} {\bibfnamefont {X.}~\bibnamefont
  {Liu}}, \bibinfo {author} {\bibfnamefont {Y.}~\bibnamefont {Qiu}}, \bibinfo
  {author} {\bibfnamefont {O.}~\bibnamefont {Dahlsten}},\ and\ \bibinfo
  {author} {\bibfnamefont {V.}~\bibnamefont {Vedral}},\ }\bibfield  {title}
  {\bibinfo {title} {Quantum causal inference with extremely light touch},\
  }\href {https://doi.org/10.1038/s41534-024-00956-0} {\bibfield  {journal}
  {\bibinfo  {journal} {npj Quantum Inf.}\ }\textbf {\bibinfo {volume} {11}},\
  \bibinfo {pages} {54} (\bibinfo {year} {2025}{\natexlab{a}})}\BibitemShut
  {NoStop}%
\bibitem [{\citenamefont {Griffiths}(1984)}]{Griffiths1984ConsistentHistories}%
  \BibitemOpen
  \bibfield  {author} {\bibinfo {author} {\bibfnamefont {R.~B.}\ \bibnamefont
  {Griffiths}},\ }\bibfield  {title} {\bibinfo {title} {Consistent histories
  and the interpretation of quantum mechanics},\ }\href
  {https://doi.org/10.1007/BF01015734} {\bibfield  {journal} {\bibinfo
  {journal} {J. Stat. Phys.}\ }\textbf {\bibinfo {volume} {36}},\ \bibinfo
  {pages} {219} (\bibinfo {year} {1984})}\BibitemShut {NoStop}%
\bibitem [{\citenamefont {Aharonov}\ \emph {et~al.}(1964)\citenamefont
  {Aharonov}, \citenamefont {Bergmann},\ and\ \citenamefont
  {Lebowitz}}]{AharonovBergmannLebowitz1964TimeSymmetry}%
  \BibitemOpen
  \bibfield  {author} {\bibinfo {author} {\bibfnamefont {Y.}~\bibnamefont
  {Aharonov}}, \bibinfo {author} {\bibfnamefont {P.~G.}\ \bibnamefont
  {Bergmann}},\ and\ \bibinfo {author} {\bibfnamefont {J.~L.}\ \bibnamefont
  {Lebowitz}},\ }\bibfield  {title} {\bibinfo {title} {Time symmetry in the
  quantum process of measurement},\ }\href
  {https://doi.org/10.1103/PhysRev.134.B1410} {\bibfield  {journal} {\bibinfo
  {journal} {Phys. Rev.}\ }\textbf {\bibinfo {volume} {134}},\ \bibinfo {pages}
  {B1410} (\bibinfo {year} {1964})}\BibitemShut {NoStop}%
\bibitem [{\citenamefont {Aharonov}\ \emph {et~al.}(2009)\citenamefont
  {Aharonov}, \citenamefont {Popescu}, \citenamefont {Tollaksen},\ and\
  \citenamefont {Vaidman}}]{AharonovEtAl2009MultipleTimeStates}%
  \BibitemOpen
  \bibfield  {author} {\bibinfo {author} {\bibfnamefont {Y.}~\bibnamefont
  {Aharonov}}, \bibinfo {author} {\bibfnamefont {S.}~\bibnamefont {Popescu}},
  \bibinfo {author} {\bibfnamefont {J.}~\bibnamefont {Tollaksen}},\ and\
  \bibinfo {author} {\bibfnamefont {L.}~\bibnamefont {Vaidman}},\ }\bibfield
  {title} {\bibinfo {title} {Multiple-time states and multiple-time
  measurements in quantum mechanics},\ }\href
  {https://doi.org/10.1103/PhysRevA.79.052110} {\bibfield  {journal} {\bibinfo
  {journal} {Phys. Rev. A}\ }\textbf {\bibinfo {volume} {79}},\ \bibinfo
  {pages} {052110} (\bibinfo {year} {2009})}\BibitemShut {NoStop}%
\bibitem [{\citenamefont {Chiribella}\ \emph {et~al.}(2008)\citenamefont
  {Chiribella}, \citenamefont {D'Ariano},\ and\ \citenamefont
  {Perinotti}}]{ChiribellaDArianoPerinotti2008Supermaps}%
  \BibitemOpen
  \bibfield  {author} {\bibinfo {author} {\bibfnamefont {G.}~\bibnamefont
  {Chiribella}}, \bibinfo {author} {\bibfnamefont {G.~M.}\ \bibnamefont
  {D'Ariano}},\ and\ \bibinfo {author} {\bibfnamefont {P.}~\bibnamefont
  {Perinotti}},\ }\bibfield  {title} {\bibinfo {title} {Transforming quantum
  operations: Quantum supermaps},\ }\href
  {https://doi.org/10.1209/0295-5075/83/30004} {\bibfield  {journal} {\bibinfo
  {journal} {EPL}\ }\textbf {\bibinfo {volume} {83}},\ \bibinfo {pages} {30004}
  (\bibinfo {year} {2008})}\BibitemShut {NoStop}%
\bibitem [{\citenamefont {Chiribella}\ \emph {et~al.}(2009)\citenamefont
  {Chiribella}, \citenamefont {D'Ariano},\ and\ \citenamefont
  {Perinotti}}]{ChiribellaDArianoPerinotti2009QuantumNetworks}%
  \BibitemOpen
  \bibfield  {author} {\bibinfo {author} {\bibfnamefont {G.}~\bibnamefont
  {Chiribella}}, \bibinfo {author} {\bibfnamefont {G.~M.}\ \bibnamefont
  {D'Ariano}},\ and\ \bibinfo {author} {\bibfnamefont {P.}~\bibnamefont
  {Perinotti}},\ }\bibfield  {title} {\bibinfo {title} {Theoretical framework
  for quantum networks},\ }\href {https://doi.org/10.1103/PhysRevA.80.022339}
  {\bibfield  {journal} {\bibinfo  {journal} {Phys. Rev. A}\ }\textbf {\bibinfo
  {volume} {80}},\ \bibinfo {pages} {022339} (\bibinfo {year}
  {2009})}\BibitemShut {NoStop}%
\bibitem [{\citenamefont {Oreshkov}\ \emph {et~al.}(2012)\citenamefont
  {Oreshkov}, \citenamefont {Costa},\ and\ \citenamefont
  {Brukner}}]{OreshkovCostaBrukner2012NoCausalOrder}%
  \BibitemOpen
  \bibfield  {author} {\bibinfo {author} {\bibfnamefont {O.}~\bibnamefont
  {Oreshkov}}, \bibinfo {author} {\bibfnamefont {F.}~\bibnamefont {Costa}},\
  and\ \bibinfo {author} {\bibfnamefont {{\v C}.}~\bibnamefont {Brukner}},\
  }\bibfield  {title} {\bibinfo {title} {Quantum correlations with no causal
  order},\ }\href {https://doi.org/10.1038/ncomms2076} {\bibfield  {journal}
  {\bibinfo  {journal} {Nat. Commun.}\ }\textbf {\bibinfo {volume} {3}},\
  \bibinfo {pages} {1092} (\bibinfo {year} {2012})}\BibitemShut {NoStop}%
\bibitem [{\citenamefont {Oreshkov}\ and\ \citenamefont
  {Giarmatzi}(2016)}]{OreshkovGiarmatzi2016CausalProcesses}%
  \BibitemOpen
  \bibfield  {author} {\bibinfo {author} {\bibfnamefont {O.}~\bibnamefont
  {Oreshkov}}\ and\ \bibinfo {author} {\bibfnamefont {C.}~\bibnamefont
  {Giarmatzi}},\ }\bibfield  {title} {\bibinfo {title} {Causal and causally
  separable processes},\ }\href {https://doi.org/10.1088/1367-2630/18/9/093020}
  {\bibfield  {journal} {\bibinfo  {journal} {New J. Phys.}\ }\textbf {\bibinfo
  {volume} {18}},\ \bibinfo {pages} {093020} (\bibinfo {year}
  {2016})}\BibitemShut {NoStop}%
\bibitem [{\citenamefont {Pollock}\ \emph {et~al.}(2018)\citenamefont
  {Pollock}, \citenamefont {Rodr{\'i}guez-Rosario}, \citenamefont {Frauenheim},
  \citenamefont {Paternostro},\ and\ \citenamefont
  {Modi}}]{PollockEtAl2018NonMarkovian}%
  \BibitemOpen
  \bibfield  {author} {\bibinfo {author} {\bibfnamefont {F.~A.}\ \bibnamefont
  {Pollock}}, \bibinfo {author} {\bibfnamefont {C.}~\bibnamefont
  {Rodr{\'i}guez-Rosario}}, \bibinfo {author} {\bibfnamefont {T.}~\bibnamefont
  {Frauenheim}}, \bibinfo {author} {\bibfnamefont {M.}~\bibnamefont
  {Paternostro}},\ and\ \bibinfo {author} {\bibfnamefont {K.}~\bibnamefont
  {Modi}},\ }\bibfield  {title} {\bibinfo {title} {Non-{M}arkovian quantum
  processes: Complete framework and efficient characterization},\ }\href
  {https://doi.org/10.1103/PhysRevA.97.012127} {\bibfield  {journal} {\bibinfo
  {journal} {Phys. Rev. A}\ }\textbf {\bibinfo {volume} {97}},\ \bibinfo
  {pages} {012127} (\bibinfo {year} {2018})}\BibitemShut {NoStop}%
\bibitem [{\citenamefont {Milz}\ and\ \citenamefont
  {Modi}(2021)}]{MilzModi2021QuantumStochasticProcesses}%
  \BibitemOpen
  \bibfield  {author} {\bibinfo {author} {\bibfnamefont {S.}~\bibnamefont
  {Milz}}\ and\ \bibinfo {author} {\bibfnamefont {K.}~\bibnamefont {Modi}},\
  }\bibfield  {title} {\bibinfo {title} {Quantum stochastic processes and
  quantum non-{M}arkovian phenomena},\ }\href
  {https://doi.org/10.1103/PRXQuantum.2.030201} {\bibfield  {journal} {\bibinfo
   {journal} {PRX Quantum}\ }\textbf {\bibinfo {volume} {2}},\ \bibinfo {pages}
  {030201} (\bibinfo {year} {2021})}\BibitemShut {NoStop}%
\bibitem [{\citenamefont {Cotler}\ \emph {et~al.}(2018)\citenamefont {Cotler},
  \citenamefont {Jian}, \citenamefont {Qi},\ and\ \citenamefont
  {Wilczek}}]{CotlerEtAl2018Superdensity}%
  \BibitemOpen
  \bibfield  {author} {\bibinfo {author} {\bibfnamefont {J.}~\bibnamefont
  {Cotler}}, \bibinfo {author} {\bibfnamefont {C.-M.}\ \bibnamefont {Jian}},
  \bibinfo {author} {\bibfnamefont {X.-L.}\ \bibnamefont {Qi}},\ and\ \bibinfo
  {author} {\bibfnamefont {F.}~\bibnamefont {Wilczek}},\ }\bibfield  {title}
  {\bibinfo {title} {Superdensity operators for spacetime quantum mechanics},\
  }\href {https://doi.org/10.1007/JHEP09(2018)093} {\bibfield  {journal}
  {\bibinfo  {journal} {J. High Energy Phys.}\ }\textbf {\bibinfo {volume}
  {2018}}\bibinfo  {number} { (9)},\ \bibinfo {pages} {093}}\BibitemShut
  {NoStop}%
\bibitem [{\citenamefont {Jia}\ and\ \citenamefont
  {Kaszlikowski}(2024)}]{JiaKaszlikowski2024DoubledDensity}%
  \BibitemOpen
\bibfield  {number} {  }\bibfield  {author} {\bibinfo {author} {\bibfnamefont
  {Z.}~\bibnamefont {Jia}}\ and\ \bibinfo {author} {\bibfnamefont
  {D.}~\bibnamefont {Kaszlikowski}},\ }\bibfield  {title} {\bibinfo {title}
  {The spatiotemporal doubled-density operator: A unified framework for
  analyzing spatial and temporal quantum processes},\ }\href
  {https://doi.org/10.1002/qute.202400102} {\bibfield  {journal} {\bibinfo
  {journal} {Adv. Quantum Technol.}\ }\textbf {\bibinfo {volume} {7}},\
  \bibinfo {pages} {2400102} (\bibinfo {year} {2024})}\BibitemShut {NoStop}%
\bibitem [{\citenamefont {Fullwood}\ and\ \citenamefont
  {Parzygnat}(2024)}]{FullwoodParzygnat2024OperatorRepresentation}%
  \BibitemOpen
  \bibfield  {author} {\bibinfo {author} {\bibfnamefont {J.}~\bibnamefont
  {Fullwood}}\ and\ \bibinfo {author} {\bibfnamefont {A.~J.}\ \bibnamefont
  {Parzygnat}},\ }\href {https://arxiv.org/abs/2405.17555} {\bibinfo {title}
  {Operator representation of spatiotemporal quantum correlations}} (\bibinfo
  {year} {2024}),\ \Eprint {https://arxiv.org/abs/2405.17555} {arXiv:2405.17555
  [quant-ph]} \BibitemShut {NoStop}%
\bibitem [{\citenamefont {Song}\ \emph {et~al.}(2024)\citenamefont {Song},
  \citenamefont {Narasimhachar}, \citenamefont {Regula}, \citenamefont
  {Elliott},\ and\ \citenamefont {Gu}}]{SongEtAl2024CausalClassification}%
  \BibitemOpen
  \bibfield  {author} {\bibinfo {author} {\bibfnamefont {M.}~\bibnamefont
  {Song}}, \bibinfo {author} {\bibfnamefont {V.}~\bibnamefont {Narasimhachar}},
  \bibinfo {author} {\bibfnamefont {B.}~\bibnamefont {Regula}}, \bibinfo
  {author} {\bibfnamefont {T.~J.}\ \bibnamefont {Elliott}},\ and\ \bibinfo
  {author} {\bibfnamefont {M.}~\bibnamefont {Gu}},\ }\bibfield  {title}
  {\bibinfo {title} {Causal classification of spatiotemporal quantum
  correlations},\ }\href {https://doi.org/10.1103/PhysRevLett.133.110202}
  {\bibfield  {journal} {\bibinfo  {journal} {Phys. Rev. Lett.}\ }\textbf
  {\bibinfo {volume} {133}},\ \bibinfo {pages} {110202} (\bibinfo {year}
  {2024})}\BibitemShut {NoStop}%
\bibitem [{\citenamefont {Jia}\ \emph {et~al.}(2023)\citenamefont {Jia},
  \citenamefont {Song},\ and\ \citenamefont
  {Kaszlikowski}}]{JiaSongKaszlikowski2023SpaceTimeMarginal}%
  \BibitemOpen
  \bibfield  {author} {\bibinfo {author} {\bibfnamefont {Z.}~\bibnamefont
  {Jia}}, \bibinfo {author} {\bibfnamefont {M.}~\bibnamefont {Song}},\ and\
  \bibinfo {author} {\bibfnamefont {D.}~\bibnamefont {Kaszlikowski}},\
  }\bibfield  {title} {\bibinfo {title} {Quantum space-time marginal problem:
  global causal structure from local causal information},\ }\href
  {https://doi.org/10.1088/1367-2630/ad1416} {\bibfield  {journal} {\bibinfo
  {journal} {New J. Phys.}\ }\textbf {\bibinfo {volume} {25}},\ \bibinfo
  {pages} {123038} (\bibinfo {year} {2023})}\BibitemShut {NoStop}%
\bibitem [{\citenamefont {Liu}\ \emph {et~al.}(2024{\natexlab{a}})\citenamefont
  {Liu}, \citenamefont {Jia}, \citenamefont {Qiu}, \citenamefont {Li},\ and\
  \citenamefont {Dahlsten}}]{LiuEtAl2024Unification}%
  \BibitemOpen
  \bibfield  {author} {\bibinfo {author} {\bibfnamefont {X.}~\bibnamefont
  {Liu}}, \bibinfo {author} {\bibfnamefont {Z.}~\bibnamefont {Jia}}, \bibinfo
  {author} {\bibfnamefont {Y.}~\bibnamefont {Qiu}}, \bibinfo {author}
  {\bibfnamefont {F.}~\bibnamefont {Li}},\ and\ \bibinfo {author}
  {\bibfnamefont {O.}~\bibnamefont {Dahlsten}},\ }\bibfield  {title} {\bibinfo
  {title} {Unification of spatiotemporal quantum formalisms: mapping between
  process and pseudo-density matrices via multiple-time states},\ }\href
  {https://doi.org/10.1088/1367-2630/ad264c} {\bibfield  {journal} {\bibinfo
  {journal} {New J. Phys.}\ }\textbf {\bibinfo {volume} {26}},\ \bibinfo
  {pages} {033008} (\bibinfo {year} {2024}{\natexlab{a}})}\BibitemShut
  {NoStop}%
\bibitem [{\citenamefont {Lie}\ and\ \citenamefont
  {Kwon}(2026)}]{LieKwon2025Interferometry}%
  \BibitemOpen
  \bibfield  {author} {\bibinfo {author} {\bibfnamefont {S.~H.}\ \bibnamefont
  {Lie}}\ and\ \bibinfo {author} {\bibfnamefont {H.}~\bibnamefont {Kwon}},\
  }\bibfield  {title} {\bibinfo {title} {Probing quantum states over spacetime
  through interferometry},\ }\href {https://doi.org/10.1103/t6jg-z17r}
  {\bibfield  {journal} {\bibinfo  {journal} {Phys. Rev. Lett.}\ }\textbf
  {\bibinfo {volume} {136}},\ \bibinfo {pages} {250201} (\bibinfo {year}
  {2026})}\BibitemShut {NoStop}%
\bibitem [{\citenamefont {Diaz}\ \emph {et~al.}(2025)\citenamefont {Diaz},
  \citenamefont {Matera},\ and\ \citenamefont
  {Rossignoli}}]{DiazMateraRossignoli2025PathIntegrals}%
  \BibitemOpen
  \bibfield  {author} {\bibinfo {author} {\bibfnamefont {N.~L.}\ \bibnamefont
  {Diaz}}, \bibinfo {author} {\bibfnamefont {J.~M.}\ \bibnamefont {Matera}},\
  and\ \bibinfo {author} {\bibfnamefont {R.}~\bibnamefont {Rossignoli}},\
  }\bibfield  {title} {\bibinfo {title} {Path integrals from spacetime quantum
  actions},\ }\href {https://doi.org/10.1016/j.aop.2025.170052} {\bibfield
  {journal} {\bibinfo  {journal} {Ann. Phys. (NY)}\ }\textbf {\bibinfo {volume}
  {479}},\ \bibinfo {pages} {170052} (\bibinfo {year} {2025})}\BibitemShut
  {NoStop}%
\bibitem [{\citenamefont {Diaz}\ and\ \citenamefont
  {Rossignoli}(2026)}]{DiazRossignoli2026SpacetimeQM}%
  \BibitemOpen
  \bibfield  {author} {\bibinfo {author} {\bibfnamefont {N.~L.}\ \bibnamefont
  {Diaz}}\ and\ \bibinfo {author} {\bibfnamefont {R.}~\bibnamefont
  {Rossignoli}},\ }\bibfield  {title} {\bibinfo {title} {Spacetime quantum
  mechanics for bosonic and fermionic systems},\ }\href
  {https://doi.org/10.1103/zmky-mmwb} {\bibfield  {journal} {\bibinfo
  {journal} {Phys. Rev. Res.}\ }\textbf {\bibinfo {volume} {8}},\ \bibinfo
  {pages} {013132} (\bibinfo {year} {2026})}\BibitemShut {NoStop}%
\bibitem [{Note1()}]{Note1}%
  \BibitemOpen
  \bibinfo {note} {An event is a relative notion, like a step in a protocol,
  rather than a fixed point in spacetime: the event `collision of electron $e$
  and positron $p$' may occur at a different time and place in every run of the
  experiment.}\BibitemShut {Stop}%
\bibitem [{\citenamefont
  {Jamio{\l}kowski}(1972)}]{Jamiolkowski1972LinearTransformations}%
  \BibitemOpen
  \bibfield  {author} {\bibinfo {author} {\bibfnamefont {A.}~\bibnamefont
  {Jamio{\l}kowski}},\ }\bibfield  {title} {\bibinfo {title} {Linear
  transformations which preserve trace and positive semidefiniteness of
  operators},\ }\href {https://doi.org/10.1016/0034-4877(72)90011-0} {\bibfield
   {journal} {\bibinfo  {journal} {Rep. Math. Phys.}\ }\textbf {\bibinfo
  {volume} {3}},\ \bibinfo {pages} {275} (\bibinfo {year} {1972})}\BibitemShut
  {NoStop}%
\bibitem [{\citenamefont {Choi}(1975)}]{Choi1975CompletelyPositive}%
  \BibitemOpen
  \bibfield  {author} {\bibinfo {author} {\bibfnamefont {M.-D.}\ \bibnamefont
  {Choi}},\ }\bibfield  {title} {\bibinfo {title} {Completely positive linear
  maps on complex matrices},\ }\href
  {https://doi.org/10.1016/0024-3795(75)90075-0} {\bibfield  {journal}
  {\bibinfo  {journal} {Linear Algebra Appl.}\ }\textbf {\bibinfo {volume}
  {10}},\ \bibinfo {pages} {285} (\bibinfo {year} {1975})}\BibitemShut
  {NoStop}%
\bibitem [{\citenamefont {Song}\ and\ \citenamefont
  {Parzygnat}(2025)}]{SongParzygnat2025BipartiteCausalExplanation}%
  \BibitemOpen
  \bibfield  {author} {\bibinfo {author} {\bibfnamefont {M.}~\bibnamefont
  {Song}}\ and\ \bibinfo {author} {\bibfnamefont {A.~J.}\ \bibnamefont
  {Parzygnat}},\ }\bibfield  {title} {\bibinfo {title} {Bipartite quantum
  states admitting a causal explanation},\ }\href
  {https://doi.org/10.1116/5.0303300} {\bibfield  {journal} {\bibinfo
  {journal} {AVS Quantum Sci.}\ }\textbf {\bibinfo {volume} {7}},\ \bibinfo
  {pages} {045002} (\bibinfo {year} {2025})}\BibitemShut {NoStop}%
\bibitem [{\citenamefont {Sheng}(2026)}]{Sheng2026NoCommonProcess}%
  \BibitemOpen
  \bibfield  {author} {\bibinfo {author} {\bibfnamefont {J.}~\bibnamefont
  {Sheng}},\ }\href {https://arxiv.org/abs/2607.25899} {\bibinfo {title}
  {Quantum states over spacetime can hide setting-dependent dynamics}}
  (\bibinfo {year} {2026}),\ \Eprint {https://arxiv.org/abs/2607.25899}
  {arXiv:2607.25899 [quant-ph]} \BibitemShut {NoStop}%
\bibitem [{\citenamefont {Goswami}\ \emph {et~al.}(2026)\citenamefont
  {Goswami}, \citenamefont {Barvar},\ and\ \citenamefont
  {Bera}}]{GoswamiBarvarBera2026MultiTimeStates}%
  \BibitemOpen
  \bibfield  {author} {\bibinfo {author} {\bibfnamefont {K.}~\bibnamefont
  {Goswami}}, \bibinfo {author} {\bibfnamefont {A.}~\bibnamefont {Barvar}},\
  and\ \bibinfo {author} {\bibfnamefont {M.~N.}\ \bibnamefont {Bera}},\ }\href
  {https://arxiv.org/abs/2610.22489v1} {\bibinfo {title} {Multi-time states in
  quantum and operational probabilistic theories: An axiomatic framework}}
  (\bibinfo {year} {2026}),\ \Eprint {https://arxiv.org/abs/2610.22489v1}
  {arXiv:2610.22489v1 [quant-ph]} \BibitemShut {NoStop}%
\bibitem [{\citenamefont {Sudarshan}\ \emph {et~al.}(1961)\citenamefont
  {Sudarshan}, \citenamefont {Mathews},\ and\ \citenamefont
  {Rau}}]{SudarshanMathewsRau1961StochasticDynamics}%
  \BibitemOpen
  \bibfield  {author} {\bibinfo {author} {\bibfnamefont {E.~C.~G.}\
  \bibnamefont {Sudarshan}}, \bibinfo {author} {\bibfnamefont {P.~M.}\
  \bibnamefont {Mathews}},\ and\ \bibinfo {author} {\bibfnamefont
  {J.}~\bibnamefont {Rau}},\ }\bibfield  {title} {\bibinfo {title} {Stochastic
  dynamics of quantum-mechanical systems},\ }\href
  {https://doi.org/10.1103/PhysRev.121.920} {\bibfield  {journal} {\bibinfo
  {journal} {Phys. Rev.}\ }\textbf {\bibinfo {volume} {121}},\ \bibinfo {pages}
  {920} (\bibinfo {year} {1961})}\BibitemShut {NoStop}%
\bibitem [{\citenamefont {{\.Z}yczkowski}\ and\ \citenamefont
  {Bengtsson}(2004)}]{ZyczkowskiBengtsson2004Duality}%
  \BibitemOpen
  \bibfield  {author} {\bibinfo {author} {\bibfnamefont {K.}~\bibnamefont
  {{\.Z}yczkowski}}\ and\ \bibinfo {author} {\bibfnamefont {I.}~\bibnamefont
  {Bengtsson}},\ }\bibfield  {title} {\bibinfo {title} {On duality between
  quantum maps and quantum states},\ }\href
  {https://doi.org/10.1023/B:OPSY.0000024753.05661.c2} {\bibfield  {journal}
  {\bibinfo  {journal} {Open Syst. Inf. Dyn.}\ }\textbf {\bibinfo {volume}
  {11}},\ \bibinfo {pages} {3} (\bibinfo {year} {2004})}\BibitemShut {NoStop}%
\bibitem [{\citenamefont {Bengtsson}\ and\ \citenamefont
  {{\.Z}yczkowski}(2017)}]{BengtssonZyczkowski2017Geometry}%
  \BibitemOpen
  \bibfield  {author} {\bibinfo {author} {\bibfnamefont {I.}~\bibnamefont
  {Bengtsson}}\ and\ \bibinfo {author} {\bibfnamefont {K.}~\bibnamefont
  {{\.Z}yczkowski}},\ }\href {https://doi.org/10.1017/9781139207010} {\emph
  {\bibinfo {title} {Geometry of Quantum States: An Introduction to Quantum
  Entanglement}}},\ \bibinfo {edition} {2nd}\ ed.\ (\bibinfo  {publisher}
  {Cambridge University Press},\ \bibinfo {address} {Cambridge},\ \bibinfo
  {year} {2017})\BibitemShut {NoStop}%
\bibitem [{\citenamefont {Chen}\ and\ \citenamefont
  {Wu}(2003)}]{ChenWu2003Realignment}%
  \BibitemOpen
  \bibfield  {author} {\bibinfo {author} {\bibfnamefont {K.}~\bibnamefont
  {Chen}}\ and\ \bibinfo {author} {\bibfnamefont {L.-A.}\ \bibnamefont {Wu}},\
  }\bibfield  {title} {\bibinfo {title} {A matrix realignment method for
  recognizing entanglement},\ }\href {https://doi.org/10.26421/QIC3.3-1}
  {\bibfield  {journal} {\bibinfo  {journal} {Quantum Inf. Comput.}\ }\textbf
  {\bibinfo {volume} {3}},\ \bibinfo {pages} {193} (\bibinfo {year}
  {2003})}\BibitemShut {NoStop}%
\bibitem [{\citenamefont {Rudolph}(2005)}]{Rudolph2005CrossNorm}%
  \BibitemOpen
  \bibfield  {author} {\bibinfo {author} {\bibfnamefont {O.}~\bibnamefont
  {Rudolph}},\ }\bibfield  {title} {\bibinfo {title} {Further results on the
  cross norm criterion for separability},\ }\href
  {https://doi.org/10.1007/s11128-005-5664-1} {\bibfield  {journal} {\bibinfo
  {journal} {Quantum Inf. Process.}\ }\textbf {\bibinfo {volume} {4}},\
  \bibinfo {pages} {219} (\bibinfo {year} {2005})}\BibitemShut {NoStop}%
\bibitem [{\citenamefont {Werner}(1989)}]{Werner1989EPRHiddenVariable}%
  \BibitemOpen
  \bibfield  {author} {\bibinfo {author} {\bibfnamefont {R.~F.}\ \bibnamefont
  {Werner}},\ }\bibfield  {title} {\bibinfo {title} {Quantum states with
  {E}instein-{P}odolsky-{R}osen correlations admitting a hidden-variable
  model},\ }\href {https://doi.org/10.1103/PhysRevA.40.4277} {\bibfield
  {journal} {\bibinfo  {journal} {Phys. Rev. A}\ }\textbf {\bibinfo {volume}
  {40}},\ \bibinfo {pages} {4277} (\bibinfo {year} {1989})}\BibitemShut
  {NoStop}%
\bibitem [{\citenamefont {Beckman}\ \emph {et~al.}(2001)\citenamefont
  {Beckman}, \citenamefont {Gottesman}, \citenamefont {Nielsen},\ and\
  \citenamefont {Preskill}}]{BeckmanEtAl2001CausalLocalizable}%
  \BibitemOpen
  \bibfield  {author} {\bibinfo {author} {\bibfnamefont {D.}~\bibnamefont
  {Beckman}}, \bibinfo {author} {\bibfnamefont {D.}~\bibnamefont {Gottesman}},
  \bibinfo {author} {\bibfnamefont {M.~A.}\ \bibnamefont {Nielsen}},\ and\
  \bibinfo {author} {\bibfnamefont {J.}~\bibnamefont {Preskill}},\ }\bibfield
  {title} {\bibinfo {title} {Causal and localizable quantum operations},\
  }\href {https://doi.org/10.1103/PhysRevA.64.052309} {\bibfield  {journal}
  {\bibinfo  {journal} {Phys. Rev. A}\ }\textbf {\bibinfo {volume} {64}},\
  \bibinfo {pages} {052309} (\bibinfo {year} {2001})}\BibitemShut {NoStop}%
\bibitem [{\citenamefont {Marletto}\ \emph {et~al.}(2019)\citenamefont
  {Marletto}, \citenamefont {Vedral}, \citenamefont {Virz{\`i}}, \citenamefont
  {Rebufello}, \citenamefont {Avella}, \citenamefont {Piacentini},
  \citenamefont {Gramegna}, \citenamefont {Degiovanni},\ and\ \citenamefont
  {Genovese}}]{MarlettoEtAl2019OpenTimelikeCurves}%
  \BibitemOpen
  \bibfield  {author} {\bibinfo {author} {\bibfnamefont {C.}~\bibnamefont
  {Marletto}}, \bibinfo {author} {\bibfnamefont {V.}~\bibnamefont {Vedral}},
  \bibinfo {author} {\bibfnamefont {S.}~\bibnamefont {Virz{\`i}}}, \bibinfo
  {author} {\bibfnamefont {E.}~\bibnamefont {Rebufello}}, \bibinfo {author}
  {\bibfnamefont {A.}~\bibnamefont {Avella}}, \bibinfo {author} {\bibfnamefont
  {F.}~\bibnamefont {Piacentini}}, \bibinfo {author} {\bibfnamefont
  {M.}~\bibnamefont {Gramegna}}, \bibinfo {author} {\bibfnamefont {I.~P.}\
  \bibnamefont {Degiovanni}},\ and\ \bibinfo {author} {\bibfnamefont
  {M.}~\bibnamefont {Genovese}},\ }\bibfield  {title} {\bibinfo {title}
  {Theoretical description and experimental simulation of quantum entanglement
  near open time-like curves via pseudo-density operators},\ }\href
  {https://doi.org/10.1038/s41467-018-08100-1} {\bibfield  {journal} {\bibinfo
  {journal} {Nat. Commun.}\ }\textbf {\bibinfo {volume} {10}},\ \bibinfo
  {pages} {182} (\bibinfo {year} {2019})}\BibitemShut {NoStop}%
\bibitem [{\citenamefont {Marletto}\ \emph {et~al.}(2021)\citenamefont
  {Marletto}, \citenamefont {Vedral}, \citenamefont {Virz{\`i}}, \citenamefont
  {Avella}, \citenamefont {Piacentini}, \citenamefont {Gramegna}, \citenamefont
  {Degiovanni},\ and\ \citenamefont
  {Genovese}}]{MarlettoEtAl2021TemporalTeleportation}%
  \BibitemOpen
  \bibfield  {author} {\bibinfo {author} {\bibfnamefont {C.}~\bibnamefont
  {Marletto}}, \bibinfo {author} {\bibfnamefont {V.}~\bibnamefont {Vedral}},
  \bibinfo {author} {\bibfnamefont {S.}~\bibnamefont {Virz{\`i}}}, \bibinfo
  {author} {\bibfnamefont {A.}~\bibnamefont {Avella}}, \bibinfo {author}
  {\bibfnamefont {F.}~\bibnamefont {Piacentini}}, \bibinfo {author}
  {\bibfnamefont {M.}~\bibnamefont {Gramegna}}, \bibinfo {author}
  {\bibfnamefont {I.~P.}\ \bibnamefont {Degiovanni}},\ and\ \bibinfo {author}
  {\bibfnamefont {M.}~\bibnamefont {Genovese}},\ }\bibfield  {title} {\bibinfo
  {title} {Temporal teleportation with pseudo-density operators: How dynamics
  emerges from temporal entanglement},\ }\href
  {https://doi.org/10.1126/sciadv.abe4742} {\bibfield  {journal} {\bibinfo
  {journal} {Sci. Adv.}\ }\textbf {\bibinfo {volume} {7}},\ \bibinfo {pages}
  {eabe4742} (\bibinfo {year} {2021})}\BibitemShut {NoStop}%
\bibitem [{\citenamefont {Di~Pietra}\ \emph {et~al.}(2026)\citenamefont
  {Di~Pietra}, \citenamefont {Bhole}, \citenamefont {Eaton}, \citenamefont
  {Baldwin}, \citenamefont {Jones}, \citenamefont {Vedral},\ and\ \citenamefont
  {Marletto}}]{DiPietraEtAl2025TemporalEntanglementWitnesses}%
  \BibitemOpen
  \bibfield  {author} {\bibinfo {author} {\bibfnamefont {G.}~\bibnamefont
  {Di~Pietra}}, \bibinfo {author} {\bibfnamefont {G.}~\bibnamefont {Bhole}},
  \bibinfo {author} {\bibfnamefont {J.}~\bibnamefont {Eaton}}, \bibinfo
  {author} {\bibfnamefont {A.~J.}\ \bibnamefont {Baldwin}}, \bibinfo {author}
  {\bibfnamefont {J.~A.}\ \bibnamefont {Jones}}, \bibinfo {author}
  {\bibfnamefont {V.}~\bibnamefont {Vedral}},\ and\ \bibinfo {author}
  {\bibfnamefont {C.}~\bibnamefont {Marletto}},\ }\bibfield  {title} {\bibinfo
  {title} {Temporal entanglement and witnesses of nonclassicality},\ }\bibfield
   {journal} {\bibinfo  {journal} {Phys. Rev. Lett.}\ }\href
  {https://doi.org/10.1103/h1rh-cld4} {10.1103/h1rh-cld4} (\bibinfo {year}
  {2026}),\ \bibinfo {note} {accepted for publication},\ \Eprint
  {https://arxiv.org/abs/2506.15474} {arXiv:2506.15474 [quant-ph]} \BibitemShut
  {NoStop}%
\bibitem [{\citenamefont {Stamatova}\ and\ \citenamefont
  {Vedral}(2026)}]{StamatovaVedral2025ComplexHeatCapacity}%
  \BibitemOpen
  \bibfield  {author} {\bibinfo {author} {\bibfnamefont {M.}~\bibnamefont
  {Stamatova}}\ and\ \bibinfo {author} {\bibfnamefont {V.}~\bibnamefont
  {Vedral}},\ }\bibfield  {title} {\bibinfo {title} {Complex heat capacity as a
  witness of spatio-temporal entanglement},\ }\href
  {https://doi.org/10.1103/vpbk-gcbl} {\bibfield  {journal} {\bibinfo
  {journal} {Phys. Rev. A}\ }\textbf {\bibinfo {volume} {114}},\ \bibinfo
  {pages} {022448} (\bibinfo {year} {2026})}\BibitemShut {NoStop}%
\bibitem [{\citenamefont {Ku}\ \emph {et~al.}(2018)\citenamefont {Ku},
  \citenamefont {Chen}, \citenamefont {Lambert}, \citenamefont {Chen},\ and\
  \citenamefont {Nori}}]{KuEtAl2018HierarchyTemporal}%
  \BibitemOpen
  \bibfield  {author} {\bibinfo {author} {\bibfnamefont {H.-Y.}\ \bibnamefont
  {Ku}}, \bibinfo {author} {\bibfnamefont {S.-L.}\ \bibnamefont {Chen}},
  \bibinfo {author} {\bibfnamefont {N.}~\bibnamefont {Lambert}}, \bibinfo
  {author} {\bibfnamefont {Y.-N.}\ \bibnamefont {Chen}},\ and\ \bibinfo
  {author} {\bibfnamefont {F.}~\bibnamefont {Nori}},\ }\bibfield  {title}
  {\bibinfo {title} {Hierarchy in temporal quantum correlations},\ }\href
  {https://doi.org/10.1103/PhysRevA.98.022104} {\bibfield  {journal} {\bibinfo
  {journal} {Phys. Rev. A}\ }\textbf {\bibinfo {volume} {98}},\ \bibinfo
  {pages} {022104} (\bibinfo {year} {2018})}\BibitemShut {NoStop}%
\bibitem [{\citenamefont {Comar}\ \emph {et~al.}(2026)\citenamefont {Comar},
  \citenamefont {C{\'e}leri}, \citenamefont {Stamatova}, \citenamefont
  {Vedral}, \citenamefont {Iyer},\ and\ \citenamefont
  {Chaves}}]{ComarEtAl2026SpatiotemporalBornRule}%
  \BibitemOpen
  \bibfield  {author} {\bibinfo {author} {\bibfnamefont {N.~E.}\ \bibnamefont
  {Comar}}, \bibinfo {author} {\bibfnamefont {L.~C.}\ \bibnamefont
  {C{\'e}leri}}, \bibinfo {author} {\bibfnamefont {M.}~\bibnamefont
  {Stamatova}}, \bibinfo {author} {\bibfnamefont {V.}~\bibnamefont {Vedral}},
  \bibinfo {author} {\bibfnamefont {A.~V.}\ \bibnamefont {Iyer}},\ and\
  \bibinfo {author} {\bibfnamefont {R.}~\bibnamefont {Chaves}},\ }\href
  {https://arxiv.org/abs/2603.21793} {\bibinfo {title} {Using spatiotemporal
  {B}orn rule for testing macroscopic realism}} (\bibinfo {year} {2026}),\
  \Eprint {https://arxiv.org/abs/2603.21793} {arXiv:2603.21793 [quant-ph]}
  \BibitemShut {NoStop}%
\bibitem [{\citenamefont {Milekhin}\ \emph {et~al.}(2025)\citenamefont
  {Milekhin}, \citenamefont {Adamska},\ and\ \citenamefont
  {Preskill}}]{MilekhinAdamskaPreskill2025EntanglementInTime}%
  \BibitemOpen
  \bibfield  {author} {\bibinfo {author} {\bibfnamefont {A.}~\bibnamefont
  {Milekhin}}, \bibinfo {author} {\bibfnamefont {Z.}~\bibnamefont {Adamska}},\
  and\ \bibinfo {author} {\bibfnamefont {J.}~\bibnamefont {Preskill}},\ }\href
  {https://arxiv.org/abs/2502.12240} {\bibinfo {title} {Observable and
  computable entanglement in time}} (\bibinfo {year} {2025}),\ \Eprint
  {https://arxiv.org/abs/2502.12240} {arXiv:2502.12240 [quant-ph]} \BibitemShut
  {NoStop}%
\bibitem [{\citenamefont {Guo}(2026)}]{Guo2026SpacetimeDensityMatrix}%
  \BibitemOpen
  \bibfield  {author} {\bibinfo {author} {\bibfnamefont {W.-z.}\ \bibnamefont
  {Guo}},\ }\bibfield  {title} {\bibinfo {title} {Spacetime density matrix:
  formalism and properties},\ }\href {https://doi.org/10.1007/JHEP01(2026)128}
  {\bibfield  {journal} {\bibinfo  {journal} {J. High Energy Phys.}\ }\textbf
  {\bibinfo {volume} {2026}}\bibinfo  {number} { (1)},\ \bibinfo {pages}
  {128}}\BibitemShut {NoStop}%
\bibitem [{\citenamefont {Coffman}\ \emph {et~al.}(2000)\citenamefont
  {Coffman}, \citenamefont {Kundu},\ and\ \citenamefont
  {Wootters}}]{CoffmanKunduWootters2000DistributedEntanglement}%
  \BibitemOpen
\bibfield  {number} {  }\bibfield  {author} {\bibinfo {author} {\bibfnamefont
  {V.}~\bibnamefont {Coffman}}, \bibinfo {author} {\bibfnamefont
  {J.}~\bibnamefont {Kundu}},\ and\ \bibinfo {author} {\bibfnamefont {W.~K.}\
  \bibnamefont {Wootters}},\ }\bibfield  {title} {\bibinfo {title} {Distributed
  entanglement},\ }\href {https://doi.org/10.1103/PhysRevA.61.052306}
  {\bibfield  {journal} {\bibinfo  {journal} {Phys. Rev. A}\ }\textbf {\bibinfo
  {volume} {61}},\ \bibinfo {pages} {052306} (\bibinfo {year}
  {2000})}\BibitemShut {NoStop}%
\bibitem [{\citenamefont {Capela}\ \emph {et~al.}(2020)\citenamefont {Capela},
  \citenamefont {C{\'e}leri}, \citenamefont {Modi},\ and\ \citenamefont
  {Chaves}}]{CapelaEtAl2020MonogamyTemporal}%
  \BibitemOpen
  \bibfield  {author} {\bibinfo {author} {\bibfnamefont {M.}~\bibnamefont
  {Capela}}, \bibinfo {author} {\bibfnamefont {L.~C.}\ \bibnamefont
  {C{\'e}leri}}, \bibinfo {author} {\bibfnamefont {K.}~\bibnamefont {Modi}},\
  and\ \bibinfo {author} {\bibfnamefont {R.}~\bibnamefont {Chaves}},\
  }\bibfield  {title} {\bibinfo {title} {Monogamy of temporal correlations:
  Witnessing non-{M}arkovianity beyond data processing},\ }\href
  {https://doi.org/10.1103/PhysRevResearch.2.013350} {\bibfield  {journal}
  {\bibinfo  {journal} {Phys. Rev. Res.}\ }\textbf {\bibinfo {volume} {2}},\
  \bibinfo {pages} {013350} (\bibinfo {year} {2020})}\BibitemShut {NoStop}%
\bibitem [{\citenamefont {Parzygnat}\ and\ \citenamefont
  {Fullwood}(2023)}]{ParzygnatFullwood2023BayesRules}%
  \BibitemOpen
  \bibfield  {author} {\bibinfo {author} {\bibfnamefont {A.~J.}\ \bibnamefont
  {Parzygnat}}\ and\ \bibinfo {author} {\bibfnamefont {J.}~\bibnamefont
  {Fullwood}},\ }\bibfield  {title} {\bibinfo {title} {From time-reversal
  symmetry to quantum {B}ayes' rules},\ }\href
  {https://doi.org/10.1103/PRXQuantum.4.020334} {\bibfield  {journal} {\bibinfo
   {journal} {PRX Quantum}\ }\textbf {\bibinfo {volume} {4}},\ \bibinfo {pages}
  {020334} (\bibinfo {year} {2023})}\BibitemShut {NoStop}%
\bibitem [{\citenamefont {Parzygnat}\ \emph {et~al.}(2024)\citenamefont
  {Parzygnat}, \citenamefont {Fullwood}, \citenamefont {Buscemi},\ and\
  \citenamefont
  {Chiribella}}]{ParzygnatFullwoodBuscemiChiribella2024VirtualBroadcasting}%
  \BibitemOpen
  \bibfield  {author} {\bibinfo {author} {\bibfnamefont {A.~J.}\ \bibnamefont
  {Parzygnat}}, \bibinfo {author} {\bibfnamefont {J.}~\bibnamefont {Fullwood}},
  \bibinfo {author} {\bibfnamefont {F.}~\bibnamefont {Buscemi}},\ and\ \bibinfo
  {author} {\bibfnamefont {G.}~\bibnamefont {Chiribella}},\ }\bibfield  {title}
  {\bibinfo {title} {Virtual quantum broadcasting},\ }\href
  {https://doi.org/10.1103/PhysRevLett.132.110203} {\bibfield  {journal}
  {\bibinfo  {journal} {Phys. Rev. Lett.}\ }\textbf {\bibinfo {volume} {132}},\
  \bibinfo {pages} {110203} (\bibinfo {year} {2024})}\BibitemShut {NoStop}%
\bibitem [{\citenamefont
  {Stinespring}(1955)}]{Stinespring1955PositiveFunctions}%
  \BibitemOpen
  \bibfield  {author} {\bibinfo {author} {\bibfnamefont {W.~F.}\ \bibnamefont
  {Stinespring}},\ }\bibfield  {title} {\bibinfo {title} {Positive functions on
  {$C^*$}-algebras},\ }\href
  {https://doi.org/10.1090/S0002-9939-1955-0069403-4} {\bibfield  {journal}
  {\bibinfo  {journal} {Proc. Am. Math. Soc.}\ }\textbf {\bibinfo {volume}
  {6}},\ \bibinfo {pages} {211} (\bibinfo {year} {1955})}\BibitemShut {NoStop}%
\bibitem [{\citenamefont {Fullwood}(2026)}]{Fullwood2026SpacetimeStates}%
  \BibitemOpen
  \bibfield  {author} {\bibinfo {author} {\bibfnamefont {J.}~\bibnamefont
  {Fullwood}},\ }\href {https://arxiv.org/abs/2611.40134} {\bibinfo {title} {On
  spacetime quantum states}} (\bibinfo {year} {2026}),\ \Eprint
  {https://arxiv.org/abs/2611.40134} {arXiv:2611.40134 [quant-ph]} \BibitemShut
  {NoStop}%
\bibitem [{\citenamefont {Buscemi}(2012)}]{Buscemi2012AllEntangledNonlocal}%
  \BibitemOpen
  \bibfield  {author} {\bibinfo {author} {\bibfnamefont {F.}~\bibnamefont
  {Buscemi}},\ }\bibfield  {title} {\bibinfo {title} {All entangled quantum
  states are nonlocal},\ }\href
  {https://doi.org/10.1103/PhysRevLett.108.200401} {\bibfield  {journal}
  {\bibinfo  {journal} {Phys. Rev. Lett.}\ }\textbf {\bibinfo {volume} {108}},\
  \bibinfo {pages} {200401} (\bibinfo {year} {2012})}\BibitemShut {NoStop}%
\bibitem [{\citenamefont {Schmid}\ \emph {et~al.}(2023)\citenamefont {Schmid},
  \citenamefont {Fraser}, \citenamefont {Kunjwal}, \citenamefont {Sainz},
  \citenamefont {Wolfe},\ and\ \citenamefont
  {Spekkens}}]{SchmidEtAl2023LOSREntanglement}%
  \BibitemOpen
  \bibfield  {author} {\bibinfo {author} {\bibfnamefont {D.}~\bibnamefont
  {Schmid}}, \bibinfo {author} {\bibfnamefont {T.~C.}\ \bibnamefont {Fraser}},
  \bibinfo {author} {\bibfnamefont {R.}~\bibnamefont {Kunjwal}}, \bibinfo
  {author} {\bibfnamefont {A.~B.}\ \bibnamefont {Sainz}}, \bibinfo {author}
  {\bibfnamefont {E.}~\bibnamefont {Wolfe}},\ and\ \bibinfo {author}
  {\bibfnamefont {R.~W.}\ \bibnamefont {Spekkens}},\ }\bibfield  {title}
  {\bibinfo {title} {Understanding the interplay of entanglement and
  nonlocality: motivating and developing a new branch of entanglement theory},\
  }\href {https://doi.org/10.22331/q-2023-12-04-1194} {\bibfield  {journal}
  {\bibinfo  {journal} {Quantum}\ }\textbf {\bibinfo {volume} {7}},\ \bibinfo
  {pages} {1194} (\bibinfo {year} {2023})}\BibitemShut {NoStop}%
\bibitem [{\citenamefont {Jia}\ and\ \citenamefont
  {Xiao}(2026)}]{JiaXiao2026SpatiotemporalEntanglement}%
  \BibitemOpen
  \bibfield  {author} {\bibinfo {author} {\bibfnamefont {Z.}~\bibnamefont
  {Jia}}\ and\ \bibinfo {author} {\bibfnamefont {M.-H.}\ \bibnamefont {Xiao}},\
  }\href {https://arxiv.org/abs/2609.24680} {\bibinfo {title} {Unified
  spatiotemporal quantum states and spatiotemporal entanglement from
  {Kirkwood--Dirac} phase space}} (\bibinfo {year} {2026}),\ \Eprint
  {https://arxiv.org/abs/2609.24680} {arXiv:2609.24680 [quant-ph]} \BibitemShut
  {NoStop}%
\bibitem [{\citenamefont {Zhang}(2011)}]{zhang2011matrix}%
  \BibitemOpen
  \bibfield  {author} {\bibinfo {author} {\bibfnamefont {F.}~\bibnamefont
  {Zhang}},\ }\href {https://doi.org/10.1007/978-1-4614-1099-7} {\emph
  {\bibinfo {title} {Matrix Theory: Basic Results and Techniques}}},\ \bibinfo
  {edition} {2nd}\ ed.\ (\bibinfo  {publisher} {Springer},\ \bibinfo {address}
  {New York},\ \bibinfo {year} {2011})\BibitemShut {NoStop}%
\bibitem [{\citenamefont {Golub}\ and\ \citenamefont
  {Van~Loan}(2013)}]{GolubVanLoan2013MatrixComputations}%
  \BibitemOpen
  \bibfield  {author} {\bibinfo {author} {\bibfnamefont {G.~H.}\ \bibnamefont
  {Golub}}\ and\ \bibinfo {author} {\bibfnamefont {C.~F.}\ \bibnamefont
  {Van~Loan}},\ }\href {https://doi.org/10.56021/9781421407944} {\emph
  {\bibinfo {title} {Matrix Computations}}},\ \bibinfo {edition} {4th}\ ed.\
  (\bibinfo  {publisher} {Johns Hopkins University Press},\ \bibinfo {address}
  {Baltimore},\ \bibinfo {year} {2013})\BibitemShut {NoStop}%
\bibitem [{\citenamefont {Hoogsteder-Riera}\ \emph {et~al.}(2026)\citenamefont
  {Hoogsteder-Riera}, \citenamefont {Calsamiglia},\ and\ \citenamefont
  {Winter}}]{HoogstederRieraCalsamigliaWinter2026OptimalTransport}%
  \BibitemOpen
  \bibfield  {author} {\bibinfo {author} {\bibfnamefont {M.}~\bibnamefont
  {Hoogsteder-Riera}}, \bibinfo {author} {\bibfnamefont {J.}~\bibnamefont
  {Calsamiglia}},\ and\ \bibinfo {author} {\bibfnamefont {A.}~\bibnamefont
  {Winter}},\ }\bibfield  {title} {\bibinfo {title} {Approach to optimal
  quantum transport via states over time},\ }\href
  {https://doi.org/10.22331/q-2026-10-14-2236} {\bibfield  {journal} {\bibinfo
  {journal} {Quantum}\ }\textbf {\bibinfo {volume} {10}},\ \bibinfo {pages}
  {2236} (\bibinfo {year} {2026})}\BibitemShut {NoStop}%
\bibitem [{\citenamefont
  {Hoogsteder-Riera}(2026{\natexlab{a}})}]{HoogstederRiera2026ConeNPHard}%
  \BibitemOpen
  \bibfield  {author} {\bibinfo {author} {\bibfnamefont {M.}~\bibnamefont
  {Hoogsteder-Riera}},\ }\href {https://arxiv.org/abs/2610.34972} {\bibinfo
  {title} {Membership in the cone of quantum states over time is {NP}-hard}}
  (\bibinfo {year} {2026}{\natexlab{a}}),\ \Eprint
  {https://arxiv.org/abs/2610.34972} {arXiv:2610.34972 [quant-ph]} \BibitemShut
  {NoStop}%
\bibitem [{\citenamefont
  {Hoogsteder-Riera}(2026{\natexlab{b}})}]{HoogstederRiera2026ConeHierarchies}%
  \BibitemOpen
  \bibfield  {author} {\bibinfo {author} {\bibfnamefont {M.}~\bibnamefont
  {Hoogsteder-Riera}},\ }\href {https://arxiv.org/abs/2611.18001} {\bibinfo
  {title} {The cone of states over time: exact tests and convergent two-sided
  hierarchies}} (\bibinfo {year} {2026}{\natexlab{b}}),\ \Eprint
  {https://arxiv.org/abs/2611.18001} {arXiv:2611.18001 [quant-ph]} \BibitemShut
  {NoStop}%
\bibitem [{\citenamefont {Giarmatzi}\ and\ \citenamefont
  {Costa}(2021)}]{GiarmatziCosta2021QuantumMemory}%
  \BibitemOpen
  \bibfield  {author} {\bibinfo {author} {\bibfnamefont {C.}~\bibnamefont
  {Giarmatzi}}\ and\ \bibinfo {author} {\bibfnamefont {F.}~\bibnamefont
  {Costa}},\ }\bibfield  {title} {\bibinfo {title} {Witnessing quantum memory
  in non-{M}arkovian processes},\ }\href
  {https://doi.org/10.22331/q-2021-04-26-440} {\bibfield  {journal} {\bibinfo
  {journal} {Quantum}\ }\textbf {\bibinfo {volume} {5}},\ \bibinfo {pages}
  {440} (\bibinfo {year} {2021})}\BibitemShut {NoStop}%
\bibitem [{\citenamefont {Barrett}\ \emph {et~al.}(2021)\citenamefont
  {Barrett}, \citenamefont {Lorenz},\ and\ \citenamefont
  {Oreshkov}}]{barrett2021cyclic}%
  \BibitemOpen
  \bibfield  {author} {\bibinfo {author} {\bibfnamefont {J.}~\bibnamefont
  {Barrett}}, \bibinfo {author} {\bibfnamefont {R.}~\bibnamefont {Lorenz}},\
  and\ \bibinfo {author} {\bibfnamefont {O.}~\bibnamefont {Oreshkov}},\
  }\bibfield  {title} {\bibinfo {title} {Cyclic quantum causal models},\ }\href
  {https://doi.org/10.1038/s41467-020-20456-x} {\bibfield  {journal} {\bibinfo
  {journal} {Nat. Commun.}\ }\textbf {\bibinfo {volume} {12}},\ \bibinfo
  {pages} {885} (\bibinfo {year} {2021})}\BibitemShut {NoStop}%
\bibitem [{\citenamefont {Ara{\'u}jo}\ \emph {et~al.}(2015)\citenamefont
  {Ara{\'u}jo}, \citenamefont {Branciard}, \citenamefont {Costa}, \citenamefont
  {Feix}, \citenamefont {Giarmatzi},\ and\ \citenamefont
  {Brukner}}]{AraujoEtAl2015Witnessing}%
  \BibitemOpen
  \bibfield  {author} {\bibinfo {author} {\bibfnamefont {M.}~\bibnamefont
  {Ara{\'u}jo}}, \bibinfo {author} {\bibfnamefont {C.}~\bibnamefont
  {Branciard}}, \bibinfo {author} {\bibfnamefont {F.}~\bibnamefont {Costa}},
  \bibinfo {author} {\bibfnamefont {A.}~\bibnamefont {Feix}}, \bibinfo {author}
  {\bibfnamefont {C.}~\bibnamefont {Giarmatzi}},\ and\ \bibinfo {author}
  {\bibfnamefont {{\v C}.}~\bibnamefont {Brukner}},\ }\bibfield  {title}
  {\bibinfo {title} {Witnessing causal nonseparability},\ }\href
  {https://doi.org/10.1088/1367-2630/17/10/102001} {\bibfield  {journal}
  {\bibinfo  {journal} {New J. Phys.}\ }\textbf {\bibinfo {volume} {17}},\
  \bibinfo {pages} {102001} (\bibinfo {year} {2015})}\BibitemShut {NoStop}%
\bibitem [{\citenamefont {Chiribella}\ \emph {et~al.}(2013)\citenamefont
  {Chiribella}, \citenamefont {D'Ariano}, \citenamefont {Perinotti},\ and\
  \citenamefont
  {Valiron}}]{ChiribellaDArianoPerinottiValiron2013QuantumComputations}%
  \BibitemOpen
  \bibfield  {author} {\bibinfo {author} {\bibfnamefont {G.}~\bibnamefont
  {Chiribella}}, \bibinfo {author} {\bibfnamefont {G.~M.}\ \bibnamefont
  {D'Ariano}}, \bibinfo {author} {\bibfnamefont {P.}~\bibnamefont
  {Perinotti}},\ and\ \bibinfo {author} {\bibfnamefont {B.}~\bibnamefont
  {Valiron}},\ }\bibfield  {title} {\bibinfo {title} {Quantum computations
  without definite causal structure},\ }\href
  {https://doi.org/10.1103/PhysRevA.88.022318} {\bibfield  {journal} {\bibinfo
  {journal} {Phys. Rev. A}\ }\textbf {\bibinfo {volume} {88}},\ \bibinfo
  {pages} {022318} (\bibinfo {year} {2013})}\BibitemShut {NoStop}%
\bibitem [{\citenamefont {Milz}\ and\ \citenamefont
  {Quintino}(2024)}]{MilzQuintino2024Transformations}%
  \BibitemOpen
  \bibfield  {author} {\bibinfo {author} {\bibfnamefont {S.}~\bibnamefont
  {Milz}}\ and\ \bibinfo {author} {\bibfnamefont {M.~T.}\ \bibnamefont
  {Quintino}},\ }\bibfield  {title} {\bibinfo {title} {Characterising
  transformations between quantum objects, `completeness' of quantum
  properties, and transformations without a fixed causal order},\ }\href
  {https://doi.org/10.22331/q-2024-07-17-1415} {\bibfield  {journal} {\bibinfo
  {journal} {Quantum}\ }\textbf {\bibinfo {volume} {8}},\ \bibinfo {pages}
  {1415} (\bibinfo {year} {2024})}\BibitemShut {NoStop}%
\bibitem [{\citenamefont {Liu}\ \emph {et~al.}(2025{\natexlab{b}})\citenamefont
  {Liu}, \citenamefont {Liu}, \citenamefont {Chen}, \citenamefont {Nie},
  \citenamefont {Liu},\ and\ \citenamefont
  {Lu}}]{LiuEtAl2025RandomizedCertification}%
  \BibitemOpen
  \bibfield  {author} {\bibinfo {author} {\bibfnamefont {H.}~\bibnamefont
  {Liu}}, \bibinfo {author} {\bibfnamefont {Z.}~\bibnamefont {Liu}}, \bibinfo
  {author} {\bibfnamefont {S.}~\bibnamefont {Chen}}, \bibinfo {author}
  {\bibfnamefont {X.}~\bibnamefont {Nie}}, \bibinfo {author} {\bibfnamefont
  {X.}~\bibnamefont {Liu}},\ and\ \bibinfo {author} {\bibfnamefont
  {D.}~\bibnamefont {Lu}},\ }\bibfield  {title} {\bibinfo {title} {Certifying
  quantum temporal correlation via randomized measurements: Theory and
  experiment},\ }\href {https://doi.org/10.1103/PhysRevLett.134.040201}
  {\bibfield  {journal} {\bibinfo  {journal} {Phys. Rev. Lett.}\ }\textbf
  {\bibinfo {volume} {134}},\ \bibinfo {pages} {040201} (\bibinfo {year}
  {2025}{\natexlab{b}})}\BibitemShut {NoStop}%
\bibitem [{\citenamefont {Liu}\ \emph {et~al.}(2025{\natexlab{c}})\citenamefont
  {Liu}, \citenamefont {Verma}, \citenamefont {Xiao}, \citenamefont
  {Dahlsten},\ and\ \citenamefont
  {Gu}}]{LiuVermaXiaoDahlstenGu2025SpatialIncompatibility}%
  \BibitemOpen
  \bibfield  {author} {\bibinfo {author} {\bibfnamefont {X.}~\bibnamefont
  {Liu}}, \bibinfo {author} {\bibfnamefont {H.}~\bibnamefont {Verma}}, \bibinfo
  {author} {\bibfnamefont {Y.}~\bibnamefont {Xiao}}, \bibinfo {author}
  {\bibfnamefont {O.}~\bibnamefont {Dahlsten}},\ and\ \bibinfo {author}
  {\bibfnamefont {M.}~\bibnamefont {Gu}},\ }\href
  {https://arxiv.org/abs/2511.01179} {\bibinfo {title} {Spatial incompatibility
  witnesses for quantum temporal correlations}} (\bibinfo {year}
  {2025}{\natexlab{c}}),\ \Eprint {https://arxiv.org/abs/2511.01179}
  {arXiv:2511.01179 [quant-ph]} \BibitemShut {NoStop}%
\bibitem [{\citenamefont {Herstein}(1957)}]{Herstein1957JordanDerivations}%
  \BibitemOpen
  \bibfield  {author} {\bibinfo {author} {\bibfnamefont {I.~N.}\ \bibnamefont
  {Herstein}},\ }\bibfield  {title} {\bibinfo {title} {Jordan derivations of
  prime rings},\ }\href {https://doi.org/10.1090/S0002-9939-1957-0095864-2}
  {\bibfield  {journal} {\bibinfo  {journal} {Proc. Am. Math. Soc.}\ }\textbf
  {\bibinfo {volume} {8}},\ \bibinfo {pages} {1104} (\bibinfo {year}
  {1957})}\BibitemShut {NoStop}%
\bibitem [{\citenamefont {Liu}\ \emph {et~al.}(2024{\natexlab{b}})\citenamefont
  {Liu}, \citenamefont {Chen},\ and\ \citenamefont
  {Dahlsten}}]{LiuChenDahlsten2024ArrowOfTime}%
  \BibitemOpen
  \bibfield  {author} {\bibinfo {author} {\bibfnamefont {X.}~\bibnamefont
  {Liu}}, \bibinfo {author} {\bibfnamefont {Q.}~\bibnamefont {Chen}},\ and\
  \bibinfo {author} {\bibfnamefont {O.}~\bibnamefont {Dahlsten}},\ }\bibfield
  {title} {\bibinfo {title} {Inferring the arrow of time in quantum
  spatiotemporal correlations},\ }\href
  {https://doi.org/10.1103/PhysRevA.109.032219} {\bibfield  {journal} {\bibinfo
   {journal} {Phys. Rev. A}\ }\textbf {\bibinfo {volume} {109}},\ \bibinfo
  {pages} {032219} (\bibinfo {year} {2024}{\natexlab{b}})}\BibitemShut
  {NoStop}%
\bibitem [{\citenamefont {Jia}\ \emph {et~al.}(2026)\citenamefont {Jia},
  \citenamefont {Modi},\ and\ \citenamefont
  {Kaszlikowski}}]{JiaModiKaszlikowski2026TemporalKD}%
  \BibitemOpen
  \bibfield  {author} {\bibinfo {author} {\bibfnamefont {Z.}~\bibnamefont
  {Jia}}, \bibinfo {author} {\bibfnamefont {K.}~\bibnamefont {Modi}},\ and\
  \bibinfo {author} {\bibfnamefont {D.}~\bibnamefont {Kaszlikowski}},\ }\href
  {https://arxiv.org/abs/2601.05294} {\bibinfo {title} {Temporal
  {Kirkwood--Dirac} quasiprobability distribution and unification of temporal
  state formalisms through temporal {Bloch} tomography}} (\bibinfo {year}
  {2026}),\ \Eprint {https://arxiv.org/abs/2601.05294} {arXiv:2601.05294
  [quant-ph]} \BibitemShut {NoStop}%
\bibitem [{\citenamefont {Hossenfelder}\ and\ \citenamefont
  {Palmer}(2020)}]{HossenfelderPalmer2020RethinkingSuperdeterminism}%
  \BibitemOpen
  \bibfield  {author} {\bibinfo {author} {\bibfnamefont {S.}~\bibnamefont
  {Hossenfelder}}\ and\ \bibinfo {author} {\bibfnamefont {T.}~\bibnamefont
  {Palmer}},\ }\bibfield  {title} {\bibinfo {title} {Rethinking
  superdeterminism},\ }\href {https://doi.org/10.3389/fphy.2020.00139}
  {\bibfield  {journal} {\bibinfo  {journal} {Front. Phys.}\ }\textbf {\bibinfo
  {volume} {8}},\ \bibinfo {pages} {139} (\bibinfo {year} {2020})}\BibitemShut
  {NoStop}%
\end{thebibliography}%
\onecolumngrid
\bigskip
\hrule
\appendix
\section*{\MakeUppercase{\EMname}}
\twocolumngrid
\begingroup %
\setlength{\textfloatsep}{6pt}
\setlength{\abovecaptionskip}{5pt}
\setlength{\abovedisplayskip}{6pt plus 2pt minus 2pt}
\setlength{\belowdisplayskip}{6pt plus 2pt minus 2pt}
\paragraph{Convention on tensor products---}\phantomsection\label{EM:tensor_convention} System labels identify the tensor factors of vectors, operators, and superoperators. For a finite set $X$ of labels, every multilinear map $f$ on $\prod_{x\in X}\H_x$ induces a unique linear map $\tilde f$ on $\bigotimes_{x\in X}\H_x$ satisfying $\tilde f(\bigotimes_{x\in X}v_x)=f((v_x)_{x\in X})$. Thus $\H_A\otimes\H_B$ and $\H_B\otimes\H_A$ denote the same tensor product indexed by $\{A,B\}$. We may omit the labels when the context clearly identifies each system. If the factors truly have no labels of their own, as in $\bC^d\otimes\bC^d$, their order in the product distinguishes them. This too is implicitly an indexed tensor product, with the positions $1,2,\ldots$ serving as labels.

With ordered factors, comparing forward and backward states over time calls for an explicit swap map $\gamma(Y_B\otimes X_A)=X_A\otimes Y_B$ to put both operators in the same order~\cite{ParzygnatFullwood2023BayesRules}. We leave this change of written order implicit, so that the forward and backward products below can be compared directly, with $\cU$ and $\cU^{-1}$ showing the direction of evolution. Exchanging the states of two fixed systems is still an explicit operation, as in the permutation symmetry of the two outputs of a virtual broadcasting map~\cite{ParzygnatFullwoodBuscemiChiribella2024VirtualBroadcasting}.

\paragraph{QSOT products---}\phantomsection\label{EM:QSOT_products}
A QSOT product assigns a state $\rho$ and a channel $\cE:A\to B$ an operator with marginals $\rho$ and $\cE(\rho)$. A state-rendering map linear in $\rho$ and positive semidefinite as a superoperator is a convex combination of left and right multiplication by $\rho$ (Proposition~2 of Ref.~\cite{LieNg2024QSOTUnique}). Applying these two multiplications on $A$ to $J[\cE]$ gives the products

\begin{equation}
    \cE\star_L\rho=(\rho_A\otimes\mds{1}_B)J[\cE],\qquad
    \cE\star_R\rho=J[\cE](\rho_A\otimes\mds{1}_B).
\end{equation}

It was shown in Ref.~\cite{LieKwon2025Interferometry} that quantum dynamics with input state $\rho$ on system $A$ and channel $\cE$ from $A$ to $B$ yields the spacetime state $\cE\star_L\rho$. Moreover, for a unitary channel $\cU$, it turned out that $\cU \star_L \rho = \cU^{-1} \star_R \cU(\rho)$. It means that, under the convention of calculating the interference term with Eq.~\eqref{eqn:interference_term}, the left product represents the forward time evolution and the right product represents the backward evolution. Moreover, the left and right products have a neat marginality property that, if $\cF(\rho)=\Tr_{E_B}\cV(\rho_A \otimes \dyad{0}_{E_A})$ is the Stinespring dilation \cite{Stinespring1955PositiveFunctions} of channel $\cF$ with a unitary channel $\cV$ from $AE_A$ to $BE_B$ with some environment systems $E_A$ and $E_B$, then we have
\begin{equation} \label{eqn:Stinespring_product}
    \cF \star \rho = \Tr_{E_AE_B} \qty[\cV \star (\rho_A \otimes \dyad{0}_{E_A})],
\end{equation}
when $\star$ is either $\star_L$ or $\star_R$.
Due to this property, one can also interpret the right product of general quantum channels as the backward evolution by considering their unitary dilation. (See Ref.~\cite{LieKwon2025Interferometry}.) Under time-reversal symmetry, forward and backward evolutions become indistinguishable, and the state becomes the even mixture of the two products, which is named the \textit{Fullwood--Parzygnat (FP) product} and defined as
\begin{equation}
    \cE \star_{FP} \rho = \frac{1}{2}(\cE \star_L \rho + \cE \star_R \rho).
\end{equation}
Consequently the left, right, and FP products all give causal spacetime states, that is, quantum states over time in the sense of Definition~\ref{def:causal_states}. The left product is also known as the Kirkwood--Dirac state over time~\cite{Fullwood2026SpacetimeStates}, which for unitary dynamics coincides with the spacetime state of Refs.~\cite{DiazMateraRossignoli2025PathIntegrals,DiazRossignoli2026SpacetimeQM} and whose adjoint is the spacetime density matrix of Refs.~\cite{MilekhinAdamskaPreskill2025EntanglementInTime,Guo2026SpacetimeDensityMatrix}. However, Definition~\ref{def:interfero_state} admits every operator that gives valid interferometric probabilities.

For a unitary channel $\cU:B\to C$ and maximally mixed inputs, the forward, backward, and FP products coincide, $\cU\star_L\pi_B=\cU^{-1}\star_L\pi_C=\cU\star_{FP}\pi_B$.

\paragraph{Reshuffling---}\phantomsection\label{EM:reshuffling}
The directional test of Theorem~\ref{thm:directed_QSOT_charac} acts on the reshuffling of $\rho_{AB}$~\cite{SudarshanMathewsRau1961StochasticDynamics,ZyczkowskiBengtsson2004Duality,BengtssonZyczkowski2017Geometry,ChenWu2003Realignment,Rudolph2005CrossNorm}. Fix orthonormal bases of $A$ and $B$, and let $A'$ and $B'$ be copies of these systems with the bases identified, so that $\rho_{A'}$ has the same matrix as $\rho_A$. The reshuffling $\rho^R_{AB}:B'B\to A'A$ is then obtained from $\rho_{AB}$ by the linear extension of
\begin{equation} \label{eqn:reshuffling}
    \qty(\dyad{i}{j}_A\otimes \dyad{k}{l}_B)^R
    :=\ket{i}_{A'}\ket{j}_{A}\bra{l}_{B'}\bra{k}_{B},
\end{equation}
for all basis indices $(i,j,k,l)$. It regroups the matrix entries of $\rho_{AB}$ so that both indices of $A$ label the output and both indices of $B$ label the input, $\bra{i}_{A'}\bra{j}_A\rho^R_{AB}\ket{l}_{B'}\ket{k}_B=\bra{i,k}\rho_{AB}\ket{j,l}$. In the tensor diagram of $\rho_{AB}$, this is a rotation by 90 degrees (Fig.~\ref{fig:reshuffling}).

\begin{figure}[tbp]
    \centering
    \includegraphics{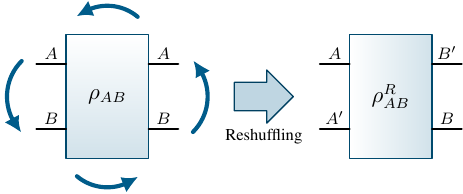}\hspace*{2.25pt}
    \caption{Diagrammatic description of the reshuffling operation of Eq.~\eqref{eqn:reshuffling}, used in Theorem~\ref{thm:directed_QSOT_charac}. It corresponds to the rotation by 90 degrees of the tensor diagram. Systems carried over from the other side of the input--output partition remain unprimed, and the systems that remain on the same side get primed.}
    \label{fig:reshuffling}
\end{figure}

\paragraph{Bidirected and neutral states---}\phantomsection\label{EM:bidirected_neutral}%
Replacing $\star_L$ by $\star_{FP}$ in Definition~\ref{def:directed_qsot} defines \emph{neutral} $A\leftrightarrow B$ states, $\rho_{AB}=\Tr_{E_AE_B}[\mathcal{N}\star_{FP}\varrho]$. Neutrality differs from bidirectedness, as two examples show. Consider the family of states given in Eq.~\eqref{eqn:t_family} for $0<|t|\leq 1/2$. Every neutral state is Hermitian, being the partial trace of a Hermitian FP product, whereas $\zeta^{(t)}$ is not Hermitian for any nonzero $t$ due to the $t\dyad{01}{10}$ term and is therefore not neutral. We now show that $\zeta_{AB}:=\zeta^{(t)}_{AB}$ for a fixed $0<|t|\leq 1/2$ is $A \to B$ directed. The reshuffling $\zeta^R_{AB}$ is
\begin{equation}
    \frac{1}{4}\ket{\Gamma}_{A'A}\bra{\Gamma}_{B'B}
    +t\ket{01}_{A'A}\bra{01}_{B'B},
\end{equation}
where $\ket{\Gamma}=\ket{00}+\ket{11}$ on any systems. Since the two terms have orthogonal input and output supports, the singular values of $\zeta^R_{AB}$ are given as $1/2, |t|, 0, 0$. Notice also that $\zeta_A=\zeta_B=\mds{1}_2/2$, so that by taking $K=2\zeta^R_{AB}$, $K$ becomes a contraction that satisfies Eq.~\eqref{eqn:contraction_cond} as long as $|t|\leq 1/2$. Similarly, one can show that $\zeta^{(t)}_{AB}$ is also $B \to A$, which implies that it is bidirected. For $|t|>1/2$ the full-rank marginals leave $K=2\zeta^R_{AB}$ as the only solution of Eq.~\eqref{eqn:contraction_cond}, and its norm $2|t|$ exceeds one. By Theorem~\ref{thm:directed_QSOT_charac} the state then admits neither direction.

On the other hand, consider $\id \star_{FP} \dyad{0}$ for the identity channel $\id$ from $A$ to $B$. It is evidently $A\leftrightarrow B$ neutral and its reshuffling is given by
\begin{equation}
    \ket{00}_{A'A}\bra{00}_{B'B}+\frac{1}{2}\qty(\ket{01}_{A'A}\bra{01}_{B'B}+\ket{10}_{A'A}\bra{10}_{B'B}).
\end{equation}
However, the marginal states of $\id \star_{FP} \dyad{0}$ are $\dyad{0}$ on both $A$ and $B$. Therefore if there were a contraction $K$ that satisfies Eq.~\eqref{eqn:contraction_cond}, there should not be the $\ket{10}_{A'A}\bra{10}_{B'B}$ term in the reshuffling. Since the matrix representation of $\id \star_{FP} \dyad{0}$ is symmetric under the exchange of $A$ and $B$, the argument above shows that $\id \star_{FP} \dyad{0}$ cannot be directed.

\begin{figure}[!tb]
    \centering
    \includegraphics{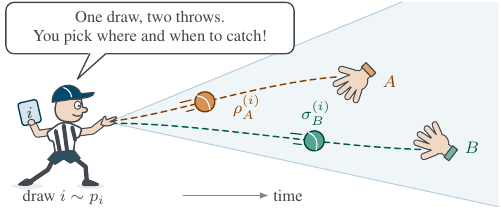}\hspace*{2.25pt}
    \caption{A preparation of a separable spacetime state. One random draw at a common past of events selects the states of two independently prepared carriers. The shaded region depicts the future of the source. Each carrier's state can be kept until it reaches $A$ or $B$.}
    \label{fig:common_past}
\end{figure}

\paragraph{Preparing states in the common past---}\phantomsection\label{EM:common_past}
Imagine a source in the common past of two events. It prepares a pair of carriers in an ordinary density operator $\tau_{AB}$ and sends each share on its way. At $A$ one carrier is probed with $V$ and at $B$ the other is probed with $W$. Either carrier can be held until its event. Since the insertions act on different tensor factors, their interference term is $\Tr[(V\otimes W)\tau_{AB}]$ whichever insertion occurs first. This gives both temporal realizations of every spatial density operator, including an entangled one, as in the more general observation that a spatial state shared by several parties admits a temporal realization with memory~\cite{GoswamiBarvarBera2026MultiTimeStates}.

Which preparations should define the absence of entanglement between two events? The usual choice for spatial states is local operations and classical communication (LOCC). It prepares the same separable states as local operations and shared randomness (LOSR), the preparation by which Werner introduced classically correlated states~\cite{Werner1989EPRHiddenVariable}, so that the two need not be distinguished there. Between events, however, communication cannot be taken for granted. A message from $A$ can reach $B$ only if $B$ lies in the future of $A$, whereas the causal relation of the two events may be unknown or indefinite. Moreover, a message is itself a temporal correlation between the events. It can even entangle them, as in the main text, where $B$ receives only the outcome of a measurement made at $A$. Therefore, separability of spacetime states has to be defined by LOSR, as in the entanglement theory developed for parties who cannot communicate~\cite{Buscemi2012AllEntangledNonlocal,SchmidEtAl2023LOSREntanglement}.

The source in the common past can carry out such a preparation. It draws a label $i$ with probability $p_i$ and, conditional on that draw, independently prepares one carrier in $\rho_A^{(i)}$ and the other in $\sigma_B^{(i)}$ (Fig.~\ref{fig:common_past}). The interference term for that draw then factorizes into $\Tr[V\rho_A^{(i)}]\Tr[W\sigma_B^{(i)}]$, and averaging gives exactly the separable state in Eq.~\eqref{eqn:separable}. The same convex set on the event Hilbert spaces appears in the separable marginal problem of Jia, Song, and Kaszlikowski~\cite{JiaSongKaszlikowski2023SpaceTimeMarginal} and in Jia and Xiao's definition for Hermitian Margenau--Hill operators~\cite{JiaXiao2026SpatiotemporalEntanglement}. Conversely, given any decomposition in Eq.~\eqref{eqn:separable}, the source knows what to send on each draw of $i$, without specifying where and when the two carriers are received.

\twocolumngrid

\clearpage
\onecolumngrid
\endgroup
\counterwithout{equation}{section}
\setcounter{section}{0}
\setcounter{secnumdepth}{2}
\renewcommand{\thesection}{\Roman{section}}
\renewcommand{\thesubsection}{\Alph{subsection}}
\makeatletter
\let\@sectioncntformat\@seccntformat
\def\@hangfrom@section#1#2#3{\@hangfrom{#1#2}\MakeTextUppercase{#3}}
\makeatother
\begin{center}
  {\bf\large Supplemental Material for}\\[0.5ex]
  {\bf\large ``Testing temporal order, memory, and entanglement with quantum states over spacetime''}\\[1.5ex]
  Seok Hyung Lie\\[0.4ex]
  {\small\itshape Department of Physics, Ulsan National Institute of Science and Technology (UNIST), Ulsan 44919, Republic of Korea\par}
\end{center}
\begin{faqnote}
Frequently asked questions about the main text are answered at the end, in Sec.~\ref{SM:faq} (p.~\pageref{SM:faq}), which can be read first.
\end{faqnote}

\begingroup
  \let\SMcontentsline\contentsline
  \def\contentsline#1#2#3#4{}
  \RenewDocumentCommand{\ref}{s m}{\getrefnumber{#2}}
  \tableofcontents
  \addtocontents{toc}{\protect\let\protect\contentsline\protect\SMcontentsline}
\endgroup
\clearpage

\section{Localized norm characterization of spacetime states}\label{SM:localized_norm}
Maximizing over local contractions gives a norm that characterizes spacetime states and will be used in the proof of Theorem~\ref{thm:monogamy}.
\begin{lemma} \label{lem:interfero_max}
    A bipartite operator $\rho_{AB}$ is a spacetime state if and only if $\Tr\rho_{AB}=1$ and $\norm{\rho_{AB}}_{\loc}=1$, where
    \begin{equation}
        \norm{\rho_{AB}}_{\loc}:=\max_{\norm{N}_\infty,\norm{M}_\infty\leq1}\abs{\Tr[(N_A\otimes M_B)\rho_{AB}]}.
    \end{equation}
\end{lemma}
\begin{proof}
For a contraction $N=UDV^\dag$ in singular value form, the operators $U(D\pm i\sqrt{\mds{1}-D^2})V^\dag$ are unitary and have average $N$. Applying this decomposition to both local contractions and using the triangle inequality shows that the maximum equals the maximum over local unitaries. The two identity operators attain $|\Tr\rho_{AB}|=1$ for a normalized state, giving the claimed equivalence with Definition~\ref{def:interfero_state}.
\end{proof}

\section{Proof of Theorem~\ref{thm:directed_QSOT_charac}}\label{SM:directed_charac_proof}
\sectiongraphic{%
    \includegraphics[trim=30260sp 0 0 16215sp]{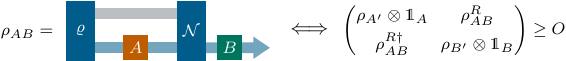}}
\begin{proof}
Suppose first that $\rho_{AB}$ has an $A\to B$ realization. Purify its initial state to $\ket{\phi}$ and dilate its channel to an isometry $V$, carrying the purifying system along. The output $\ket{\chi}=V\ket{\phi}$ purifies $\rho_B$, just as $\ket{\phi}$ purifies $\rho_A$. The left product obeys
\begin{equation}\label{eqn:left_product_pairing}
    \Tr[(M\otimes L)(\cN\star_L\sigma)]=\Tr[L\cN(M\sigma)].
\end{equation}
Thus for arbitrary local operators $X,Y$, the correlator $\Tr[(X\otimes Y)\rho_{AB}]$ equals $\Tr[Y_B V X_A\dyad{\phi}V^\dag]=\bra{\chi}Y_B V X_A\ket{\phi}$, with identities on the environments understood. Cauchy--Schwarz applied to $Y_B^\dag\ket{\chi}$ and $V X_A\ket{\phi}$ gives
\begin{equation}\label{eqn:directed_cs}
    \abs{\Tr[(X\otimes Y)\rho_{AB}]}^2
    \leq \Tr[\rho_A X^\dag X]\,\Tr[\rho_B YY^\dag].
\end{equation}
In the bases of Eq.~\eqref{eqn:reshuffling}, vectorize an operator $M$ on $S$ as $\ket{\Gamma_M}_{S'S}:=(\mds{1}_{S'}\otimes M)\ket{\Gamma}_{S'S}$, where $\ket{\Gamma}_{S'S}:=\sum_i\ket{i}_{S'}\ket{i}_S$. For the two local operators take
\[
    \ket{x}:=\ket{\Gamma_{\overline X}}_{A'A},\qquad
    \ket{y}:=\ket{\Gamma_{Y^{\T}}}_{B'B}.
\]
The entrywise conjugate $\overline X$ and the transpose $Y^{\T}$ give $\braket{x}{i,j}=X_{ji}$ and $\braket{l,k}{y}=Y_{lk}$, the coefficients paired by the reshuffling in Eq.~\eqref{eqn:reshuffling}. Thus Eq.~\eqref{eqn:directed_cs} has left-hand side $|c|^2$ and right-hand side $ab$, where
\[
\begin{aligned}
    c&:=\Tr[(X\otimes Y)\rho_{AB}]=\sum_{i,j,k,l}X_{ji}\bra{i,k}\rho_{AB}\ket{j,l}Y_{lk}=\bra{x}\rho^R_{AB}\ket{y},\\
    a&:=\Tr[\rho_A X^\dag X]=\bra{x}(\rho_{A'}\otimes\mds{1}_A)\ket{x},\\
    b&:=\Tr[\rho_B YY^\dag]=\bra{y}(\rho_{B'}\otimes\mds{1}_B)\ket{y}.
\end{aligned}
\]
For fixed $\ket{x},\ket{y}$, the quadratic form of the block matrix in Eq.~\eqref{eqn:block_positivity} on $s\ket{x}\oplus t\ket{y}$ is $a|s|^2+2\Re(\overline{s}\,t c)+b|t|^2$. Thus it is nonnegative for all complex $s,t$ exactly when the scalar matrix $\left(\begin{smallmatrix}a&c\\\overline c&b\end{smallmatrix}\right)$ is positive semidefinite. Its diagonal entries $a,b$ are nonnegative because the marginals are density operators, and Eq.~\eqref{eqn:directed_cs} gives $ab-|c|^2\geq0$ for its determinant. Hence the quadratic form is nonnegative. Taking $s=t=1$ and varying $X,Y$ tests every vector $\ket{x}\oplus\ket{y}$ in the direct sum, proving Eq.~\eqref{eqn:block_positivity}.

Conversely, positivity of the block matrix in Eq.~\eqref{eqn:block_positivity} gives the contraction $K$ in Eq.~\eqref{eqn:contraction_cond}~\cite{zhang2011matrix}. If either marginal has a zero eigenvalue, then $a=0$ or $b=0$ whenever $\ket{x}$ or $\ket{y}$ lies in the kernel of its diagonal block. The bound $|c|^2\leq ab$ then gives $\bra{x}\rho^R_{AB}\ket{y}=0$, so one can obtain $K$ by inverting the square roots of the diagonal blocks on their supports and extending the resulting contraction by zero. Take $T:=K^{\T}:A'A\to B'B$ and the canonical purifications
\begin{equation}\label{eqn:canonical_marginal_purifications}
    \ket{\alpha}=\ket{\Gamma_{\rho_A^{1/2}}}_{A'A}=(\mds{1}_{A'}\otimes\rho_A^{1/2})\ket{\Gamma}_{A'A},\qquad
    \ket{\beta}=\ket{\Gamma_{\rho_B^{1/2}}}_{B'B}=(\mds{1}_{B'}\otimes\rho_B^{1/2})\ket{\Gamma}_{B'B}.
\end{equation}
In components, the factorization in Eq.~\eqref{eqn:contraction_cond} reads $\bra{i,k}\rho_{AB}\ket{j,l}=\sum_{r,s}(\rho_A^{1/2})_{ir}T_{sk,rj}(\rho_B^{1/2})_{sl}$. Pairing these coefficients with $X_{ji}Y_{lk}$ gives
\begin{equation}\label{eqn:directed_moment_identity}
    \Tr[(X\otimes Y)\rho_{AB}]
       =\bra{\beta}(\mds{1}_{B'}\otimes Y)\,T\,(\mds{1}_{A'}\otimes X)\ket{\alpha}.
\end{equation}
At $X=Y=\mds{1}$ the left-hand side of Eq.~\eqref{eqn:directed_moment_identity} is $\Tr\rho_{AB}=1$, so $\bra{\beta}T\ket{\alpha}=1$. Both vectors are normalized and $T$ is a contraction, so $T\ket{\alpha}=\ket{\beta}$.

Choose an isometry $J:A'A\to FB$ for an auxiliary space $F$ of sufficient dimension. With $E_B=B'\oplus F$, define
\begin{equation}\label{eqn:defect_isometry}
    \widetilde V\ket{x}=T\ket{x}\oplus J(\mds{1}-T^\dag T)^{1/2}\ket{x}.
\end{equation}
The squared norms of the two components sum to $\braket{x}{x}$, so $\widetilde V$ is an isometry. Its second component vanishes on $\ket{\alpha}$ because $\norm{T\ket{\alpha}}=1$. The output on that input is therefore $\ket{\beta}\oplus0$. Since a local $Y$ preserves both environment sectors, Eq.~\eqref{eqn:left_product_pairing} gives the correlators in Eq.~\eqref{eqn:directed_moment_identity} for this realization. Product operators span the operator space, proving that its reduced state is $\rho_{AB}$. Finally, enlarging the two environments to equalize the total input and output dimensions extends $\widetilde V$ to a unitary. This gives a unitary realization of $\rho_{AB}$ with the canonical purification $\psi^\rho=\dyad{\alpha}$ of $\rho_A$ as its input. The input and output environments can have dimensions $L/|A|$ and $L/|B|$, respectively, with $L$ given by Eq.~\eqref{eqn:dilation_dimension_bound}.
\end{proof}

\section{Computational cost and memory compatibility}\label{SM:computational_cost}
\subsection{Compatibility tests and reconstruction costs}\label{SM:reconstruction_cost}
For a unit trace operator $\rho$, we first check Hermiticity of the block matrix $\mathcal B_{A\to B}(\rho)$ in Eq.~\eqref{eqn:block_positivity}. Its off-diagonal blocks are adjoints of one another, so only the marginals need checking. Once Hermiticity holds, $\rho$ is compatible with $A\to B$ precisely when the smallest eigenvalue is nonnegative. Indeed, positivity of the block matrix makes its diagonal blocks positive, so both marginals are density operators, as required by Theorem~\ref{thm:directed_QSOT_charac}. With $a=|A|$ and $b=|B|$, the matrix has order $m=a^2+b^2$, so standard dense diagonalization costs $O(m^3)$ arithmetic operations and $O(m^2)$ storage~\cite{GolubVanLoan2013MatrixComputations}.

Set $S_A:=\rho_{A'}^{1/2}\otimes\mds{1}_A$ and $S_B:=\rho_{B'}^{1/2}\otimes\mds{1}_B$. When the test succeeds, Eq.~\eqref{eqn:contraction_cond} gives $\rho_{AB}^R=S_AKS_B$ for a contraction $K$. Inverting the square roots on their supports selects the canonical contraction
\begin{equation}\label{eqn:canonical_contraction}
    K_0=S_A^+\rho_{AB}^R S_B^+,
\end{equation}
where $+$ denotes the Moore--Penrose inverse. Substituting the factorization gives $K_0=\Pi_A K\Pi_B$, with support projectors $\Pi_A=S_A^+S_A$ and $\Pi_B=S_BS_B^+$. These projectors cannot increase the norm of $K$. Since $S_A\Pi_A=S_A$ and $\Pi_BS_B=S_B$, we also recover $S_AK_0S_B=\rho_{AB}^R$ for singular as well as full-rank marginals.

For $T=K_0^{\T}$, the isometry in Eq.~\eqref{eqn:defect_isometry} uses $b^2$ output dimensions for $B'B$ and at most $a^2$ more for the second component $J(\mds{1}-T^\dag T)^{1/2}$ with domain $A'A$. To extend it to a unitary, the total dimension $L$ must be divisible by $a$ and $b$, since the environment dimensions are $L/a$ and $L/b$. Thus it suffices to take the smallest common multiple of $a$ and $b$ that is at least $m$,
\begin{equation}\label{eqn:dilation_dimension_bound}
    L=\operatorname{lcm}(a,b)
      \left\lceil\frac{a^2+b^2}{\operatorname{lcm}(a,b)}\right\rceil.
\end{equation}
Since $L<m+\operatorname{lcm}(a,b)$ and $\operatorname{lcm}(a,b)\leq ab\leq m/2$, the unitary has order below $3m/2$. Hence we can compute the support inverses and the square root in the second component by diagonalization and complete the isometry to a unitary using the remaining columns of a full QR factorization~\cite{GolubVanLoan2013MatrixComputations}, all within the arithmetic and storage bounds of the directional test. For $a=b=d$, each environment has dimension $2d$, and testing and reconstruction together take $O(d^6)$ operations and $O(d^4)$ storage. These counts assume fixed precision. Resolving eigenvalues near zero, in the test or in the support inverses, can, however, require higher precision.

Goswami, Barvar, and Bera~\cite{GoswamiBarvarBera2026MultiTimeStates} pose the compatibility question as a search over ordered quantum combs~\cite{ChiribellaDArianoPerinotti2009QuantumNetworks,PollockEtAl2018NonMarkovian}. At $p=1$ their Eq.~(85) reduces to our $\star_L$ product, and their Eq.~(98) requires the comb to reproduce $\rho_{AB}$. In the positive process convention of Eq.~\eqref{eqn:process_constraints}, an $A\to B$ process has the form $W=Q_{A_IA_OB_I}\otimes\mds{1}_{B_O}$, where
\begin{equation}\label{eqn:ordered_comb_completion}
    Q\geq O,\qquad
    \Tr_{B_I}Q=\rho_{A_I}^{\T}\otimes\mds{1}_{A_O},
\end{equation}
and $\rho_{A_I}$ is the input marginal copied to $A_I$. The shadow of $W$, given by Eq.~\eqref{eqn:process_shadow}, must equal $\rho_{AB}$. The Hermitian variable $Q$ has order $a^2b$, hence $a^4b^2$ real parameters before the affine constraints. For $a=b=d$, one dense diagonalization of a candidate $Q$ of order $d^3$ takes $O(d^9)$ operations. By contrast, the direct test uses a matrix of order $2d^2$ already fixed by $\rho$.

For a mixture of orders, let $\sigma$ and $\rho-\sigma$ be the unnormalized $A\to B$ and $B\to A$ components. Since the block matrix depends real-linearly on its argument, testing for such a split is a semidefinite program (SDP),
\begin{equation}\label{eqn:causal_completion_sdp}
    \mathcal B_{A\to B}(\sigma)\geq O,\qquad \mathcal B_{B\to A}(\rho-\sigma)\geq O,
\end{equation}
where $\mathcal B_{B\to A}$ is formed by interchanging $A$ and $B$. Each block matrix has order $m$, and the complex $ab\times ab$ variable $\sigma$ has $2a^2b^2$ real parameters before the marginal Hermiticity constraints. For a feasible split, the two traces are nonnegative and sum to one, giving the mixing weights. Each component of positive trace is directed after normalization. At zero trace both positive marginals vanish, so positivity of the full block matrix forces its off-diagonal block to vanish. This block is the reshuffling of the component, so the component itself vanishes.

\subsection{When initial environmental correlations are required}\label{SM:memory_compatibility}
An initially uncorrelated environment is possible precisely when $\rho_{AB}=\cE\star_L\rho_A$ for some channel $\cE:A\to B$. For a fixed supplied $\rho_{AB}$, this is the SDP
\begin{equation}\label{eqn:memoryless_compatibility}
    C\geq O,\qquad \Tr_B C=\mds{1}_A,\qquad
    (\rho_A\otimes\mds{1}_B)C^{\T_A}=\rho_{AB},
\end{equation}
where $C$ is the Choi matrix of $\cE$. These constraints specialize Sheng's channel compatibility test~\cite{Sheng2026NoCommonProcess} to one setting with one outcome and apply also to singular $\rho_A$. At full rank the constraint on $C^{\T_A}$ in Eq.~\eqref{eqn:memoryless_compatibility} fixes $C=C_\rho$ in Eq.~\eqref{eqn:uncorrelated_choi}, and $\Tr_B C_\rho=(\rho_A^{-1}\rho_A)^{\T}=\mds{1}_A$ leaves only positivity to check. If an $A\to B$ realization exists, infeasibility certifies that every such realization requires initial system--environment correlations, as for $\zeta^{(t)}$ in either direction when $0<|t|\leq1/2$. Conversely, feasibility establishes existence of an uncorrelated realization.

\subsection{Comparison with mixtures of memoryless states}\label{SM:memoryless_mixtures}
\sectiongraphic{%
    \includegraphics{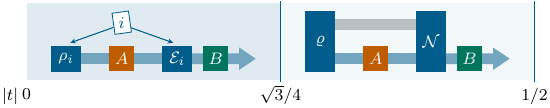}}
A hidden classical label that selects both the preparation and the channel yields a convex mixture of memoryless states $\cE\star_L\rho_A$. For the FP product, the memoryless states generate a cone introduced in Ref.~\cite{HoogstederRieraCalsamigliaWinter2026OptimalTransport}. Deciding membership in this cone is NP-hard in general, and the cone admits no finite semidefinite representation for outputs $B=A'R$ with $A'$ a copy of $A$, $d=|A|\geq2$, $r=|R|\geq2$, and $d+r>5$~\cite{HoogstederRiera2026ConeNPHard}. Moreover, it excludes the maximally entangled state~\cite{HoogstederRiera2026ConeHierarchies}. These results do not conflict with Theorem~\ref{thm:directed_QSOT_charac}, since they concern mixtures of memoryless states, whereas Theorem~\ref{thm:directed_QSOT_charac} instead allows the environment to be initially correlated with the system in an arbitrary quantum state, as when one share of an entangled pair is held for the later event (\EMref{EM:common_past}), and its test is the positivity of a single block matrix.

A hidden classical label is the same resource as a separable initial state. Indeed, for $\varrho_{AE_A}=\sum_ip_i\rho^{(i)}_A\otimes\sigma^{(i)}_{E_A}$, Definition~\ref{def:directed_qsot} gives the mixture $\sum_ip_i\,\cE_i\star_L\rho^{(i)}_A$ with the channels $\cE_i(X)=\Tr_{E_B}\cN(X\otimes\sigma^{(i)})$, and conversely the environment can store the label. For processes, such a realization defines classical memory, and entanglement of the process matrix between the input of the first event and the remaining systems is a witness of quantum memory~\cite{GiarmatziCosta2021QuantumMemory}. The spacetime state alone can already witness it. Let the environment hold a system $R$ in a joint state $\varrho_{AR}$ with the input, and let the channel carry the input unchanged to a copy $A'$ of $A$, so that the later event is $B=A'R$. Since the \jami operator of the identity channel is the swap operator, Definition~\ref{def:directed_qsot} gives
\begin{equation}\label{eqn:held_environment_state}
    \rho_{AB}=(\varrho_{AR}\otimes\mds{1}_{A'})(\swap_{AA'}\otimes\mds{1}_R).
\end{equation}
\begin{proposition}\label{prop:quantum_memory}
    The $A\to B$ state $\rho_{AB}$ of Eq.~\eqref{eqn:held_environment_state} is a convex mixture of memoryless states $\cE\star_L\rho_A$ if and only if $\varrho_{AR}$ is separable.
\end{proposition}
\begin{proof}
If $\varrho_{AR}=\sum_ip_i\rho^{(i)}_A\otimes\sigma^{(i)}_R$, the channels $\cE_i(X)=X\otimes\sigma^{(i)}$ have \jami operators $\swap_{AA'}\otimes\sigma^{(i)}_R$, so that $\rho_{AB}=\sum_ip_i\,\cE_i\star_L\rho^{(i)}_A$. Conversely, let $\rho_{AB}=\sum_ip_i\,\cE_i\star_L\psi_i$ with $p_i>0$, where the inputs $\psi_i=\dyad{\psi_i}$ can be taken pure because the left product is linear in its input. By Eq.~\eqref{eqn:left_product_pairing}, the correlators of the state in Eq.~\eqref{eqn:held_environment_state} are $\Tr[(M\otimes L)\rho_{AB}]=\Tr[L(M\otimes\mds{1}_R)\varrho_{AR}]$, with $A'$ identified with $A$. Hence $\Tr[(U\otimes U^\dag\otimes\mds{1}_R)\rho_{AB}]=1$ for every unitary $U$ on $A$. Each term of the mixture is a spacetime state, whose interference terms have modulus at most one, and must therefore attain this value as well. For an isometry $V_i:A\to A'RE$ that dilates $\cE_i$, Eq.~\eqref{eqn:left_product_pairing} then gives
\begin{equation}
    \bra{\psi_i}V_i^\dag(U^\dag\otimes\mds{1}_{RE})V_iU\ket{\psi_i}=1.
\end{equation}
This is an inner product of two unit vectors, so $V_iU\ket{\psi_i}=(U\otimes\mds{1}_{RE})V_i\ket{\psi_i}$. Since the unitaries span the operators on $A$, the same relation holds with $U$ replaced by an arbitrary operator $M$. Taking $M$ that annihilate $\ket{\psi_i}$ shows $V_i\ket{\psi_i}=\ket{\psi_i}\otimes\ket{\theta_i}$ for a vector $\ket{\theta_i}$ on $RE$, and $M=\dyad{\phi}{\psi_i}$ then gives $V_i\ket{\phi}=\ket{\phi}\otimes\ket{\theta_i}$ for every $\ket{\phi}$. Therefore $\cE_i(X)=X\otimes\sigma^{(i)}$ with $\sigma^{(i)}=\Tr_E\dyad{\theta_i}$, and the marginals on $B$ give $\varrho_{AR}=\sum_ip_i\psi_i\otimes\sigma^{(i)}$.
\end{proof}
If we choose an entangled state $\varrho_{AR}$ for the input and its environment, the resulting $A\to B$ state lies outside the convex hull of the memoryless states and therefore cannot be realized with a hidden classical label. The Hermitian part of the state in Eq.~\eqref{eqn:held_environment_state} is the operator by which Ref.~\cite{HoogstederRiera2026ConeNPHard} embeds the separable states in a face of the FP cone. Taking Hermitian parts of a mixture thus gives a second proof of Proposition~\ref{prop:quantum_memory} from the result of that work, whereas the proof above needs only the bound of Definition~\ref{def:interfero_state}. Hence deciding whether a hidden classical label suffices includes the separability problem, which is the origin of the hardness of the FP cone.

The family $\zeta^{(t)}$ of Eq.~\eqref{eqn:t_family} locates this separation inside its directed range $|t|\leq1/2$.
\begin{proposition}\label{prop:classical_label_threshold}
    The state $\zeta^{(t)}_{AB}$ is a convex mixture of memoryless $A\to B$ states $\cE\star_L\rho_A$ if and only if $|t|\leq\sqrt{3}/4$. The same holds for the direction $B\to A$.
\end{proposition}
Thus a hidden classical label accounts for the non-Hermitian coherence of $\zeta^{(t)}$ up to $|t|=\sqrt{3}/4\simeq0.433$ (Fig.~\ref{fig:state-classification}), whereas for $\sqrt{3}/4<|t|\leq1/2$ every realization with a fixed order requires an environment entangled with the input.
\begin{proof}
We first derive an affine upper bound on $\Re\bra{01}\rho\ket{10}$ for memoryless $A\to B$ states $\rho$ in terms of the real parts of the diagonal entries on $\ket{00}$ and $\ket{01}$. To be tight at $\zeta^{(\sqrt{3}/4)}$, the bound must be saturated by each component of the mixture that realizes this state in the converse below. In the first component, amplitude damping leaves the input $\ket{0}$ in $\ket{0}$ with probability $p=3/4$. For general $p$ the two diagonal entries are $p$ and $1-p$ and the coefficient of $\dyad{01}{10}$ is $\sqrt p$, so the bound must be tangent to $\sqrt p$ at $p=3/4$, which fixes its value and slope along this family. The other components have diagonal entries $0$ and $1/4$ and coefficient $\sqrt{3}/8$ of $\dyad{01}{10}$, and equality there fixes the remaining coefficient. Let $\rho=\cE\star_L\dyad{\psi}$ be a memoryless $A\to B$ state of two qubits with a pure input. We show that
\begin{equation}\label{eqn:classical_label_witness}
    \Re\bra{01}\rho\ket{10}\leq\frac{\sqrt{3}}{12}\qty\big(1+6\Re\bra{00}\rho\ket{00}+2\Re\bra{01}\rho\ket{01}).
\end{equation}
Both sides are invariant under conjugation by $D\otimes D$ for diagonal unitaries $D$, which maps memoryless states to memoryless states, so we may take $\ket{\psi}=\psi_0\ket{0}+\psi_1\ket{1}$ with $\psi_0,\psi_1\geq0$. Let $V:A\to BE$ be an isometry that dilates $\cE$, and define vectors on $E$ by $V\ket{a}=\sum_b\ket{b}\otimes\ket{v_{ab}}$ and $V\ket{\psi}=\sum_b\ket{b}\otimes\ket{\chi_b}$, so that $\ket{\chi_b}=\psi_0\ket{v_{0b}}+\psi_1\ket{v_{1b}}$. Then $\bra{ab}\rho\ket{a'b'}=\psi_a\braket{\chi_{b'}}{v_{a'b}}$. Since $V$ is an isometry, $\braket{v_{a0}}{v_{a0}}+\braket{v_{a1}}{v_{a1}}=1$ for $a=0,1$ and $\braket{v_{00}}{v_{10}}+\braket{v_{01}}{v_{11}}=0$. With these relations a direct expansion gives
\begin{equation}\label{eqn:classical_label_sos}
\begin{aligned}
    \frac{1+6\Re\bra{00}\rho\ket{00}+2\Re\bra{01}\rho\ket{01}}{4}&-\sqrt{3}\,\Re\bra{01}\rho\ket{10}\\
    &=\norm{\psi_0\ket{v_{00}}+\frac{\psi_1}{2}\ket{v_{10}}-\frac{\sqrt{3}\,\psi_0}{2}\ket{v_{11}}}^2
     +\norm{\frac{\sqrt{3}\,\psi_0}{2}\ket{v_{10}}-\frac{\psi_1}{2}\ket{v_{11}}}^2.
\end{aligned}
\end{equation}
The sum of squared norms proves Eq.~\eqref{eqn:classical_label_witness} for pure inputs. The left-hand side of Eq.~\eqref{eqn:classical_label_sos} is affine in $\rho$, so it remains nonnegative under convex mixtures. Decomposing a mixed input into pure states gives such a mixture, since $\cE\star_L\rho_A$ is linear in $\rho_A$ for fixed $\cE$. Hence Eq.~\eqref{eqn:classical_label_witness} holds for every convex mixture of memoryless $A\to B$ states. For $\zeta^{(t)}$, the diagonal entries for $\ket{00}$ and $\ket{01}$ are both $1/4$, so the inequality reduces to $t\leq\sqrt{3}/4$. Since $(Z\otimes\mds{1})\zeta^{(t)}(Z\otimes\mds{1})=\zeta^{(-t)}$ for the Pauli operator $Z$, the same bound holds for $-t$.

Conversely, we realize $\zeta^{(\sqrt{3}/4)}$ as a mixture of two kinds of memoryless states. The first applies an amplitude damping channel to the input $\dyad{0}$. It carries the coherence $\dyad{01}{10}$ but has diagonal weight only on $\ket{00}$ and $\ket{01}$. The second kind consists of three measure-and-prepare states indexed by a phase $\varphi$, which supply the diagonal weight on $\ket{10}$ and $\ket{11}$. Let $\cE_1$ be the amplitude damping channel with Kraus operators $\frac{\sqrt{3}}{2}\dyad{0}+\dyad{1}$ and $\frac{1}{2}\dyad{1}{0}$. For a phase $\varphi$, let $\ket{\psi_\varphi}=(\ket{0}+\sqrt{3}e^{i\varphi}\ket{1})/2$, and let $\cE_\varphi$ measure in the computational basis and prepare $\ket{1}$ for the outcome $0$ and $(\ket{0}+e^{i\varphi}\ket{1})/\sqrt{2}$ for the outcome $1$. Then
\begin{align}
    \cE_1\star_L\dyad{0}&=\dyad{0}\otimes\qty(\frac{3}{4}\dyad{0}+\frac{1}{4}\dyad{1})+\frac{\sqrt{3}}{2}\dyad{01}{10},\\
    \frac{1}{3}\sum_{\varphi}\cE_\varphi\star_L\dyad{\psi_\varphi}&=\frac{1}{4}\dyad{01}+\frac{3}{8}\qty\big(\dyad{10}+\dyad{11})+\frac{\sqrt{3}}{8}\dyad{01}{10},
\end{align}
where the sum runs over $\varphi\in\{0,2\pi/3,4\pi/3\}$. In the second line, the coefficient of $\dyad{0}{1}$ in the input and that of $\dyad{1}{0}$ in the state prepared for outcome $1$ have opposite phases, so their product contributes $\sqrt{3}/8$ to $\dyad{01}{10}$ for every $\varphi$. The coefficient of $\dyad{10}{01}$ vanishes for every $\varphi$ because outcome $0$ prepares $\dyad{1}$. The remaining off-diagonal terms carry a factor $e^{\pm i\varphi}$, except for $\dyad{00}{11}$, which carries $e^{-2i\varphi}$. Three equally spaced phases cancel all of them, whereas two opposite phases would leave $\dyad{00}{11}$. Mixing the first state with weight $1/3$ and the second with weight $2/3$ gives $\zeta^{(\sqrt{3}/4)}$. Conjugation by $Z\otimes\mds{1}$ then gives $\zeta^{(-\sqrt{3}/4)}$, and mixtures of the two cover every $|t|\leq\sqrt{3}/4$. Finally, exchanging the two events and applying the Pauli operator $X$ to each leaves $\zeta^{(t)}$ unchanged and maps memoryless $A\to B$ states to memoryless $B\to A$ states, which gives the statement for $B\to A$.
\end{proof}
If the hidden label may also select the order of the events, memoryless realizations reach further. For example, $\zeta^{(1/2)}$ is the equal mixture of four memoryless states, namely the identity channel from $A$ to $B$ with input $\dyad{0}$, the identity channel from $B$ to $A$ with input $\dyad{1}$, and the product states $\dyad{01}$ and $\dyad{10}$.

\section{Proof of Example~\ref{ex:acausal_state}}\label{SM:acausal_example}
\sectiongraphic{%
    \includegraphics{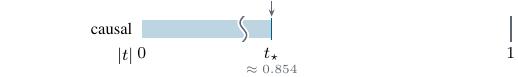}}
The proof has three steps. First, $\zeta^{(t)}_{AB}$ is a spacetime state throughout the range $|t|\leq1$. Indeed, for arbitrary qubit unitaries $V$ and $W$,
\begin{align}
    \abs{\Tr[(V\otimes W)\zeta^{(t)}_{AB}]}
    &=\abs{\frac{\Tr[V]\Tr[W]}4+tV_{10}W_{01}} \nonumber\\
    &\leq
    \sqrt{\abs{\frac{\Tr[V]}2}^2+|t||V_{10}|^2}
    \sqrt{\abs{\frac{\Tr[W]}2}^2+|t||W_{01}|^2}
    \leq1,
\end{align}
where the last step uses $|t|\leq1$ together with $\abs{\Tr[V]/2}^2+|V_{10}|^2\leq1$ and the analogous inequality for $W$; indeed, for a qubit unitary, $|V_{00}|=|V_{11}|$ and $|V_{00}|^2+|V_{10}|^2=1$, so $\abs{\Tr[V]/2}^2\leq(|V_{00}|^2+|V_{11}|^2)/2=1-|V_{10}|^2$.

We next derive a tight causal witness, an inequality obeyed by every causal two-qubit state. The witness bounds the modulus of the coherence between $\ket{01}$ and $\ket{10}$ by a weighted sum of the real parts of the diagonal entries, with weight $\alpha$ on $00$ and $11$ and weight $\beta$ on $01$ and $10$. On $\zeta^{(t)}$ this sum equals $(\alpha+\beta)/2$, which is the threshold that the witness certifies. For a normalized directed state $\sigma$ of either order, the proof bounds $\abs{\bra{01}\sigma\ket{10}}$ from above by $(1+|z|)/2$, where the parameter $z$, defined below, is determined by the two marginals of $\sigma$. Taking $\alpha\geq\beta$, we also obtain the lower bound $\beta+(\alpha-\beta)z^2$ on the weighted sum. It therefore suffices to choose the weights so that this quadratic lies above $(1+|z|)/2$ throughout $|z|\leq1$. At $|z|=1/\sqrt2$ the quadratic equals $(\alpha+\beta)/2$ for every choice of weights. Tangency there minimizes $(\alpha+\beta)/2$ subject to this condition and gives
\begin{equation}
    t_\star:=\frac{2+\sqrt2}{4},\qquad
    \alpha:=\frac{4+3\sqrt2}{8},\qquad
    \beta:=\frac{4+\sqrt2}{8}.
\end{equation}
We claim that every possibly subnormalized directed two-qubit state $\sigma_{AB}$ satisfies
\begin{equation} \label{eqn:tight_causal_witness}
    \abs{\bra{01}\sigma_{AB}\ket{10}}
    \leq \alpha\Re(q_{00}+q_{11})
    +\beta\Re(q_{01}+q_{10}),
    \qquad q_{ik}:=\bra{ik}\sigma_{AB}\ket{ik}.
\end{equation}
By homogeneity it suffices to consider a normalized directed state $\sigma$. Let $x=\Tr[Z\sigma_A]=\cos(2a)$ and $y=\Tr[Z\sigma_B]=\cos(2b)$, where $a,b\in[0,\pi/2]$ and $Z$ is the Pauli operator. In either direction, Eq.~\eqref{eqn:directed_cs} applied to the Hermitian operators $Z-x\mds{1}$ and $Z-y\mds{1}$ gives
\begin{equation}
    \abs{\Tr[(Z\otimes Z)\sigma]-xy}
        \leq\sqrt{(1-x^2)(1-y^2)}.
\end{equation}
Thus $\Re\Tr[(Z\otimes Z)\sigma]\geq\cos(2a+2b)$. Writing $D(\sigma)$ for the right-hand side of Eq.~\eqref{eqn:tight_causal_witness} and $z=\cos(a+b)$ gives
\begin{equation}\label{eqn:witness_lower_bound}
    D(\sigma)=\frac{\alpha+\beta}{2}+\frac{\alpha-\beta}{2}\Re\Tr[(Z\otimes Z)\sigma]
       \geq \beta+(\alpha-\beta)z^2\geq\frac{1+|z|}{2}.
\end{equation}
In the last inequality of Eq.~\eqref{eqn:witness_lower_bound}, subtracting $(1+|z|)/2$ from $\beta+(\alpha-\beta)z^2$ gives $(\alpha-\beta)(|z|-1/\sqrt2)^2$. For $A\to B$, Eq.~\eqref{eqn:directed_cs} with $X=\dyad{1}{0}$ and $Y=\dyad{0}{1}$ bounds $|\bra{01}\sigma\ket{10}|$ by $\cos a\cos b$. For $B\to A$ it bounds the same element by $\sin a\sin b$. Both products are at most $(1+|z|)/2$, since $\cos(a-b)\leq1$. This proves the witness, including for singular marginals. Real linearity of $D$ and the triangle inequality then extend it to causal mixtures. Each diagonal entry of $\zeta^{(t)}$ is $1/4$, so causality requires $|t|\leq D(\zeta^{(t)})=(\alpha+\beta)/2=t_\star$.

It remains to show that this bound is tight. For $|t|\leq t_\star$, define
\begin{equation}
\begin{split}
    \sigma^{(t)}_{AB}:={}&\frac{1+\sqrt2}{4}\dyad{00}
    +\frac14\qty(\dyad{01}+\dyad{10})
    +\frac{1-\sqrt2}{4}\dyad{11}
    +t\dyad{01}{10}.
\end{split}
\label{eqn:directed_threshold_state}
\end{equation}
Its two marginals are $\operatorname{diag}(t_\star,1-t_\star)$. With rows on $A'A$ and columns on $B'B$, let
\begin{equation}
\begin{split}
    K_t:={}&\frac1{\sqrt2}\qty(
        \dyad{00}+\ket{00}\bra{11}
        +\ket{11}\bra{00}-\dyad{11})
        +\frac{t}{t_\star}\dyad{01}.
\end{split}
\end{equation}
On $\operatorname{span}\{\ket{00},\ket{11}\}$, $K_t$ acts as a Hadamard matrix. It multiplies $\ket{01}$ by $t/t_\star$ and annihilates $\ket{10}$, so $\norm{K_t}_\infty\leq1$ for $|t|\leq t_\star$. Direct substitution gives
\begin{equation}
    (\sigma^{(t)}_{AB})^R
    =(\sigma_{A'}^{1/2}\otimes\mds{1}_A)K_t
      (\sigma_{B'}^{1/2}\otimes\mds{1}_B),
\end{equation}
and Theorem~\ref{thm:directed_QSOT_charac} shows that $\sigma^{(t)}_{AB}$ is an $A\to B$ spacetime state. Let $G:=(X_A\otimes X_B)\swap_{AB}$ and $\mcal G(M):=GMG^\dag$. Swapping the two events reverses the direction, while the local Pauli operators preserve it, so $\mcal G(\sigma^{(t)}_{AB})$ is $B\to A$ directed. The map $\mcal G$ exchanges the coefficients of $\dyad{00}$ and $\dyad{11}$ and fixes the other three terms in Eq.~\eqref{eqn:directed_threshold_state}. Therefore,
\begin{equation}
    \zeta^{(t)}_{AB}
    =\frac12\sigma^{(t)}_{AB}
    +\frac12\mcal G(\sigma^{(t)}_{AB}),
\end{equation}
which proves causality for $|t|\leq t_\star$ and completes the proof of Example~\ref{ex:acausal_state}.

\section{Process shadows and complete spacetime states}\label{SM:process_shadows}
Where a subsection concerns a particular part of Fig.~\ref{fig:state-classification}, that part is reproduced below its title.
\subsection{Shadow map and interferometric probabilities}\label{SM:shadow_map}
\sectiongraphic{%
    \includegraphics[trim=17103sp 17103sp 0 14538sp]{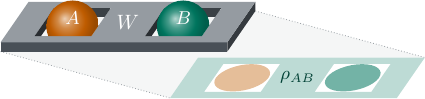}}
We first recall how a process matrix determines a spacetime state~\cite{LieKwon2025Interferometry}. We use the basis-independent version of process matrices, known as \emph{process operators} \cite{barrett2021cyclic}. A process operator $\cW$ on $A_IA_OB_IB_O$ gives the probability of local completely positive (CP) outcomes $\cE:A_I\to A_O$ and $\cF:B_I\to B_O$ through
\begin{equation}
    \Pr(\cE,\cF)=\Tr[(J[\cE]\otimes J[\cF])\cW]=\Tr[(C[\cE]\otimes C[\cF])W],
\end{equation}
where $J[\cE]=\sum_{ij}\dyad{i}{j}_{A_I}\otimes\cE(\dyad{j}{i})_{A_O}$, and similarly for $J[\cF]$. The second expression makes the transpose convention explicit through $W:=\cW^{\T_{A_IB_I}}$ and $C[\cE]:=J[\cE]^{\T_{A_I}}$, for which $W\geq O$ and $C[\cE]\geq O$ for CP maps. Normalization requires the probability to equal one for all local trace-preserving maps.

These normalization conditions have a finite linear description \cite{OreshkovCostaBrukner2012NoCausalOrder,AraujoEtAl2015Witnessing}. With ${}_XW:=(\mds{1}_X/|X|)\otimes\Tr_XW$, and successive subscripts denoting successive trace-and-replace operations, the valid process matrices are precisely those satisfying
\begin{equation} \label{eqn:process_constraints}
\begin{gathered}
    W\geq O,\qquad \Tr W=|A_O||B_O|,\\
    {}_{B_IB_O}W={}_{A_OB_IB_O}W,\qquad
    {}_{A_IA_O}W={}_{A_IA_OB_O}W,\\
    W={}_{A_O}W+{}_{B_O}W-{}_{A_OB_O}W.
\end{gathered}
\end{equation}

With a shared ancilla, local CP outcomes can induce a joint map that does not factor into local maps. Adjoining a density operator $\eta_{X_AX_B}$, prepared independently of the process, gives the process matrix $W\otimes\eta^{\T}\otimes\mds{1}$ on the enlarged laboratories, with $\eta^{\T}$ on the ancilla inputs and the identity on the ancilla outputs, which again satisfies Eq.~\eqref{eqn:process_constraints}. For CP outcomes $\cE$ and $\cF$ of the enlarged laboratories, tracing out the ancilla leaves the probability $\Tr[C[\cM]W]$ of the CP map $\cM(X):=\Tr_{X_AX_B}[(\cE\otimes\cF)(X\otimes\eta)]$ that they induce from $A_IB_I$ to $A_OB_O$, where $C[\cM]:=J[\cM]^{\T_{A_IB_I}}$.

Identify $A_I$ with $A_O$ and $B_I$ with $B_O$ in fixed bases, and the output systems with the events $A$ and $B$. The \emph{trivial tester}, in which neither laboratory disturbs its system, is then the pair of identity channels. Its Choi matrix is $\Gamma:=\Gamma_{A_IA_O}\otimes\Gamma_{B_IB_O}$, where $\Gamma_{A_IA_O}:=\dyad{\Gamma}_{A_IA_O}$ with $\ket{\Gamma}=\sum_i\ket{ii}$, and normalization gives $\Tr[\Gamma W]=1$. Consider an outcome whose induced map $\cM$ has a single Kraus operator of the form $\sqrt p\,(\mds{1}+\Delta/2)$ on $AB$, with $p>0$. We call the outcome \emph{coherently close} to the trivial tester if it admits such a representation with $\norm{\Delta}_\infty\ll1$. For arbitrary $\Delta$, $C[\cM]=(\id_{A_IB_I}\otimes\cM)(\Gamma)$ gives its probability
\begin{align}
    \Pr(\cM)&=p\qty(1+\Re\Tr[\Delta\cW^{(1)}])
    +\frac p4\Tr[(\mds{1}_{A_IB_I}\otimes \Delta)\Gamma
        (\mds{1}_{A_IB_I}\otimes \Delta^\dag)W], \label{eqn:process_weak_expansion}\\
    \cW^{(1)}&:=\Tr_{A_IB_I}[\Gamma W]
    =\Tr_{A_IB_I}[S\cW]. \label{eqn:process_shadow}
\end{align}
Here $\cW^{(1)}$ is an operator on $A_OB_O$, that is, on the events $AB$, and the two partial traces in Eq.~\eqref{eqn:process_shadow} agree by partial transposition on the inputs, with $S:=\swap_{A_IA_O}\otimes\swap_{B_IB_O}$. In the probability expansion of Eq.~\eqref{eqn:process_weak_expansion}, the terms linear in $\Delta$ and $\Delta^\dag$ combine into a real part because $\Gamma$ and $W$ are Hermitian. The trace containing both $\Delta$ and $\Delta^\dag$ is quadratic. Thus $\cW^{(1)}$ determines the first-order change $p\Re\Tr[\Delta\cW^{(1)}]$ in the outcome probability around the trivial tester~\cite{LieKwon2025Interferometry}. We call $\cW^{(1)}$ the \emph{shadow} of the process and the linear map $W\mapsto\cW^{(1)}$ the \emph{shadow map}.

In the interferometer of the main text, a control selects between leaving both events undisturbed and applying the local unitaries $V_A$ and $W_B$, and is then measured in the $\ket{\pm}$ basis. As each laboratory acts only once, we distribute the control as a pair of carriers in the state $(\ket{00}+\ket{11})/\sqrt2$. Each laboratory applies its unitary conditioned on its carrier and measures the carrier in the $\ket{\pm}$ basis. Local signs $s_A$ and $s_B$ induce the Kraus operator $(\mds{1}+s_As_B\,V_A\otimes W_B)/(2\sqrt2)$, and grouping them by their product gives
\begin{equation}\label{eqn:interferometric_map}
    \cM_\pm(X)=\frac14(\mds{1}\pm V_A\otimes W_B)X(\mds{1}\pm V_A\otimes W_B)^\dag ,
\end{equation}
as for a single control qubit prepared in $\ket{+}$. The maps in Eq.~\eqref{eqn:interferometric_map} give the probability in Eq.~\eqref{eqn:process_weak_expansion} with $p=1/4$ and a deviation $\Delta=\pm2V_A\otimes W_B$ that is not small, with the relative phase absorbed into $V_A$ as $e^{i\theta}V_A$. The quadratic term of Eq.~\eqref{eqn:process_weak_expansion} is one quarter of the joint probability of the local unitary channels with Kraus operators $V_A$ and $W_B$. Normalization fixes this probability at one, so the quadratic term contributes $1/4$, giving
\begin{equation}\label{eqn:process_interference_probability}
    \Pr(\pm)=\frac{1\pm\Re\Tr[(V_A\otimes W_B)\cW^{(1)}]}2.
\end{equation}
This is the fringe of the main text, so that the shadow is the operator $\rho_{AB}$ of Eq.~\eqref{eqn:interference_term} for an experiment described by a process matrix. It is a spacetime state, since $\Tr\cW^{(1)}=\Tr[\Gamma W]=1$ and nonnegative probabilities at every phase of $V_A$ bound the modulus of its interference terms by one.

The two experiments read the same operator in different ways. In the weak measurement considered above, the selected outcome is described by a trace-decreasing map. Its probability gives the linear response after neglecting the quadratic term of Eq.~\eqref{eqn:process_weak_expansion}. The interferometer is implemented deterministically, by unitaries conditioned on the control and a control measurement that keeps both outcomes, so that $\cM_++\cM_-$ is a channel. Which outcome occurs is random, but Eq.~\eqref{eqn:process_interference_probability} is exact, because normalization fixes the quadratic term that the weak measurement neglects. The interferometer thus measures exactly the operator that governs the first-order change in the probability of every outcome coherently close to the trivial tester.

We call the shadow of a valid process a \emph{process shadow}. Which spacetime states are process shadows, and what does a shadow reveal about its process? As a first example, the causally nonseparable Oreshkov--Costa--Brukner (OCB) process \cite{OreshkovCostaBrukner2012NoCausalOrder} has the positive process matrix
\begin{equation}
    W_{\rm OCB}=\frac14\left[\mds{1}
    +\frac{Z_{A_O}Z_{B_I}+Z_{A_I}X_{B_I}Z_{B_O}}{\sqrt2}\right].
\end{equation}
Using $\Tr_I[\Gamma_{IO}(M_I\otimes N_O)]=M^{\T}N$ in Eq.~\eqref{eqn:process_shadow} gives
\begin{equation}
    \rho_{\rm OCB}=\frac14\left[\mds{1}_{AB}
    +\frac{Z_A\otimes(Z_B-iY_B)}{\sqrt2}\right].
\end{equation}
Both marginals are maximally mixed, and the singular values of $\rho_{\rm OCB}^R$ are $1/2,1/2,0,0$. Thus $K=2\rho_{\rm OCB}^R$ is a contraction. The same holds in the reverse direction, so Theorem~\ref{thm:directed_QSOT_charac} shows that this shadow is bidirected. A causally nonseparable process, even one that violates a causal inequality~\cite{OreshkovCostaBrukner2012NoCausalOrder}, can therefore have a causal shadow. Conversely, an acausal shadow certifies that its process is causally nonseparable (Lemma~\ref{lem:ordered_shadow}).

\subsection{Shadows of ordered and causally separable processes}\label{SM:ordered_shadows}
\sectiongraphic{%
    \includegraphics[trim=0 0 0 16906sp]{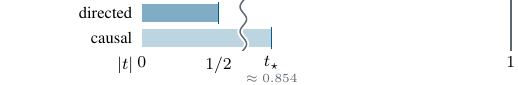}}
\begin{lemma}\label{lem:ordered_shadow}
A bipartite operator is $A\to B$ directed if and only if it is the shadow of an $A\prec B$ ordered process, that is, of a valid process with $W={}_{B_O}W$. Consequently, the causal states are exactly the shadows of causally separable processes, and a process whose shadow is acausal is causally nonseparable.
\end{lemma}
\begin{proof}
An $A\prec B$ process has the comb form of Eq.~\eqref{eqn:ordered_comb_completion}, and every such comb is realized by preparing a state $\varrho_{AE}$ of $A_I$ and a memory $E$, applying the local operation at $A$, applying a channel $\mcal N:A_OE\to B_I$, and applying the local operation at $B$ \cite{ChiribellaDArianoPerinotti2009QuantumNetworks}. Inserting the interferometric operations of the main text into this realization, with the memory carried along, gives the interference term $\Tr[W_B\mcal N((V_A\otimes\mds{1}_E)\varrho)]=\Tr[(V_A\otimes W_B)\Tr_E[\mcal N\star_L\varrho]]$ by Eq.~\eqref{eqn:left_product_pairing}. The process matrix reproduces the probabilities of its realization, so by Eq.~\eqref{eqn:process_interference_probability} the shadow of $W$ has the same interference terms for all local unitaries; since product unitaries span the bipartite operator space, the shadow equals $\Tr_E[\mcal N\star_L\varrho]$, which is $A\to B$ directed by Definition~\ref{def:directed_qsot}. Conversely, a directed realization $(\varrho_{AE_A},\mcal N:AE_A\to BE_B)$ defines an $A\prec B$ process by discarding $E_B$, and the same computation identifies its shadow with $\rho_{AB}$. The shadow map is linear, so convex mixtures of $A\prec B$ and $B\prec A$ processes have causal shadows, and every causal state arises in this way.
\end{proof}
For the family $\zeta^{(t)}$ of Eq.~\eqref{eqn:t_family}, the exact directed and causal thresholds are given in the \EMref{EM:bidirected_neutral} and \SMref{SM:acausal_example}, respectively.

\subsection{The exact process shadow boundary}\label{SM:acausal_shadow}
\sectiongraphic{%
    \includegraphics{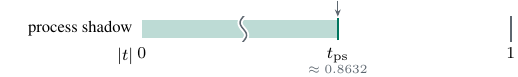}}
The two-qubit state $\zeta^{(t)}$ of Eq.~\eqref{eqn:t_family} is a process shadow exactly when
\begin{equation}\label{eqn:process_shadow_boundary}
 |t|\leq t_{\rm ps},\qquad t_{\rm ps}\simeq0.86320065 .
\end{equation}
For a fixed $t$, we ask whether there is a positive semidefinite matrix $W$ on the four qubit registers $A_IA_OB_IB_O$ that satisfies the normalization conditions of Eq.~\eqref{eqn:process_constraints} and has shadow $\zeta^{(t)}$. We determine the largest positive $t$ in two steps. First we construct one such $W$. Then we use the directions in which its quadratic form vanishes to obtain an upper bound on $t$ for every process with a shadow in this family.

\emph{Which symmetries preserve the shadow?} The only term that varies in $\zeta^{(t)}=\mds{1}_{AB}/4+t\dyad{01}{10}$ is the coherence between $\ket{01}$ and $\ket{10}$. A common phase rotation $U_\theta\otimes U_\theta$, with $U_\theta=\operatorname{diag}(1,e^{i\theta})$, gives both kets the same phase. Interchanging the events and then flipping both bits returns each ket to itself. Complex conjugation in the computational basis also leaves the coherence unchanged, since $t$ is real.

On the four registers, the corresponding rotation acts by $\overline U_\theta$ on each input and $U_\theta$ on each output. Let $\Pi$ interchange the laboratories and then apply $X$ on all four registers. Both unitaries fix the Choi matrix $\Gamma$ of the two identity channels, so conjugating $W$ induces the transformations just described on its shadow $\Tr_{A_IB_I}[\Gamma W]$. Complex conjugation of $W$ likewise conjugates its shadow. Each transformation preserves positivity and the process normalization conditions. Thus if an extension exists, averaging it over these transformations gives an invariant extension with the same shadow.

To write these invariant candidates explicitly, expand $4W$ in Pauli strings in the register order $A_IA_OB_IB_O$, with $I$ the one-qubit identity. The trace condition $\Tr W=4$ fixes the identity coefficient of $4W$ to one. The normalization conditions allow nonidentity terms supported on $A_I$, $A_IB_I$, $A_OB_I$, $A_IA_OB_I$, or their images under interchange of the laboratories~\cite{OreshkovCostaBrukner2012NoCausalOrder}. On each support, phase invariance permits $Z$ factors or one pair of factors in the $X,Y$ plane, possibly accompanied by $Z$. Reality selects the combination $XX+YY$ for two inputs and $XX-YY$ for an input and an output. The four listed supports therefore contribute $1,2,2,4$ independent coefficients, respectively. Writing $[P]=P+\Pi P\Pi^\dag$ to include the partner of a string $P$, we obtain
\begin{equation}\label{eqn:explicit_process_family}
\begin{split}
 4W={}&\mds{1}+a[ZIII]+b[ZZZI]+e[IZZI]+cZIZI+h(XIXI+YIYI)\\
      &{}+g[IXXI-IYYI]+m[XZXI+YZYI]+k[ZXXI-ZYYI]+l[XXZI-YYZI].
\end{split}
\end{equation}
The shadow map sends a Pauli product $P_I\otimes P_O$ at one laboratory to $P_I^\T P_O$. Applying this rule to the strings above, the $ZZ$ and local $Z$ terms vanish when $c=-2e$ and $2l=a-b$, respectively. Matching the Hermitian and anti-Hermitian parts of $t\dyad{01}{10}$ gives $h+2g=t$ and $2(k-m)=t$. Thus five coefficients remain free at fixed $t$. To compare candidates at different $t$, we use $T=2t$ for the prescribed coherence and $w,x,y,z,v$ for the five free coordinates,
\[
 T=2t,\quad w=1-2(a-b),\quad x=2(h+2m),\quad y=2(h-2m),\quad z=1-2(a+b)+4e,\quad v=1+2(a+b)+4e .
\]

\emph{Testing the positivity of a candidate.} Under the common phase rotation, a basis ket $\ket{a_Ia_Ob_Ib_O}$ acquires the phase $e^{i\theta(a_O+b_O-a_I-b_I)}$. We call the integer in the exponent its charge. An invariant $W$ has zero matrix elements between different charges, so we can test positivity in one sector at a time. The five sectors, from charge $-2$ to $+2$, have dimensions $1,4,6,4,1$. The two one-dimensional sectors give the same scalar $2-(z+v)/2$ in $4W$.

The unitary $\Pi$ interchanges the charge $+1$ and $-1$ sectors, so it suffices to test the $4\times4$ restriction of $4W$ to charge $+1$. Denote this matrix by $Q$. We label the four-bit kets by their binary values, starting at zero. In the ordered basis $(\ket{1},\ket{4},\ket{7},\ket{13})$, $Q$ is
\begin{equation}\label{eqn:shadow_charge_one}
 Q=\begin{pmatrix}
 p&0&C&d\\
 0&q&-d&-x/2\\
 C&-d&r&(x+y)/2\\
 d&-x/2&(x+y)/2&(w+z)/2
 \end{pmatrix},\qquad
 \begin{gathered}
 p=1+(w-z)/2,\quad q=2-(w+v)/2,\\
 r=1+(v-w)/2,\quad C=T-y/2,\quad d=(1-w)/2 .
 \end{gathered}
\end{equation}
In the six-dimensional charge-zero sector, $\ket{0}-\ket{15}$ is an eigenvector of $4W$ with eigenvalue one. Denote by $H$ the $5\times5$ matrix of the quadratic form of $4W$ on the orthogonal complement of this vector within the sector. We use the ordered basis $(\ket{3},\ket{9},\ket{12},\ket{0}+\ket{15},\ket{6})$, leaving the fourth vector unnormalized. Thus an extension exists at the given $t$ precisely if the five free coordinates can be chosen so that $Q\geq O$, $H\geq O$, and $2-(z+v)/2\geq0$. To construct one, split $H$ after its first three basis vectors. When the leading $3\times3$ block $A$ is positive definite, $H\geq O$ holds precisely when the $2\times2$ Schur complement $G$ is positive semidefinite. In this basis,
\begin{equation}\label{eqn:shadow_charge_zero}
\begin{gathered}
 H=\begin{pmatrix}A&B\\B^\T&E\end{pmatrix},\qquad
 A=\begin{pmatrix}2-w&x&0\\x&z&0\\0&0&w\end{pmatrix},\quad
 B=\begin{pmatrix}-2d&0\\-x&0\\2d&y\end{pmatrix},\quad
 E=\begin{pmatrix}2&2T-y\\2T-y&v\end{pmatrix},\\
 G=E-B^\T A^{-1}B=
 \begin{pmatrix}4-1/w-z/D&2T-y/w\\2T-y/w&v-y^2/w\end{pmatrix},
 \qquad D=(2-w)z-x^2 .
\end{gathered}
\end{equation}

\emph{Constructing a candidate endpoint.} We look for an extension at which positivity is saturated in both of the nontrivial blocks. For $H$, we impose $A>O$ and $G=0$, giving two independent null directions. For $Q$, we impose one null direction. These rank conditions select a candidate whose optimality we will test against all processes. On the branch with $N=-4w^2+8w-2\ne0$, the three entries of $G=0$ determine $z,y,v$ in terms of $w,x,T$,
\begin{equation}\label{eqn:shadow_face}
 N=-4w^2+8w-2,\qquad z=(4w-1)x^2/N,\qquad y=2Tw,\qquad v=4T^2w .
\end{equation}
On this surface, singularity of $Q$ is expressed by $f(w,x,T)=0$, where $f=N^2\det(2Q)$. The factor $N^2$ clears the denominators because $z$ occurs in only two diagonal entries of $Q$. To turn a null direction of $Q$ into a bound on $T$ alone, we also ask that varying either remaining free coordinate, $w$ or $x$, leave $f$ unchanged to first order at fixed $T$. The equations for our candidate are therefore
\begin{equation}\label{eqn:shadow_root}
 f=\partial_w f=\partial_x f=0 .
\end{equation}
These equations have a solution $(w_0,x_0,T_0)$ near $(0.29342435,0.04653061,1.72640129)$. Section~\ref{SM:shadow_arithmetic} isolates it in a rational cube and verifies the following strict inequalities there. At the root, $N>0$ justifies the substitution~\eqref{eqn:shadow_face}, and $0<w<2$ and $D>0$ give $A>O$. Thus $G=0$ gives $H\geq O$. The first three pivots of $Q$ are $p>0$, $q>0$, and $r-C^2/p-d^2/q>0$. Its last pivot is zero because $f=0$, so $Q$ is positive semidefinite of rank three. Finally, $2-(z+v)/2>0$ in the one-dimensional sectors. This gives a process with shadow $\zeta^{(T_0/2)}$.

\emph{Why every process obeys the same upper bound.} At the candidate endpoint let $n=(n_1,n_2,n_3,1)^\T$ span the kernel of $Q$. The two columns of $K=\left(\begin{smallmatrix}-A_0^{-1}B_0\\\mds{1}_2\end{smallmatrix}\right)$ span the kernel of $H$, where the subscript zero denotes evaluation at the endpoint. Now hold $n$ and $K$ fixed and evaluate $n^\T Qn$ and $K^\T H K$ on any invariant process with a shadow in the family. The first is nonnegative, the second is positive semidefinite, and both vanish at the candidate.

We seek a positive matrix $M$ such that the sum $L=\Tr(MK^\T H K)+n^\T Qn$ depends only on $T$. Then $L\geq0$ will bound $T$ independently of the five free coordinates of the process. To cancel the dependence on $z,v,y$, take the following weights, evaluating every quantity on the right at the candidate endpoint,
\begin{equation}\label{eqn:shadow_multipliers}
 M=\begin{pmatrix}\lambda&\mu/2\\\mu/2&\nu\end{pmatrix},\quad
 \lambda=\frac{(n_1^2-1)D^2}{2x^2},\qquad
 \nu=\frac{n_2^2-n_3^2}{2},\qquad
 \mu=wn_3(1-n_1)-2y\nu .
\end{equation}
The bounds in Sec.~\ref{SM:shadow_arithmetic} give $M>O$ and $\beta:=-2(\mu+n_1n_3)>0$. With these fixed weights, we claim that for every candidate
\begin{equation}\label{eqn:process_upper_witness}
    L=\beta(T_0-T).
\end{equation}

To prove the identity, first vary the process coordinates at the endpoint. Differentiating the Schur complement gives $K^\T(\mathrm dH)K=\mathrm dG$ there, and hence $\mathrm dL=\Tr(M\,\mathrm dG)+n^\T(\mathrm dQ)n$. Inserting Eq.~\eqref{eqn:shadow_multipliers} cancels the coefficients of $\mathrm dz,\mathrm dv,\mathrm dy$.

It remains to vary $w$ and $x$. On the surface~\eqref{eqn:shadow_face} at fixed $T$, these variations keep $G=0$. At the endpoint $Q$ has rank three, so its adjugate is a nonzero multiple of $nn^\T$. Hence the differential of $f=N^2\det(2Q)$ there is a nonzero multiple of $n^\T(\mathrm dQ)n$. The stationarity equations~\eqref{eqn:shadow_root} make it vanish for both variations. Any induced changes of $z,v,y$ already have zero coefficients in $\mathrm dL$, so the coefficients of $\mathrm dw,\mathrm dx$ vanish as well.

Only the coefficient of $\mathrm dT$ remains. Reading it from Eqs.~\eqref{eqn:shadow_charge_one} and~\eqref{eqn:shadow_charge_zero} gives $2(\mu+n_1n_3)=-\beta$. The entries of $Q$ and $H$ are affine in all six coordinates, and $M,K,n$ are fixed. Thus $L$ is affine everywhere. Its slope and its value $L=0$ at the endpoint prove Eq.~\eqref{eqn:process_upper_witness} for all candidates, including those off the surface~\eqref{eqn:shadow_face}.

For every process with shadow $\zeta^{(t)}$, averaging preserves $t$ and gives an invariant process with $L\geq0$. Thus $T\leq T_0$, with equality for the process constructed above. Conjugating its input and output at laboratory $A$ by $Z$ changes the sign of the coherence in the shadow. Mixtures of these two endpoint processes realize every intermediate value. Hence $t_{\rm ps}=T_0/2$, proving Eq.~\eqref{eqn:process_shadow_boundary}. \hyperref[SM:shadow_polynomial]{The last subsection} determines the minimal polynomial of $4t_{\rm ps}^2$ and shows why $t_{\rm ps}$ has degree $88$ over $\bQ$ and admits no expression in radicals.

\subsection{Separation of completeness from the shadow property}\label{SM:shadow_separation}
\sectiongraphic{%
    \includegraphics[trim=0 0 0 16906sp]{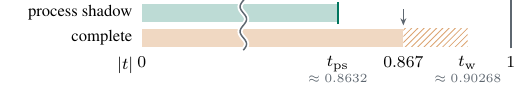}}
Every process shadow is also complete. Indeed, the process enlarged by an arbitrary shared density operator $\eta_{X_AX_B}$ is valid (Sec.~\ref{SM:shadow_map}), and Eq.~\eqref{eqn:process_shadow} gives its shadow as $\cW^{(1)}\otimes\eta_{X_AX_B}$, which is therefore a spacetime state on $AX_A$ and $BX_B$.

The exact boundary in Eq.~\eqref{eqn:process_shadow_boundary} excludes a process at $t=867/1000$. To prove completeness there, write the local unitaries in the qubit bases. Their blocks $U_{ij}=\bra{i}U\ket{j}$ and $V_{ij}=\bra{i}V\ket{j}$ act on the respective ancillas. Substituting Eq.~\eqref{eqn:t_family} into the interference term for a shared ancilla in state $\eta$ and tracing over the two qubits first gives
\[
 \Tr[(U\otimes V)(\zeta_{AB}^{(t)}\otimes\eta)]
 =\Tr\!\left[\left(\frac14\sum_{i,j=0}^1 U_{ii}\otimes V_{jj}
              +t\,\bra{10}(U\otimes V)\ket{01}\right)\eta\right]
 =\Tr[B_t\eta],
\]
where $\bra{10}(U\otimes V)\ket{01}=U_{10}\otimes V_{01}$ and
\begin{equation}\label{eqn:family_ancilla_amplitude}
 B_t=\frac14(U_{00}+U_{11})\otimes(V_{00}+V_{11})
       +t\,U_{10}\otimes V_{01}.
\end{equation}
It suffices to prove $\mds{1}-\Re B_{0.867}\geq O$ for every $U,V$, since a local phase can rotate any interference term onto the positive real axis. Here $\Re B=(B+B^\dag)/2$.

The required operator inequality follows from a finite sum-of-squares identity with positive definite Gram matrices $G_\lambda$,
\begin{equation}\label{eqn:complete_sos}
 \mds{1}-\Re B_{0.867}=\sum_{\lambda}\mathbf f_\lambda^\dag G_\lambda\mathbf f_\lambda ,
 \qquad G_\lambda>O .
\end{equation}
Each term on the right-hand side is positive semidefinite for all $U$ and $V$. Indeed, with $C_\lambda=G_\lambda^{1/2}$ and $f_{\lambda j}$ the entries of the operator-valued column $\mathbf f_\lambda$,
\[
 \mathbf f_\lambda^\dag G_\lambda\mathbf f_\lambda
 =\sum_r h_{\lambda r}^\dag h_{\lambda r}\geq O,\qquad
 h_{\lambda r}=\sum_j(C_\lambda)_{rj}f_{\lambda j}.
\]
Thus $G_\lambda=C_\lambda^\dag C_\lambda$ is the Gram matrix of the columns of $C_\lambda$, which collect the coefficients of each $f_{\lambda j}$ in the operators $h_{\lambda r}$.

We construct $\mathbf f_\lambda$ from tensor products of operators on the two ancillas. The factor on $X_A$ is the identity, one of the four operators $U_{ij}=\bra{i}U\ket{j}$, or its adjoint $U_{ij}^\dag$. The factor on $X_B$ is chosen in the same way from $V$. We label each product by $(a,b)$, with $a$ specifying the factor on $X_A$ and $b$ the factor on $X_B$. In either position, $0$ denotes the identity, $1,2,3,4$ correspond to $ij=00,01,10,11$, respectively, and a minus sign denotes the adjoint. For example, $(3,2)$ denotes $U_{10}\otimes V_{01}$, the operator multiplying $t$ in $B_t$. Thus $(-3,-2)$ denotes its adjoint $U_{10}^\dag\otimes V_{01}^\dag$.

The polynomial $\mds{1}-\Re B_{0.867}$ on the left-hand side of Eq.~\eqref{eqn:complete_sos} is invariant under $U\mapsto e^{i\theta}U$, $V\mapsto e^{-i\theta}V$, and under simultaneous conjugation of the two event qubits by $\operatorname{diag}(1,e^{i\varphi})$. Under these transformations each product acquires a phase factor $e^{i(\lambda_1\theta+\lambda_2\varphi)}$. We call the integers $\lambda_1$ and $\lambda_2$ its \emph{phase charges}. To compute $\lambda_2$, recall that the blocks are numbered in the order $00,01,10,11$. Thus for a nonzero label $a$, the two binary digits of $|a|-1=2i+j$ give the row $i$ and column $j$ of the block. The diagonal conjugation multiplies this block by $e^{i(i-j)\varphi}$ and its adjoint by $e^{-i(i-j)\varphi}$. Hence the factor labeled $a$ contributes $q(a)=\operatorname{sgn}(a)(i-j)$ to $\lambda_2$, with $q(0)=0$ for the identity. The product labeled $(a,b)$ then has charge pair $\lambda=(\lambda_1,\lambda_2)=(\operatorname{sgn}(a)-\operatorname{sgn}(b),q(a)+q(b))$. Averaging over the two angles allows the Gram matrix to be chosen block diagonal in the charge pairs. Indeed, suppose that the left-hand side of Eq.~\eqref{eqn:complete_sos} has a Gram representation on the full list of products with a positive semidefinite Gram matrix. The average preserves the left-hand side and cancels every cross term $P^\dag Q$ for which $P$ and $Q$ have different charge pairs, while each diagonal block remains positive semidefinite. Of the $21$ charge pairs in the full list, the identity verified below uses only the seven pairs $(0,0)$, $(0,\pm1)$, $(0,\pm2)$, and $(\pm1,0)$.

Order the products with a given charge pair lexicographically by $(a,b)$. At $U=V=\mds{1}$, the left-hand side of Eq.~\eqref{eqn:complete_sos} vanishes. For the identity to hold with positive definite $G_\lambda$, every entry of $\mathbf f_\lambda$ must therefore vanish there as well. Accordingly, from each product that evaluates to the identity at $U=V=\mds{1}$, subtract the first such product with the same charge pair and omit the resulting zero entry. These differences and the products evaluating to zero form the column $\mathbf f_\lambda$ in the same order.

For example, the products with charge $\lambda=(1,0)$ have labels $(0,-4),(0,-1),(1,0),(4,0)$ in lexicographic order. All four evaluate to the identity at $U=V=\mds{1}$, so subtracting the first product, $\mds{1}\otimes V_{11}^\dag$, from the other three gives
\[
 \mathbf f_{(1,0)}=\begin{pmatrix}
   \mds{1}\otimes(V_{00}^\dag-V_{11}^\dag)\\
   U_{00}\otimes\mds{1}-\mds{1}\otimes V_{11}^\dag\\
   U_{11}\otimes\mds{1}-\mds{1}\otimes V_{11}^\dag
 \end{pmatrix}.
\]

In these bases the Gram matrices $G_\lambda$ have common denominator $32000$, so we multiply both sides of Eq.~\eqref{eqn:complete_sos} by $32000$ to compare integer coefficients. Expand both sides and collect the $U$ and $V$ factors separately, since they act on different ancillas. Then eliminate the $k=1$ terms using the unitarity identities
\[
 \sum_{k=0}^1 U_{ki}^\dag U_{kj}=\delta_{ij}\mds{1},\qquad
 \sum_{k=0}^1 U_{ik}U_{jk}^\dag=\delta_{ij}\mds{1}
\]
and the corresponding identities for $V$. The reduced right-hand side has constant term $32000$. The four products $U_{ii}\otimes V_{jj}$ and their adjoints all have coefficient $-4000$, while $U_{10}\otimes V_{01}$ and its adjoint each have coefficient $-13872$. All other coefficients vanish, giving precisely $32000(\mds{1}-\Re B_{0.867})$ by Eq.~\eqref{eqn:family_ancilla_amplitude}. Moreover, the leading principal minors of each of the seven Gram matrices are positive, so each $G_\lambda$ is positive definite. Since the identity uses only the unitarity of $U$ and $V$ and commutation between laboratories, it applies in every ancillary dimension.

Consequently $\zeta^{(t)}$ is complete for $|t|\leq867/1000$ by convexity and local unitary symmetry. For $t_{\rm ps}<|t|\leq867/1000$ it is complete yet is not a process shadow.

For each charge pair $\lambda=(\lambda_1,\lambda_2)$, write $M_{\lambda_1,\lambda_2}=32000G_\lambda$ in the lexicographic basis above. Symmetry determines the upper triangle from the lower triangle printed here. In the direct sums, the coordinates of the first block precede those of the second.
\begingroup
\small
\setlength{\arraycolsep}{2.4pt}
\[
M_{0,0}=\left(\begin{array}{@{}*{12}{r}@{}}
2656&&&&&&&&&&&\\
0&7101&&&&&&&&&&\\
125&0&508&&&&&&&&&\\
0&2398&0&811&&&&&&&&\\
-799&2521&-82&852&2052&&&&&&&\\
-1212&-6926&54&-2340&-2105&14604&&&&&&\\
0&0&0&0&0&-1818&1613&&&&&\\
0&0&0&0&0&-1045&-499&2380&&&&\\
0&0&0&0&0&-54&-79&304&401&&&\\
0&0&0&0&0&-6946&2082&0&0&7119&&\\
0&0&0&0&0&-2349&704&0&0&2405&814&\\
0&0&0&0&0&-2048&0&-836&-171&2459&831&2053
\end{array}\right).
\]
\[
\begin{aligned}
 M_{0,-1}&=\left(\begin{array}{@{}*{4}{r}@{}}
1958&&&\\
0&186&&\\
2007&-645&4362&\\
677&-97&1160&557
\end{array}\right)\oplus\left(\begin{array}{@{}*{4}{r}@{}}
5568&&&\\
1594&685&&\\
2459&831&2395&\\
-836&-171&0&235
\end{array}\right),\\[3pt]
 M_{0,1}&=\left(\begin{array}{@{}*{4}{r}@{}}
5395&&&\\
1363&762&&\\
2521&852&2457&\\
-799&-82&0&237
\end{array}\right)\oplus\left(\begin{array}{@{}*{4}{r}@{}}
2028&&&\\
0&144&&\\
2082&-499&3931&\\
704&-79&1115&530
\end{array}\right).
\end{aligned}
\]
\[
 M_{-1,0}=\left(\begin{array}{@{}*{3}{r}@{}}
356&&\\
197&131&\\
-675&-332&1370
\end{array}\right),\quad
 M_{1,0}=\left(\begin{array}{@{}*{3}{r}@{}}
924&&\\
-274&82&\\
-443&132&213
\end{array}\right),\quad
 M_{0,-2}=\operatorname{diag}(489,577),\quad M_{0,2}=\operatorname{diag}(642,559).
\]
\endgroup

\subsection{Testing for a process shadow with no-signaling channels}\label{SM:ns_test}
\sectiongraphic{%
    \includegraphics[trim=0 0 0 16906sp]{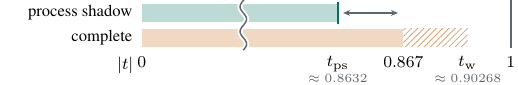}}
Write $\ket{\Gamma}:=\ket{\Gamma}_{A_IA_O}\ket{\Gamma}_{B_IB_O}$, so that $\Gamma=\dyad{\Gamma}$, and for an operator $Z$ on $A_OB_O$ set $\ket{\Gamma_Z}:=(\mds{1}_{A_IB_I}\otimes Z)\ket{\Gamma}$. Pairing Eq.~\eqref{eqn:process_shadow} with $Z$ gives
\begin{equation}\label{eqn:shadow_pairing}
    \Tr[Z\cW^{(1)}]=\bra{\Gamma}W\ket{\Gamma_Z}.
\end{equation}
Since the vectors $\ket{\Gamma_Z}$ span $A_IA_OB_IB_O$, the row $\bra{\Gamma}W$ is determined by the shadow $\rho:=\cW^{(1)}$. Explicitly, with $\ket{r}:=(\mds{1}_{A_IB_I}\otimes\rho^\dag)\ket{\Gamma}$ one has $\braket{r}{\Gamma_Z}=\Tr[Z\rho]$, so that
\begin{equation}\label{eqn:shadow_row}
    W\ket{\Gamma}=\ket{r},\qquad \bra{\Gamma}W\ket{\Gamma}=\braket{\Gamma}{r}=\Tr\rho=1.
\end{equation}
For a channel $\cN$ on $AB$ with Kraus operators $\{N_k\}$, identified with a channel from $A_IB_I$ to $A_OB_O$, the Choi matrix in the present convention is $C[\cN]=\sum_k\dyad{\Gamma_{N_k}}$, and therefore
\begin{equation}\label{eqn:quadratic_test_identity}
    \sum_k\abs{\Tr[N_k\rho]}^2=\sum_k\abs{\braket{r}{\Gamma_{N_k}}}^2=\bra{r}C[\cN]\ket{r},
\end{equation}
which depends only on the channel. The channel is no-signaling if $\Tr_A\circ\cN=\cN_B\circ\Tr_A$ and $\Tr_B\circ\cN=\cN_A\circ\Tr_B$ for channels $\cN_A$ and $\cN_B$, that is, $\Tr_{A_O}C[\cN]=\mds{1}_{A_I}\otimes C[\cN_B]$ and $\Tr_{B_O}C[\cN]=C[\cN_A]\otimes\mds{1}_{B_I}$. The Hermitian operators satisfying these normalized partial trace constraints form the affine hull of the products $C[\cE]\otimes C[\cF]$ of local channel Choi matrices. To see this, expand about a product of completely depolarizing channels. A local variation of a channel Choi matrix is a Hermitian operator with vanishing partial trace over the output. Changes in either factor and tensor products of two such changes span the allowed joint variations. Moreover, the linear normalization conditions on $W$ in Eq.~\eqref{eqn:process_constraints} are equivalent to $\Tr[NW]=1$ for every $N$ in this affine hull. Consequently $\Tr[C[\cN]W]=1$ for every valid process $W$ and every no-signaling channel $\cN$, and conversely a positive operator $N$ with $\Tr[NW]=1$ for all valid $W$ is the Choi matrix of a no-signaling channel. For a single normalized state, Sheng's process-domination criterion~\cite{Sheng2026NoCommonProcess} gives the equivalence of (i) and (ii) below. The duality between process matrices and no-signaling channels~\cite{ChiribellaDArianoPerinottiValiron2013QuantumComputations,MilzQuintino2024Transformations} expresses the same condition as the channel test in (iii).

\begin{theorem}\label{thm:ns_shadow}
Let $\rho_{AB}$ be an operator with $\Tr\rho_{AB}=1$ and let $\ket{r}:=(\mds{1}_{A_IB_I}\otimes\rho_{AB}^\dag)\ket{\Gamma}$. The following are equivalent.
\begin{enumerate}
    \item[(i)] $\rho_{AB}$ is a process shadow.
    \item[(ii)] Some valid process $W$ satisfies $W\geq\dyad{r}$.
    \item[(iii)] For every no-signaling channel on $AB$ with Kraus operators $\{N_k\}$,
    \begin{equation}\label{eqn:ns_test}
        \sum_k\abs{\Tr[N_k\rho_{AB}]}^2\leq1 .
    \end{equation}
\end{enumerate}
\end{theorem}
\begin{proof}
(i)$\Rightarrow$(ii): Let $W$ be a valid process with shadow $\rho_{AB}$. By Eq.~\eqref{eqn:shadow_row} and the inequality $W\geq W\dyad{\Gamma}W/\bra{\Gamma}W\ket{\Gamma}$, valid for every positive operator, $W\geq\dyad{r}$.
(ii)$\Rightarrow$(iii): $\bra{r}C[\cN]\ket{r}\leq\Tr[C[\cN]W]=1$, and Eq.~\eqref{eqn:quadratic_test_identity} applies.
(iii)$\Rightarrow$(ii): Consider the semidefinite program maximizing $\bra{r}N\ket{r}$ over positive operators $N$ with $\Tr[NW']=1$ for all $W'$ in the affine hull of the valid processes. By the duality above its feasible set consists of the no-signaling Choi matrices, so (iii) states that its value is at most one. Its dual program minimizes $c$ over operators $X$ in the span of the affine hull with $\Tr X=c|A_O||B_O|$ and $X\geq\dyad{r}$; such an $X$ is positive, so $X/c$ is a valid process. Strong duality holds because $N=\mds{1}/(|A_O||B_O|)$ is strictly feasible, and the dual is attained. Hence there is a valid $W$ with $cW\geq\dyad{r}$ for some $c\leq1$, and $W\geq cW\geq\dyad{r}$.
(ii)$\Rightarrow$(i): $\Gamma$ is the Choi matrix of the identity channel, which is no-signaling, so $\bra{\Gamma}W\ket{\Gamma}=\Tr[\Gamma W]=1=\abs{\braket{\Gamma}{r}}^2$. The positive operator $W-\dyad{r}$ thus has vanishing expectation in $\ket{\Gamma}$ and annihilates it, which gives $W\ket{\Gamma}=\ket{r}$. By Eq.~\eqref{eqn:shadow_pairing}, $\Tr[Z\cW^{(1)}]=\braket{r}{\Gamma_Z}=\Tr[Z\rho_{AB}]$ for all $Z$, so the shadow of $W$ is $\rho_{AB}$.
\end{proof}

For a product unitary channel with the single Kraus operator $U\otimes V$, condition (iii) reads $\abs{\Tr[(U\otimes V)\rho_{AB}]}\leq1$, so Definition~\ref{def:interfero_state} is the restriction of the test to product unitary channels, and Theorem~\ref{thm:ns_shadow} recovers the fact that shadows are spacetime states. Next consider the channels that two laboratories implement with local unitaries $U_{AX_A}$, $V_{BX_B}$ and a shared ancilla in a pure state $\ket{\psi}_{X_AX_B}$, discarding the ancilla afterwards. Their Kraus operators are $N_m=(\bra{m}_{X_AX_B}\otimes\mds{1}_{AB})(U\otimes V)(\ket{\psi}_{X_AX_B}\otimes\mds{1}_{AB})$ for an orthonormal basis $\{\ket{m}\}$ of the ancilla, and in terms of the ancilla operator $B_{U,V}:=\Tr_{AB}[(U\otimes V)(\rho_{AB}\otimes\mds{1}_{X_AX_B})]$, which reduces to $B_t$ of Eq.~\eqref{eqn:family_ancilla_amplitude} for $\rho_{AB}=\zeta^{(t)}$,
\begin{equation}\label{eqn:ancilla_operator}
    \Tr[(U\otimes V)(\rho_{AB}\otimes\eta)]=\Tr[B_{U,V}\eta],\qquad
    \sum_m\abs{\Tr[N_m\rho_{AB}]}^2=\norm{B_{U,V}\ket{\psi}}^2.
\end{equation}
By the first equality in Eq.~\eqref{eqn:ancilla_operator}, completeness bounds the numerical radius of each $B_{U,V}$ by one. Allowing arbitrary ancillary dimensions gives the stronger bound $\norm{B_{U,V}}_\infty\leq1$. By the second equality, this bounds the Kraus sum $\sum_m\abs{\Tr[N_m\rho_{AB}]}^2$ by one for every unit vector $\ket{\psi}$. To prove the operator norm bound, note that completeness controls only the expectation values $\Tr[B_{U,V}\eta]$, whereas the operator norm requires a bound on $\bra{\phi}B_{U,V}\ket{\psi}$ for arbitrary unit vectors $\ket{\psi},\ket{\phi}$ on $X_AX_B$. We therefore convert this matrix element into an interference term on a larger ancilla, using local unitaries that take $\ket{\psi}\ket{\chi_n}$ arbitrarily close to $\ket{\phi}\ket{\chi_n}$ as $n$ grows. For this purpose the laboratories share additional registers in
\[
 \ket{\chi_n}=\frac1{\sqrt n}\sum_{j=0}^{n-1}
 \ket{j,j}\ket{\psi}^{\otimes j}\ket{\phi}^{\otimes(n-1-j)}.
\]
The two registers in $\ket{j,j}$ are local flags, one per laboratory. Each laboratory uses its flag to swap its original ancilla with its share of copy $j+1$ in $\ket{\chi_n}$ when $j<n-1$. For every $j$ it then shifts its flag from $\ket{j}$ to $\ket{(j+1)\bmod n}$. Together these operations give a local unitary $L_A\otimes L_B$ that maps $\ket{\psi}\otimes\ket{\chi_n}$ to within $2/\sqrt n$ of $\ket{\phi}\otimes\ket{\chi_n}$. Indeed, the two vectors agree on $n-1$ of the $n$ flag values. Appending $L_A^\dag\otimes L_B^\dag$ to the original local unitaries, completeness bounds the resulting interference term for the ancilla $\ket{\psi}\otimes\ket{\chi_n}$. Taking $n\to\infty$ gives $|\bra{\phi}B_{U,V}\ket{\psi}|\leq1$. Conversely, the operator norm bound implies completeness immediately. Completeness therefore requires Eq.~\eqref{eqn:ns_test} for the channels that local unitaries and shared entanglement can implement. However, the shadow condition must hold for every no-signaling channel, including those outside this class~\cite{BeckmanEtAl2001CausalLocalizable}.

\subsection{Detecting incompleteness with a shared ancilla}\label{SM:shared_ancillas}
\sectiongraphic{%
    \includegraphics{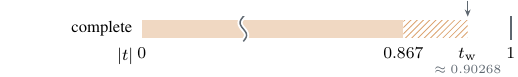}}
An explicit pair of local unitaries gives an analytic upper bound on the completeness threshold. By the local unitary symmetry $\zeta^{(t)}\mapsto\zeta^{(-t)}$, take $t\geq0$. For $-1<a<1$ set $b=\sqrt{1-a^2}$, $x=1+a$, and take $V_{BX_B}=U^\T_{BX_B}$ with
\begin{equation}
 U_{AX_A}=\begin{pmatrix}
   0&-1&0&0\\ -a&0&0&-b\\ b&0&0&-a\\0&0&-1&0
 \end{pmatrix}.
\end{equation}
Since $\Tr_A U=-xX$ and $\bra{1}_AU\ket{0}_A=b\dyad{0}$, the interference term on a shared ancilla supported on $\operatorname{span}\{\ket{00},\ket{11}\}$ is the expectation value of
\begin{equation}\label{eqn:analytic_shadow_separation}
 \begin{pmatrix}t b^2 & x^2/4\\ x^2/4 & 0\end{pmatrix}.
\end{equation}
Its largest eigenvalue exceeds one exactly when $t>(x^2+2x+4+8/x)/16$. This expression on $0<x<2$ is minimized at the unique positive root $x_{\rm w}$ of $x_{\rm w}^3+x_{\rm w}^2=4$. Hence the state is incomplete for
\begin{equation}\label{eqn:incomplete_upper_bound}
 |t|>t_{\rm w}:=\frac{x_{\rm w}^2+2x_{\rm w}+4+8/x_{\rm w}}{16}\simeq0.902680.
\end{equation}
For example, $a=1/3$ and $\ket{\chi}=(9\ket{00}+4\ket{11})/\sqrt{97}$ give the elementary violation $(32+72t)/97>1$ for $t>65/72$. The optimized bound still allows other choices of ancillas and local unitaries to detect incompleteness at smaller $t$. With the lower bound from Sec.~\ref{SM:shadow_separation}, Eq.~\eqref{eqn:incomplete_upper_bound} gives $867/1000\leq t_{\rm comp}\leq t_{\rm w}$ for the completeness threshold.

\subsection{Preparations that depend on the probes}\label{SM:probe_dependent}
\sectiongraphic{%
    \includegraphics[trim=0 0 0 16906sp]{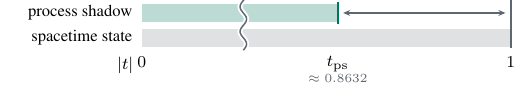}}
A process is prepared independently of the local operations applied to it. For two qubits the following observation shows how much of the classification in Fig.~\ref{fig:state-classification} rests on this independence.
\begin{proposition}\label{prop:single_fringe}
Let $\rho_{AB}$ be a two-qubit spacetime state, and let $V$ and $W$ be unitaries on $A$ and $B$. There exist a pure state $\psi=\dyad{\psi}$ of $A$ and a unitary channel $\cU:A\to B$, both depending on $V$ and $W$, such that
\begin{equation}\label{eqn:single_fringe}
    \cI_\rho(V,W)=\Tr[W\,\cU(V\psi)].
\end{equation}
\end{proposition}
The right-hand side of Eq.~\eqref{eqn:single_fringe} is the interference term of $\cU\star_L\psi$, the state of a single qubit that is prepared in $\psi$ and evolves under $\cU$ between the two probes.
\begin{proof}
Identify the two qubits in fixed bases. Write $V=e^{i\phi}(\cos\alpha\,\mds{1}+i\sin\alpha\,N)$ and $W=e^{i\chi}(\cos\beta\,\mds{1}+i\sin\beta\,M)$ with $\alpha,\beta\in[0,\pi]$ and traceless Hermitian unitaries $N$ and $M$. Then $c:=e^{-i(\phi+\chi)}\cI_\rho(V,W)$ is
\begin{equation}\label{eqn:single_fringe_expansion}
\begin{aligned}
    c={}&\cos\alpha\cos\beta-\sin\alpha\sin\beta\,\Tr[(N\otimes M)\rho_{AB}]\\
    &+i\big(\sin\alpha\cos\beta\,\Tr[N\rho_A]+\cos\alpha\sin\beta\,\Tr[M\rho_B]\big).
\end{aligned}
\end{equation}
The marginals of a spacetime state are density operators, so $\Tr[N\rho_A]$ and $\Tr[M\rho_B]$ are real. The marginal terms in Eq.~\eqref{eqn:single_fringe_expansion} therefore contribute only to $\Im c$. Moreover, $\abs{\Tr[(N\otimes M)\rho_{AB}]}\leq1$ because $N\otimes M$ is a product of local unitaries. Hence $\cos(\alpha+\beta)\leq\Re c\leq\cos(\alpha-\beta)$, while $\abs{c}\leq1$ by Definition~\ref{def:interfero_state}.

Now let $\cU(\cdot)=U\cdot U^\dag$ and $M'=U^\dag MU$. As $U$ varies, $M'$ ranges over all traceless Hermitian unitaries and $\Tr[M'N]/2$ over $[-1,1]$. The operator $P:=(\cos\beta\,\mds{1}+i\sin\beta\,M')(\cos\alpha\,\mds{1}+i\sin\alpha\,N)$ is unitary with unit determinant and
\begin{equation}
    \frac12\Tr P=\cos\alpha\cos\beta-\sin\alpha\sin\beta\,\frac{\Tr[M'N]}{2},
\end{equation}
so $U$ can be chosen such that $\Tr P/2=\Re c$. The eigenvalues of $P$ are then $e^{\pm i\gamma}$ with $\cos\gamma=\Re c$. Its expectation values in pure states fill the segment between them, which consists of all complex numbers of real part $\Re c$ and modulus at most one, and therefore contains $c$. For a unit vector $\ket{\psi}$ with $\bra{\psi}P\ket{\psi}=c$ we obtain $\Tr[W\,\cU(V\psi)]=\bra{\psi}U^\dag WUV\ket{\psi}=e^{i(\phi+\chi)}c=\cI_\rho(V,W)$.
\end{proof}
Exchanging the roles of $A$ and $B$ gives an evolution in the opposite order. The proposition applies to every two-qubit spacetime state, including the acausal states and those beyond the shadow and completeness boundaries of the family~\eqref{eqn:t_family}. A source that selects $\psi$ and $\cU$ with knowledge of the probes can therefore reproduce each fringe by a unitary evolution without memory. A single fringe can exclude a separable preparation, as in Eq.~\eqref{eqn:classical_record_witness}. For two qubits, however, one must compare fringes from the same preparation to certify the need for memory in a compatible order, rule out a mixture of orders, or exclude a process matrix that reproduces them all. The restriction to probes on the two qubits alone is essential. Indeed, for $\zeta^{(1)}$ a single pair of joint unitaries on the qubits and a shared ancilla already predicts an interference term exceeding one (Sec.~\ref{SM:shared_ancillas}), which no source can reproduce. We leave open whether the proposition extends to higher dimensions.

\subsection{Isolation and positivity of the boundary process}\label{SM:shadow_arithmetic}
\sectiongraphic{%
    \includegraphics[trim=0 0 0 15952sp]{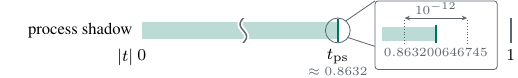}}
The proof of the process shadow boundary requires two facts about the solution of Eq.~\eqref{eqn:shadow_root}. There must be an exact root near the numerical candidate, and the process blocks and witness weights evaluated at that root must have the signs used in Sec.~\ref{SM:acausal_shadow}. We certify both facts in the same small cube, using rational arithmetic.

\emph{Isolation of the root.} Let $\xi=(w,x,T)$ and $F=(f,\partial_w f,\partial_x f)^\T$. We seek a zero of $F$ in the closed cube of radius $R=10^{-12}$ in the maximum norm about
\[
 \xi_{\rm c}=10^{-12}(293424348491,\ 46530610146,\ 1726401293490).
\]
Let $\Lambda=F'(\xi_{\rm c})^{-1}$ be the inverse Jacobian at the center. The map $g(\xi)=\xi-\Lambda F(\xi)$ has a fixed point precisely where $F$ vanishes. To prove that $g$ has a unique fixed point in the cube, we bound how far it moves the center and how much it can stretch a displacement anywhere in the cube.

Both bounds can be obtained from the coefficients of $f$. On the surface~\eqref{eqn:shadow_face}, two diagonal entries of $Q$ contain $z$. Clearing their denominators gives $p_N=Np=N(1+w/2)-(4w-1)x^2/2$ and $u_N=N(w+z)/2=Nw/2+(4w-1)x^2/2$. Set $\ell=(x+y)/2=x/2+Tw$. The other entries use $C=T(1-w)$, $d=(1-w)/2$, $q=2-w/2-2T^2w$, and $r=1-w/2+2T^2w$. Expanding $f=N^2\det(2Q)$ gives
\[
 \frac{f}{16}
 =u_N(p_Nqr-NqC^2-p_Nd^2)-Np_N(q\ell^2+rx^2/4-dx\ell)
 -N^2\big[q d^2r-2qCd\ell-(d^2-Cx/2)^2\big].
\]
Expand this polynomial about the center, writing $\delta=\xi-\xi_{\rm c}$. Differentiation gives $F$ and $F'$. Write $F'_{kj}(\xi_{\rm c}+\delta)=\sum_\alpha\gamma_{kj,\alpha}\delta^\alpha$, where the three entries of $\alpha$ are the powers of the components of $\delta$. The magnitude of the displacement of the center in coordinate $i$ is $\epsilon_i$. The row sum of absolute values of the derivative $g'=\mds{1}-\Lambda F'$ is bounded throughout the cube by $\kappa_i$, since the constant term of $g'$ vanishes and $|\delta^\alpha|\leq R^{|\alpha|}$. Explicitly,
\[
 \epsilon_i=|(\Lambda F(\xi_{\rm c}))_i|,\qquad \kappa_i=\sum_{k,j}|\Lambda_{ik}|\sum_{|\alpha|>0}|\gamma_{kj,\alpha}|R^{|\alpha|}.
\]
Inserting the rational center and radius gives $\max_i\epsilon_i<5\times10^{-13}$ and $\max_i\kappa_i<2\times10^{-6}$. Since $\epsilon_i+\kappa_iR<R$ in every coordinate, $g$ maps the cube into itself. Since $\max_i\kappa_i<1$, it is a contraction in the maximum norm. Thus the cube contains exactly one root $(w_0,x_0,T_0)$ of Eq.~\eqref{eqn:shadow_root}. Its third coordinate gives $|t_{\rm ps}-0.863200646745|\leq R/2$.

\emph{Positivity at the root.} It suffices to bound the strictly positive quantities throughout the cube, since the isolated root lies inside it. We use rational interval arithmetic, taking the extrema of the four endpoint products for multiplication and exchanging endpoints upon inversion of an interval excluding zero. To evaluate the witness weights, we need the kernel vector of $Q$ at the root. Write $r_3=r-C^2/p-d^2/q$ for the third pivot of $Q$. Solving the first three rows of $Qn=0$ for $n=(n_1,n_2,n_3,1)^\T$ gives the expressions
\[
 n_3=\frac{-\ell+Cd/p+dx/(2q)}{r_3},\qquad n_1=\frac{-d-Cn_3}{p},\qquad n_2=\frac{x/2+dn_3}{q}.
\]
First compute intervals for $N=-4w^2+8w-2$ and for $z=(4w-1)x^2/N$, $v=4T^2w$, $y=2Tw$, and $D=(2-w)z-x^2$. These give bounds for the scalar block and the three pivots $p,q,r_3$ of $Q$. Substituting the pivots into the expressions for $n$ and then into Eq.~\eqref{eqn:shadow_multipliers} bounds the witness weights and the slope $\beta$. The resulting lower bounds are
\[
\begin{array}{c|rrrrrrrrr}
 & N & D & 2-(v+z)/2 & p & q & r_3 & \lambda & \det M & \beta\\ \hline
 \text{lower bound} & .003 & .211 & .188 & 1.08 & .104 & .032 & 14.42 & 13.69 & 58.58
\end{array}
\]
For the process, $N>0$ makes the substitution for $z$ valid, and $D>0$ together with $0<w<2$ gives $A>O$. At the root, $G=0$ then gives $H\geq O$, and $f=0$ sets the last pivot of $Q$ to zero after three positive pivots. For the witness, $\lambda>0$ and $\det M>0$ give $M>O$. The positive lower bound on $\beta$ ensures that $L=\beta(T_0-T)\geq0$ excludes every $T>T_0$.

\subsection{Minimal polynomial of the process shadow boundary}\label{SM:shadow_polynomial}
\sectiongraphic{%
    \includegraphics{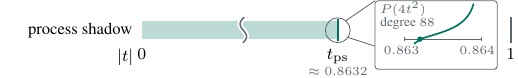}}
The preceding argument identifies the physical endpoint as $t_{\rm ps}=T_0/2$. We now ask which polynomial has this number as a root and whether it can be expressed in radicals. We first eliminate the two free coordinates $x,w$ from the endpoint equations~\eqref{eqn:shadow_root}, then use the interval already certified for $T_0$ to select the physical root.

\emph{Eliminating the process coordinates.} Set $s=T^2$ and $\tilde x=x/T$, which is well defined near the positive endpoint. On the surface~\eqref{eqn:shadow_face}, write $f_1(w,\tilde x,s)=f(w,T\tilde x,T)$. Only even powers of $T$ occur after this substitution. At the endpoint $f=\partial_x f=0$, so the quartic $f_1$ has a repeated root in $\tilde x$. Its discriminant in $\tilde x$ therefore vanishes there. This first discriminant also contains factors that are nonzero at the endpoint. Two of them are repeated in $w$ and would make the next discriminant, taken in $w$, vanish identically. The other two would only add spurious factors to it. We therefore divide the first discriminant by
\[
 (4w-1)^2(2w^2-4w+1)^6s^6(4sw^2-1).
\]
The division is exact. Dividing also by the greatest common divisor of the integer coefficients leaves a polynomial $f_2(w,s)$ of degrees $17$ in $w$ and $10$ in $s$. We show next that the remaining stationarity condition $\partial_w f=0$ makes $w_0$ a repeated root of $f_2(w,T_0^2)$. Define $\Delta(s)=\operatorname{Disc}_w f_2(w,s)$. The repeated root at $s=T_0^2$ will then give $\Delta(T_0^2)=0$.

Fix $s=T_0^2$. The resultant $\mathcal R(w)=\operatorname{Res}_{\tilde x}(f_1,\partial_{\tilde x}f_1)$ vanishes at $w_0$ because these two polynomials have the common root $\tilde x=x_0/T_0$. To see why $\mathcal R'(w_0)$ also vanishes, write the resultant identity $\mathcal R=\phi_1f_1+\phi_2\,\partial_{\tilde x}f_1$, with polynomial coefficients $\phi_1,\phi_2$. In the isolating cube the Taylor estimate of Sec.~\ref{SM:shadow_arithmetic} gives $\partial_x^2f<-0.00045$ and $\partial_x^4f<-0.37$. Thus the root is exactly double in $\tilde x$ and the quartic retains its degree. Differentiating the identity in $\tilde x$ at the root gives $0=\phi_2\,\partial_{\tilde x}^2f_1$, so $\phi_2=0$ there. Differentiating in $w$ now gives $\mathcal R'(w_0)=0$ because $\partial_w f_1=0$. The first discriminant differs from $\mathcal R$ by a factor nonzero there. The factors divided out above are also nonzero there ($4sw^2-1>0.026$ on the cube). Hence $f_2=\partial_w f_2=0$ at $(w_0,T_0^2)$, proving $\Delta(T_0^2)=0$.

\emph{Identifying the physical root.} Elimination gives several factors of $\Delta$. To identify the one that contains the boundary, group its distinct irreducible factors by their multiplicity in $\Delta$. We call the product of the factors in each group a \emph{component}. Let $P$ be the component of multiplicity one, normalized to coprime integer coefficients and positive leading coefficient. It can be computed without factoring $\Delta$ completely. Put $\Delta_1=\gcd(\Delta,\Delta')$ and $\Delta_2=\Delta/\Delta_1$, then normalize $\Delta_2/\gcd(\Delta_1,\Delta_2)$ as above.

The cube of Sec.~\ref{SM:shadow_arithmetic} puts $T_0^2$ between $s_-=4(0.863)^2$ and $s_+=4(0.864)^2$. To count roots of each component in this interval, substitute $s=(s_-+s_+\tau)/(1+\tau)$, which maps $\tau>0$ onto the interval, and clear the denominator. The last row below counts sign changes among the coefficients in $\tau$. Each count is zero or one, so Descartes' rule gives the exact number of roots in the interval.
\[
\begin{array}{c|rrrrr}
 \text{multiplicity in }\Delta &1&2&3&8&30\\
 \text{degree of component} &44&26&38&1&1\\
 \text{sign changes} &1&0&0&0&0
\end{array}
\]
Thus the degree-$44$ component $P$ has exactly one root in this interval, and every other component has none. Since $\Delta(T_0^2)=0$, it follows that
\begin{equation}\label{eqn:shadow_algebraic_boundary}
 t_{\rm ps}=\tfrac12\sqrt{s_0},\qquad
 P(s_0)=0,\qquad 4(0.863)^2<s_0<4(0.864)^2 .
\end{equation}

\emph{Degree and expression by radicals.} To find the degree of $t_{\rm ps}$ itself, consider $P(4t^2)$, which has degree $88$. Its reductions modulo $7$, $11$, and $23$ have distinct irreducible factors of degrees $(8,25,25,30)$, $(1,1,8,78)$, and $(28,60)$, respectively. A rational factor of degree at most $44$ would split modulo each prime into factors whose degrees sum to that same number. The three lists have no common subset sum between $1$ and $44$. Thus $P(4t^2)$ is irreducible, $t_{\rm ps}$ has degree $88$ over $\bQ$, and $P(s)$ itself is irreducible.

To rule out an expression in radicals it suffices to study $s_0$, since $s_0=4t_{\rm ps}^2$. Modulo $17$ the factor degrees of $P$ are $(1,1,2,9,31)$, all with multiplicity one. By Dedekind's theorem its Galois group contains an element of this cycle type. Its $18$th power is a $31$-cycle and its $279$th power is a transposition. Irreducibility makes the group transitive on the $44$ roots. A nontrivial partition into blocks permuted by the group would therefore have equal block sizes, with at most $22$ blocks, each of size at most $22$. A $31$-cycle could neither permute the blocks nontrivially nor act within a single block. Thus the group is primitive. The conjugates of the transposition join pairs of roots in a graph whose connected components are blocks. This graph is therefore connected, and its edge transpositions generate $S_{44}$. Consequently the Galois group of $P$ is $S_{44}$, which is not solvable. Neither $s_0$ nor $t_{\rm ps}$ admits an expression in radicals over $\bQ$.

The coefficients of $P(s)=\sum_{j=0}^{44}P_js^j$ are listed below. Once the surface $G=0$ has been imposed, the elimination requires only the determinant of $Q$. To reproduce the second discriminant, one can evaluate it at $s=1,\ldots,321$ and interpolate. Its degree in $s$ is at most $32\cdot10=320$, since the discriminant is homogeneous of degree $32$ in the coefficients of $f_2$. At each of the $321$ values, $f_2$ retains degree $17$ in $w$.
\begingroup
\footnotesize
\setlength{\arraycolsep}{5pt}
\[
\begin{array}{rr|rr|rr}
 j & P_j & j & P_j & j & P_j\\ \hline
 0 & 324695499552 & 15 & -9779814859724485712348960 & 30 & -1594936473521324995783950336\\
 1 & -12059251998000 & 16 & 53709988243819303016097360 & 31 & -6744790950107915220020101120\\
 2 & 271010612931314 & 17 & -248050836849090689361633856 & 32 & 6828800846854421773998358528\\
 3 & -4456000016387938 & 18 & 933080832786916954884872832 & 33 & -3587498048256851309502660608\\
 4 & 56818862654206983 & 19 & -2878730810391419665916185856 & 34 & 1110385959571199269386846208\\
 5 & -597191087667800261 & 20 & 7424575871592745275977038080 & 35 & -135841260826200394908565504\\
 6 & 5366949156220648360 & 21 & -16372076169850032784550502400 & 36 & -50097648380353136096706560\\
 7 & -41860314526656969190 & 22 & 31333668064810712261543735296 & 37 & 32678449860786314610212864\\
 8 & 283764677210107627013 & 23 & -51538168123426420050879479808 & 38 & -9219571218961871734308864\\
 9 & -1653649677754196269267 & 24 & 69420945261604571395815997440 & 39 & 1498156370720880798466048\\
 10 & 8150331024623251727375 & 25 & -69864996493406300270459715584 & 40 & -110561304759645922918400\\
 11 & -33595238640230474556387 & 26 & 43871378120373826893616381952 & 41 & -7656067979754407460864\\
 12 & 118021722588755723376384 & 27 & -5987098439837522939391246336 & 42 & 2693676542836703494144\\
 13 & -402408932437324043123756 & 28 & -16833010670249292204459950080 & 43 & -257281639512421695488\\
 14 & 1745267066129267956513424 & 29 & 14811307173693691844770136064 & 44 & 9223372036854775808
\end{array}
\]
\endgroup

\section{Classical events and temporal entanglement}\label{SM:classical_systems}
\subsection{Probing a classical event}\label{SM:classical_probe}
How can the interferometer probe an event that is a classical system, such as the record of a measurement? In the probe arm $\ket{1}_c$ of the control a unitary acts on the event, and in the reference arm $\ket{0}_c$ none does. A classical system, however, cannot be placed in a superposition of its values, as coherently applying a general unitary would require. Let the values $x$ of a classical event $B$ label an orthonormal basis $\{\ket{x}_B\}$, so that its states are the density operators diagonal in this basis. A diagonal unitary $W_B=\sum_x e^{i\phi_x}\dyad{x}_B$ leaves every value in place, and applying it in the probe arm is the same operation as a phase shift of that arm set by the value of $B$,
\begin{equation}\label{eqn:classical_control}
    \dyad{0}_c\otimes\mds{1}_B+\dyad{1}_c\otimes W_B
    =\sum_x\qty(\dyad{0}+e^{i\phi_x}\dyad{1})_c\otimes\dyad{x}_B.
\end{equation}
On the left-hand side of Eq.~\eqref{eqn:classical_control}, the control decides whether $W$ acts on $B$. On the right-hand side the roles are exchanged, and the value $x$ of $B$ decides which phase $\phi_x$ the probe arm acquires. A phase shifter set by a classical value only reads that value. Thus, $B$ is never placed in a superposition, while the fringe is that of the insertion $W_B$ in Eq.~\eqref{eqn:interference_term}.

Diagonal unitaries are also sufficient. A classical event has only diagonal states, so that its state with a quantum event $A$ is block diagonal, $\rho_{AB}=\sum_x\rho_A^{(x)}\otimes\dyad{x}_B$, and the interference term is $\cI_\rho(V,W)=\sum_x e^{i\phi_x}\Tr[V\rho_A^{(x)}]$. Varying the phases isolates each term of the sum, and varying $V$ then determines the block $\rho_A^{(x)}$, which need not be Hermitian. Moreover, for a block diagonal state, replacing an arbitrary unitary at $B$ by its diagonal part leaves the interference term unchanged. This diagonal part is the average of two diagonal unitaries by the construction in the proof of Lemma~\ref{lem:interfero_max}. The bound in Definition~\ref{def:interfero_state} therefore holds for all local unitaries whenever it holds for the diagonal ones at $B$, so that $\rho_{AB}$ is a spacetime state in the sense of that definition. When both events are classical, let $p(x,y)$ denote the joint distribution of their recorded values. The interference term is then the average phase factor $\sum_{x,y}p(x,y)e^{i(\phi_x+\chi_y)}$, and the spacetime state is the diagonal operator $\sum_{x,y}p(x,y)\dyad{x}_A\otimes\dyad{y}_B$.

\subsection{Temporal entanglement with a classical record}\label{SM:classical_record}
Entanglement witnesses follow as usual: since separable states form a compact convex set, every entangled $\rho_{AB}$ admits an operator $H$, not necessarily Hermitian, with $\Re\Tr[H^\dag\sigma_{AB}]\geq0$ for every separable $\sigma_{AB}$ and $\Re\Tr[H^\dag\rho_{AB}]<0$. For Hermitian states this recovers the conventional entanglement witness. In the measurement below, a non-Hermitian witness certifies temporal entanglement with a classical record. Related witness criteria have been studied for temporal correlations in pseudo-density operators~\cite{SongEtAl2024CausalClassification,LiuEtAl2025RandomizedCertification,DiPietraEtAl2025TemporalEntanglementWitnesses,LiuVermaXiaoDahlstenGu2025SpatialIncompatibility,StamatovaVedral2025ComplexHeatCapacity}.

For a measurement with effects $M_x$ on an input $\rho$ at $A$, the insertion $V$ before the measurement and the phases $\phi_x$ set by its record give the interference term $\sum_x e^{i\phi_x}\Tr[M_xV\rho]$. The block of the state over time associated with the classical record $x$ is therefore $\rho M_x$~\cite{ParzygnatFullwood2023BayesRules}. For the qubit measurement in the main text this gives
\begin{equation}
    \cD\star_L\dyad{+}
    =\frac12\qty[
        (\dyad{0}+\dyad{1}{0})_A\otimes\dyad{0}_B
        +(\dyad{1}+\dyad{0}{1})_A\otimes\dyad{1}_B].
\end{equation}
This operator is block diagonal on the classical output register $B$, but its blocks on $A$ are not Hermitian. It therefore cannot be a convex sum of products of density operators. Varying the phases set by the record and the unitary at $A$ suffices to reconstruct the two blocks and hence detect the temporal entanglement in this example.

In fact, the imaginary part of the $Y_A\otimes Z_B$ correlator suffices to detect this entanglement. Writing the state as $\rho_{AB}=\tfrac14[(\mds{1}+X)\otimes\mds{1}+(Z-iY)\otimes Z]$ in terms of Pauli operators gives Eq.~\eqref{eqn:classical_record_witness} of the main text.
This correlator is real for every separable state. Consequently, $H=iY_A\otimes Z_B$ is an entanglement witness: $\Re\Tr[H^\dag\sigma]=0$ for every separable $\sigma$, whereas $\Re\Tr[H^\dag\rho]=-1$. Only the diagonal unitary $Z_B$ is required at the classical output, that is, a sign change of the probe arm when the record is $1$.

That a classical record can be entangled runs against the intuition that a system must be quantum to be entangled with another. This intuition is, however, inherited from spatial correlations. A spatial state that is block diagonal on a classical system $B$ has positive blocks, so that the value $x$ of $B$ can be drawn first and $A$ prepared accordingly. What matters for entanglement is whether a correlation can be prepared in this way, by local operations and shared randomness (\EMref{EM:common_past}), and not whether both systems are quantum. For a measurement record, a preparation using a shared label must reproduce the correlations with the input as well as the outcome probabilities. Indeed, the state $\sum_x(\rho M_x)_A\otimes\dyad{x}_B$ is separable if and only if $\rho$ commutes with every effect $M_x$. A separable state is Hermitian, which requires $\rho M_x=M_x\rho$ for every $x$. Conversely, if $\rho$ commutes with every $M_x$, then each block $\rho M_x=\rho^{1/2}M_x\rho^{1/2}$ is positive, and the state is prepared by drawing $x$ with probability $\Tr[\rho M_x]$ and preparing $A$ in the normalized block. For example, the dephased input $\mds{1}/2$ gives $(\dyad{00}+\dyad{11})/2$. Thus a classical record is temporally entangled with the measured system precisely when at least one measurement effect fails to commute with the input state. In that case no classical label shared before the measurement can reproduce all interferometric correlations between the input and the record.

\section{Extremality of pure states of full Schmidt rank}\label{SM:pure_extreme}
The directional test of Theorem~\ref{thm:directed_QSOT_charac} also constrains convex decompositions of ordinary pure states.
\begin{proposition}\label{prop:pure_FS_extreme}
A pure bipartite state with full Schmidt rank is an extremal point of the set of causal bipartite spacetime states.
\end{proposition}
Assume that $\rho_{AB}$ is a pure state with full Schmidt rank. Without loss of generality, assume that $|A|\leq|B|$ and there exists $\ket{\Psi}_{AB}=\sum_i \sqrt{\lambda_i} \ket{ii}$ with $\sum_i \lambda_i =1$ such that $\rho_{AB}=\dyad{\Psi}_{AB}$. Its marginal states are $\rho_A=\sum_i \lambda_i \dyad{i}_A$ and $\rho_B=\sum_i \lambda_i \dyad{i}_B$, with the latter extended by zero on the orthogonal complement of its Schmidt support. In any causal decomposition of $\rho_{AB}$, the overlaps of the summands with $\ket{\Psi}$ average to one. The following lemma bounds the modulus of the overlap of a directed summand by the product of two fidelities, one for each marginal. Each overlap must therefore equal one, which forces both fidelities to equal one and gives every summand the marginals of $\rho_{AB}$. A second step then identifies the contraction of each summand with that of $\rho_{AB}$.
\begin{lemma}\label{lem:pure_overlap_fidelity}
    Let $\sigma_{AB}$ be an arbitrary $A\to B$ state with marginal states $\sigma_A$ and $\sigma_B$. Then
\begin{equation}
    \abs{\bra{\Psi}\sigma_{AB}\ket{\Psi}} \leq \mathrm{F}(\rho_A,\sigma_A)\,\mathrm{F}(\rho_B,\sigma_B)\leq 1,
\end{equation}
where $\mathrm{F}(X,Y):=\norm{X^{1/2}Y^{1/2}}_1$ denotes the fidelity.
\end{lemma}
\begin{proof}
    By the equivalent form~\eqref{eqn:contraction_cond} of Theorem~\ref{thm:directed_QSOT_charac}, there exists a contraction $K$ from $B'B$ to $A'A$ such that the reshuffling $\sigma^R$ from $B'B$ to $A'A$ of $\sigma$ can be expressed as
    \begin{equation}
        \sigma^R = (\sigma_{A'}^{1/2}\otimes\mds{1}_A) K (\sigma_{B'}^{1/2}\otimes \mds{1}_B).
    \end{equation}
    Similarly, since $\rho_{AB}=\dyad{\Psi}_{AB}$ is positive, it is also $A\to B$ so that
    \begin{equation} \label{eqn:Pure_Ent_SWAP}
        \dyad{\Psi}_{AB}^R=(\rho_{A'}^{1/2}\otimes\mds{1}_A) F (\rho_{B'}^{1/2} \otimes \mds{1}_B),
    \end{equation}
    where $F$ is the partial swap coisometry from $B'B$ to $A'A$ given by
    \begin{equation}
        F=\sum_{i,j=1}^{|A|} \ket{ij}_{A'A}\bra{ji}_{B'B}.
    \end{equation}
    Reshuffling preserves the Hilbert--Schmidt inner product. Suppressing identity factors on unprimed systems and using $\norm{K}_\infty\leq1$, trace norm duality gives
    \begin{align}
        \abs{\Tr[\dyad{\Psi}_{AB}\sigma_{AB}]}
        &=\abs{\Tr[\sigma_{B'}^{1/2}\rho_{B'}^{1/2}F^\dag\rho_{A'}^{1/2}\sigma_{A'}^{1/2}K]} \nonumber\\
        &\leq\norm{\sigma_{B'}^{1/2}\rho_{B'}^{1/2}F^\dag\rho_{A'}^{1/2}\sigma_{A'}^{1/2}}_1
        =\mathrm{F}(\rho_A,\sigma_A)\,\mathrm{F}(\rho_B,\sigma_B)\leq1. \label{eqn:fidelity_bound}
    \end{align}
    Indeed, $F^\dag$ sends the two tensor factors of $A'A$ isometrically into the Schmidt supports of $B$ and $B'$, respectively. Thus in the trace norm of Eq.~\eqref{eqn:fidelity_bound}, $F^\dag$ carries the factor on which $\rho_{A'}^{1/2}\sigma_{A'}^{1/2}$ acts into $B$, while $\sigma_{B'}^{1/2}\rho_{B'}^{1/2}$ acts on $B'$. Moreover, $\rho_{B'}^{1/2}$ vanishes outside the range of the isometry into $B'$. Multiplicativity of the trace norm gives the two fidelities.
\end{proof}
The same bound holds in the reverse direction by interchanging the events. Refine any causal decomposition $\rho_{AB}=\sum_i p_i\sigma^{(i)}_{AB}$ into directed summands of nonzero weight. Then
\begin{equation}\label{eqn:purity_constraint}
    1=\sum_i p_i\bra{\Psi}\sigma^{(i)}_{AB}\ket{\Psi}.
\end{equation}
Each term being averaged lies in the unit disk, so each equals one. Both fidelities in Lemma~\ref{lem:pure_overlap_fidelity} must therefore equal one, and every summand has marginals $\rho_A,\rho_B$.

Set $W=\rho_{A'}\otimes\rho_A$, which is faithful and has unit trace. For a forward summand with contraction $K$, the overlap with $\ket{\Psi}$ now reads $\Tr[W KF^\dag]=1$. For a reverse summand with contraction $\widetilde K:A'A\to B'B$, it reads $\Tr[W F\widetilde K]=1$, and taking its conjugate gives the forward expression with $K=\widetilde K^\dag$. Since $FF^\dag=\mds{1}_{A'A}$ and $KK^\dag\leq\mds{1}_{A'A}$,
\begin{equation}
    \norm{W^{1/2}(K-F)}_2^2
    =\Tr[W(KK^\dag+FF^\dag)]-2\Re\Tr[W KF^\dag]\leq0.
\end{equation}
Faithfulness then gives $K=F$ in the forward case and $\widetilde K=F^\dag$ in the reverse case. By Eq.~\eqref{eqn:Pure_Ent_SWAP}, each summand is $\rho_{AB}$, proving Proposition~\ref{prop:pure_FS_extreme}.

\section{Proof of Theorem~\ref{thm:monogamy}}\label{SM:monogamy_proof}
\sectiongraphic{%
    \includegraphics[trim=0 0 14045sp 16741sp]{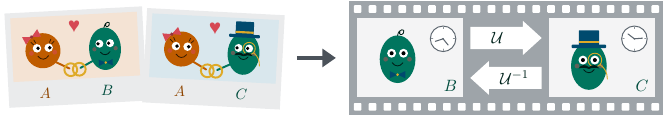}}
\subsection{Multipartite states and the marginal constraint}\label{SM:multipartite_states}
A Markovian $A_1 \to A_2 \to \cdots \to A_n$ state is given by a chain of quantum channels $\cE_i:A_i \to A_{i+1}$ as
\begin{equation}\label{eqn:multipartite_extension}
    \rho_{A_1\dots A_n} = \cE_{n-1} \star_L ( \cE_{n-2} \star_L (\cdots (\cE_1 \star_L \rho_{A_1}))).
\end{equation}
Once the bipartite left product has been fixed, Eq.~\eqref{eqn:multipartite_extension} is its unique Markovian extension under linearity in the initial state and \emph{quantum conditionability}~\cite{LieFullwood2025MultipartiteQSOT}. The latter requires a linear map on the first event, depending only on $\rho_{A_1}$, that takes the operator obtained with input $\mds{1}_{A_1}$ to the one obtained with input $\rho_{A_1}$ for every chain of channels.
More generally, $\rho_{A_1\dots A_n}$ is an $A_1\to A_2\to\cdots\to A_n$ spacetime state if it is the partial trace over $E_{A_1}\cdots E_{A_n}$ of a Markovian $A_1E_{A_1}\to A_2E_{A_2}\to\cdots\to A_nE_{A_n}$ state. We define $\rho_{A_1\dots A_n}$ to be causal if it is a convex sum of such directed states with orders $A_{\sigma(1)}\to A_{\sigma(2)}\to\cdots\to A_{\sigma(n)}$ for permutations $\sigma$ of $\qty{1,2,\dots,n}$. A characterization of such chains analogous to Theorem~\ref{thm:directed_QSOT_charac} is left for future work.

We first determine the possible $BC$ marginals for arbitrary $\rho_{ABC}$. For causal $\rho_{ABC}$ we then derive $\rho_{BC}=\cU\star_L\pi_B$ by evaluating correlators in each definite temporal order.

\begin{proposition}[Exact form of the $BC$ marginal]\label{prop:monogamy_exact}
    Let $\rho_{ABC}$ be a spacetime state on $d$-dimensional $A$, $B$, and $C$ with pure maximally entangled marginals $\rho_{AB}$ and $\rho_{AC}$. In local bases where both entangled marginals equal $\Phi:=\dyad{\Gamma}/d$, the exact possible forms of $\rho_{BC}$ are
    \begin{equation}\label{eqn:canonical_monogamy_form}
    \begin{gathered}
        \rho_{BC}=(P_B\otimes\mds{1}_C)\swap_{BC}
            +\swap_{BC}(Q_B\otimes\mds{1}_C),\\
        P,Q\geq O,\qquad P+Q=\pi_B.
    \end{gathered}
    \end{equation}
    In arbitrary local bases, $\rho_{BC}$ takes the form of Eq.~\eqref{eqn:universal_monogamy}, with Hermitian part given by Eq.~\eqref{eqn:monogamy_hermitian_part}. It is compatible with a definite direction if and only if it is Hermitian, in which case $\rho_{BC}=\cU\star_L\pi_B$.
\end{proposition}

The following property of the full matrix algebra identifies the non-Hermitian freedom in $\rho_{BC}$.

\begin{lemma}\label{lem:jordan_derivation}
Let $D$ be a linear map on the $d\times d$ complex matrices such that
\begin{equation}\label{eqn:jordan_identity}
    D(X^2)=XD(X)+D(X)X
\end{equation}
for every matrix $X$. Then there exists a matrix $S$ with $D(X)=[S,X]$ for all $X$. If, in addition, $D(X^\dag)^\dag=-D(X)$ for all $X$, then $S$ can be chosen Hermitian.
\end{lemma}
\begin{proof}
The full complex matrix algebra is prime and has characteristic zero, so Herstein's theorem \cite{Herstein1957JordanDerivations} gives $D(XY)=D(X)Y+XD(Y)$. For matrix units $E_{ij}$ set $S=\sum_i D(E_{i1})E_{1i}$. Applying the product rule to $E_{jk}E_{i1}$ and summing over $i$ after right multiplication by $E_{1i}$ gives
\[
    E_{jk}S=D(E_{j1})E_{1k}-D(E_{jk})=SE_{jk}-D(E_{jk}).
\]
Thus $D=[S,\cdot]$. The adjoint condition gives $[S-S^\dag,X]=0$ for all $X$, so $(S+S^\dag)/2$ implements the same derivation.
\end{proof}

\subsection{The universal marginal constraint}\label{SM:universal_monogamy}
\begin{proof}[Proof of Proposition~\ref{prop:monogamy_exact}]
By applying fixed local unitaries on $B$ and $C$, we may assume that
\begin{equation}
    \rho_{AB}=\Phi_{AB},\qquad \rho_{AC}=\Phi_{AC},
    \qquad \Phi:=\frac1d\dyad{\Gamma}.
\end{equation}
In these bases all marginals on single events equal $\pi=\mds{1}/d$. Write $R:=\rho_{BC}$ and $\omega(K):=\Tr[K\rho_{ABC}]$. Let $K$ be a sum of local Hermitian operators. Then $\omega(K)$ is real, since it is a sum of expectation values of Hermitian operators in the marginals on single events, which are density operators. Moreover, $e^{itK}$ is a product of local unitaries, so $|\omega(e^{itK})|^2\leq1$ for all real $t$. Expanding this inequality to second order at $t=0$ gives
\begin{equation}\label{eqn:local_variance_bound}
    \Re\omega(K^2)-\omega(K)^2\geq0.
\end{equation}
For Hermitian $X,Z$, we use Eq.~\eqref{eqn:local_variance_bound} to relate $\Re\Tr[(X\otimes Z)R]$ to the correlator of $X_A^{\T}$ and $Z_C$ in $\Phi_{AC}$. For real $a,b$, take
\begin{equation}
    K=a(X_A^{\T}-X_B)+bZ_C.
\end{equation}
The $a^2$ coefficient of Eq.~\eqref{eqn:local_variance_bound} vanishes because $\rho_{AB}=\Phi$ so that $X_A^{\T}\rho_{AB}=X_B\rho_{AB}$, and the inequality becomes
\begin{equation}
    2ab\left(\frac{\Tr[XZ]}d-\Re\Tr[(X\otimes Z)R]\right)
    +b^2\left(\frac{\Tr[Z^2]}d-\frac{(\Tr Z)^2}{d^2}\right)\geq0.
\end{equation}
Its validity for all $a,b$ forces the coefficient of $ab$ to vanish. Products of Hermitian operators span the bipartite operator space, so
\begin{equation}\label{eqn:canonical_monogamy_hermitian}
    \frac{R+R^\dag}{2}=\frac1d\swap_{BC}.
\end{equation}

To determine the remaining freedom, let $L(B)$ and $L(C)$ denote the spaces of linear operators on $B$ and $C$, and define a complex-linear map $T:L(B)\to L(C)$ by
\begin{equation}
    T(X)=\Tr_B[(X\otimes \mds{1})R].
\end{equation}
The localized norm bound of spacetime states and trace norm duality imply $\norm{T(U)}_1\leq1$ for every unitary $U$. Equation~\eqref{eqn:canonical_monogamy_hermitian} fixes the Hermitian part of $R$, so the remaining freedom is the deviation $D(X):=T(X)-X/d$. To constrain it, we compare $T$ with the map $X\mapsto\Tr_B[(X\otimes\mds{1})R^\dag]=T(X^\dag)^\dag$ that $R^\dag$ induces in the same way. By Eq.~\eqref{eqn:canonical_monogamy_hermitian},
\begin{equation}
    T(X^\dag)^\dag=\Tr_B\qty[R^\dag(X\otimes \mds{1})] = \Tr_B\qty[\qty(\frac{2}{d}\swap_{BC}-R)(X\otimes \mds{1})]=-T(X)+2X/d
\end{equation}
and $T(\mds{1})=\rho_C=\mds{1}/d$. Hence the two maps are $X/d\pm D(X)$, and
\begin{equation}
    D(X^\dag)^\dag=-D(X),\qquad D(\mds{1})=O.
\end{equation}
Since the adjoint of a spacetime state is again a spacetime state, $R^\dag$ obeys the same localized norm bound, so both $T_\pm(X):=X/d\pm D(X)$ satisfy $\norm{T_\pm(U)}_1\leq1$. Their average sends $U$ to $U/d$, which already saturates this bound when paired with $U^\dag$, so both maps must saturate it separately. Indeed, the real parts of their traces against $U^\dag$ have average
\begin{equation}
    \frac12\Re\Tr[U^\dag T_+(U)]
    +\frac12\Re\Tr[U^\dag T_-(U)]=
    \frac{1}{d}\Re\Tr[U^\dag U]=
    1.
\end{equation}
Each real part $\Re\Tr[U^\dag T_\pm(U)]$ is at most $\norm{T_\pm(U)}_1\leq1$, so both equal one. The equalities $\Tr[U^\dag T_\pm (U)]=\norm{T_\pm (U)}_1$ therefore yield
\begin{equation}\label{eqn:monogamy_polar_positivity}
    U^\dag T_\pm(U)=\pi\pm U^\dag D(U)\geq O.
\end{equation}
In particular, $U^\dag D(U)$ is Hermitian for every unitary $U$. For Hermitian $H$, expand
\begin{equation}
    e^{-itH}D(e^{itH})
    =itD(H)+t^2\left(HD(H)-\frac12D(H^2)\right)+O(t^3).
\end{equation}
Hermiticity of the second-order coefficient, together with $D(H)^\dag=-D(H)$, implies
\begin{equation}\label{eqn:monogamy_jordan_derivation}
    D(H^2)=HD(H)+D(H)H.
\end{equation}
Polarizing in two Hermitian matrices and extending by complex linearity gives $D(X^2)=XD(X)+D(X)X$ for every $X$. Since $D(X^\dag)^\dag=-D(X)$, Lemma~\ref{lem:jordan_derivation} gives
\begin{equation}
    D(X)=[S,X],
\end{equation}
for some Hermitian $S$. Equation~\eqref{eqn:monogamy_polar_positivity} now reads $\pi\pm(U^\dag S U-S)\geq O$ for every unitary $U$. Taking a unitary that sends an eigenvector of $S$ for its largest eigenvalue to one for its smallest eigenvalue gives
\begin{equation}\label{eqn:monogamy_spectral_bound}
    \lambda_{\max}(S)-\lambda_{\min}(S)\leq1/d.
\end{equation}
Since $D(X)=[S,X]$ is unchanged when a multiple of the identity is added to $S$, we may replace $S$ by $S-\lambda_{\min}(S)\mds{1}$ and by Eq.~\eqref{eqn:monogamy_spectral_bound} the new $S$ satisfies $O\leq S\leq\pi$. Define $Q:=S$ and $P:=\pi-S$, so that $P,Q\geq O$ and $P+Q=\pi$. Because $\pi$ is a multiple of the identity, $T(X)=\pi X+SX-XS=QX+XP$, and the definition of $T$ gives
\begin{equation}\label{eqn:monogamy_product_correlator}
    \Tr[(X\otimes Y)R]=\Tr[Y(QX+XP)].
\end{equation}
The right-hand side of Eq.~\eqref{eqn:monogamy_product_correlator}, $\Tr[Y(QX+XP)]$, is also the correlator of $X\otimes Y$ in the operator $(P_B\otimes\mds{1}_C)\swap_{BC}+\swap_{BC}(Q_B\otimes\mds{1}_C)$. Since product operators span the operator space, this proves Eq.~\eqref{eqn:canonical_monogamy_form}. Here $XP$ comes from the left product of the identity channel with input $P$ in the order $B\to C$. The term $QX$ comes from the right product with input $Q$, equivalently the left product in the order $C\to B$. Since the subnormalized inputs satisfy $\Tr(P+Q)=1$, $R$ is causal.

To decide when a single direction suffices, use the same eigenbasis of $Q$ at $B$ and $C$ and write $q_i$ for its eigenvalues. Then $R=\sum_{ij}(d^{-1}-q_i+q_j)E_{ij}\otimes E_{ji}$. The reshuffling in Eq.~\eqref{eqn:reshuffling} is diagonal, with these nonnegative numbers as its entries, and interchanging $B$ and $C$ before reshuffling permutes these entries. Thus for either order,
\begin{equation}\label{eqn:monogamy_direction_norm}
    \norm{R^R}_\infty=\frac1d+\lambda_{\max}(Q)-\lambda_{\min}(Q).
\end{equation}
Both marginals equal $\pi$, so Theorem~\ref{thm:directed_QSOT_charac} permits a directed realization precisely when this norm is at most $1/d$. This happens exactly when $Q$ is scalar. Equivalently, $R$ is Hermitian, since $R-R^\dag=2[\swap,Q\otimes\mds{1}]$. In that case $R=\swap/d$ is bidirected, whereas every other allowed $R$ requires a mixture of directions, including when memory is available in each realization. The last subsection constructs tripartite states attaining every allowed $R$.

For general maximally entangled marginals, write
\begin{equation}
    \rho_{AB}=(\mds{1}\otimes V)\Phi(\mds{1}\otimes V^\dag),
    \qquad
    \rho_{AC}=(\mds{1}\otimes W)\Phi(\mds{1}\otimes W^\dag).
\end{equation}
Undoing the basis changes gives $\rho_{BC}=\cU\star_L P_B+\cU\star_R Q_B$, with $U=WV^\dag$, $P_B=VPV^\dag$, and $Q_B=VQV^\dag$. Here the products are extended linearly to subnormalized inputs. By the product identity in the \EMref{EM:QSOT_products}, the right product $\cU\star_R Q_B$ equals $\cU^{-1}\star_L Q_C$, where $Q_C=\cU(Q_B)$. With $p=\Tr P_B$, write $P_B=p\,\sigma_B$ and $Q_C=(1-p)\,\tau_C$, taking any density operator for a term of weight zero. Then $P_B+Q_B=\pi_B$ gives the input constraint $p\,\sigma_B+(1-p)\cU^{-1}(\tau_C)=\pi_B$ of Theorem~\ref{thm:monogamy}, and Eq.~\eqref{eqn:canonical_monogamy_hermitian} gives Eq.~\eqref{eqn:monogamy_hermitian_part}. For maximally mixed input the left, right, and FP products coincide, and $\cU\star_L\pi_B=\cU^{-1}\star_L\pi_C$. Finally, for the qubit singlet example we can take $V=W$. Both orders then give $\Tr[(M_B\otimes M_C)\rho_{BC}]=1$ for $M=X,Y,Z$ since $M^2=\mds{1}$. The spatial bound follows from $\sum_M M_B\otimes M_C=2\swap_{BC}-\mds{1}_{BC}$, whose largest eigenvalue is one.
\end{proof}

\subsection{The stronger conclusion for causal states}\label{SM:causal_monogamy}
\begin{proof}
Work in the canonical bases and decompose $\rho_{ABC}=\sum_i p_i\sigma^{(i)}_{ABC}$ into directed spacetime states of positive weight. For each summand, choose a realization in a definite temporal order and call it a \emph{history}. Purify each initial state to $\ket{\psi_i}$ and dilate the channels to unitaries, retaining the environments. If $U_{\ell,i}$ is the cumulative evolution to event $\ell$, its Heisenberg operators $\widehat X_{\ell,i}=U_{\ell,i}^\dag(X_\ell\otimes\mds{1})U_{\ell,i}$ preserve products and adjoints. In each history the later operator appears on the left by Eq.~\eqref{eqn:left_product_pairing}.

For Hermitian $X$ and $\ell=B,C$, the real part of the two-event correlator is independent of the order of the Heisenberg operators. Summing the squared differences over histories therefore gives
\begin{equation}
    \sum_i p_i\norm{(\widehat X_{\ell,i}-\widehat{X^{\T}}_{A,i})\ket{\psi_i}}^2
    =\frac{2}{d}\Tr[X^2]-2\Re\Tr[(X^{\T}\otimes X)\Phi]=0.
\end{equation}
Hence every squared norm vanishes. Dropping the history index $i$ and extending by complex linearity, we have for every $X$
\begin{equation}\label{eqn:monogamy_vector_identity}
    \widehat X_B\ket{\psi}=\widehat{X^{\T}}_A\ket{\psi}=\widehat X_C\ket{\psi}.
\end{equation}
In each history the inner product of the vectors for $X$ and $Y$ thus gives $\Tr[\sigma_B X^\dag Y]=\Tr[\sigma_A^{\T}YX^\dag]$. Setting $Y=\mds{1}$ yields $\sigma_B=\sigma_A^{\T}$, so $\Tr[\sigma_B[X^\dag,Y]]=0$ for all $X,Y$. Hence $\sigma_B$ commutes with every matrix and equals $\pi$. The same holds for $C$.

For Hermitian $Y$ on $B$ and $Z$ on $C$, Eq.~\eqref{eqn:monogamy_vector_identity} gives $\bra{\psi}\widehat Z_C\widehat Y_B\ket{\psi}=\bra{\psi}\widehat Z_B\widehat Y_B\ket{\psi}=\Tr[ZY]/d$. Reversing the order of the two Heisenberg operators gives its complex conjugate, again $\Tr[ZY]/d$ since $Y$ and $Z$ are Hermitian. Thus every summand has $BC$ marginal $\swap/d$, and so does their mixture. The inverse basis changes send this marginal to $\cU\star_L\pi_B$.
\end{proof}

\subsection{Sharpness and acausal examples}\label{SM:monogamy_sharpness}
For $d\geq2$ every allowed $BC$ marginal occurs even when the full state is acausal. In the trivial case $d=1$ the only tripartite state is the scalar one and is causal.

Every marginal in Eq.~\eqref{eqn:canonical_monogamy_form} is realized. Given $P,Q\geq O$ with $P+Q=\pi$, define a tripartite operator $\Omega_{P,Q}$ by its three-event correlators
\begin{equation}\label{eqn:acausal_monogamy_family}
    \Tr[(X\otimes Y\otimes Z)\Omega_{P,Q}]
    =\Tr[QX^{\T}YZ]+\Tr[PX^{\T}ZY].
\end{equation}
The multilinear functional uniquely specifies $\Omega_{P,Q}$. For product unitaries, $X^{\T}YZ$ and $X^{\T}ZY$ are unitary, so the two traces on the right-hand side of Eq.~\eqref{eqn:acausal_monogamy_family} have moduli at most $\Tr Q$ and $\Tr P$, respectively. The triangle inequality then bounds the modulus of the correlator by $\Tr(P+Q)=1$, with equality for three identities. Thus $\Omega_{P,Q}$ is a spacetime state. Setting $Y$ or $Z$ to the identity gives the two marginals $\Phi$, while setting $X$ to the identity gives Eq.~\eqref{eqn:canonical_monogamy_form}. At $P=Q=\pi/2$ the two orderings of $Y$ and $Z$ carry equal weight, and $\Omega_{P,Q}$ is the trace-one normalization of the Choi matrix in Appendix~D of Ref.~\cite{ParzygnatFullwoodBuscemiChiribella2024VirtualBroadcasting}. Local basis changes realize Eq.~\eqref{eqn:universal_monogamy} in full generality. If $Q$ is nonscalar, $R=\swap/d+[\swap,Q\otimes\mds{1}]$ is non-Hermitian, and the conclusion of Theorem~\ref{thm:monogamy} for causal triples certifies that $\Omega_{P,Q}$ is acausal.

For the remaining marginal $\swap/d$, choose a two-dimensional subspace and let $X,Z$ be its real Pauli matrices extended by zero on the orthogonal complement. Set $Q=\pi/2+sZ$, $P=\pi/2-sZ$, with $0<|s|\leq1/(2d)$, and take
\begin{equation}
    \Xi_s:=\frac{\Omega_{P,Q}+\Omega_{P,Q}^\dag}{2}.
\end{equation}
Adjoints and convex mixtures preserve spacetime states. Thus $\Xi_s$ is Hermitian with marginals $\Phi_{AB},\Phi_{AC}$ and $\swap_{BC}/d$. Since $X^2Z=Z$ and $XZX=-Z$, Eq.~\eqref{eqn:acausal_monogamy_family} gives
\begin{equation}\label{eqn:hermitian_acausal_monogamy_witness}
    \Tr[(X\otimes X\otimes Z)\Xi_s]=4s\ne0.
\end{equation}
Choose a history for each summand of a putative causal decomposition. In each history, Eq.~\eqref{eqn:monogamy_vector_identity} replaces the operators on the bra and ket by their counterparts at the middle event. The matrices $X,Z$ are real symmetric, and the marginal at the middle event is $\pi$. The $X\otimes X\otimes Z$ correlator in that history is therefore the normalized trace of an ordering of $X,X,Z$, which vanishes. The same holds for any causal mixture. Hence Eq.~\eqref{eqn:hermitian_acausal_monogamy_witness} proves that $\Xi_s$ is acausal even though its $BC$ marginal is the state of a single unitary.

\raggedbottom
\newpage
\section{Frequently asked questions}\label{SM:faq}

\begin{faq}[cartoon=5.6cm]{What is the significance of the non-Hermiticity of a spacetime state?}
A density operator is Hermitian because it assigns real expectation values to observables. The interferometer, however, measures the complex interference term of Eq.~\eqref{eqn:interference_term}, whose modulus and argument are the visibility and the phase offset of a fringe. When the events coexist, the two insertions commute and the state is the ordinary density operator. When one event follows the other, they need not commute. For the identity channel and Hermitian unitaries $V$ and $W$, for example, the imaginary part of the interference term is the expectation value of $[W,V]/(2i)$. The anti-Hermitian part of a spacetime state thus records how successive insertions fail to commute, and it is as measurable as the Hermitian part. Several conclusions of the main text rest on it, such as the memory certified by the non-Hermitian coherence of Eq.~\eqref{eqn:t_family} and the witness of Eq.~\eqref{eqn:classical_record_witness}. Each single-event marginal is still a density operator.
\tcblower
\faqcartoon{%
    \includegraphics{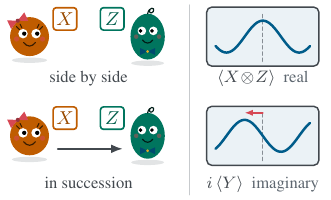}}
\end{faq}

\begin{faq}{How is the spacetime state related to pseudo-density operators and two-time states?}
Although pseudo-density operators and two-time states were proposed independently, their connections to spacetime states have recently drawn attention~\cite{LiuEtAl2024Unification,FullwoodParzygnat2024OperatorRepresentation,LieKwon2025Interferometry,Fullwood2026SpacetimeStates}. A pseudo-density operator collects the correlators of Pauli observables~\cite{FitzsimonsJonesVedral2015PDM}. For a qubit prepared in $\rho$ and evolving under a channel $\cE$, sequential projective Pauli measurements give $\cE\star_{FP}\rho$~\cite{HorsmanEtAl2017StateOverTime,LiuQiuDahlstenVedral2025LightTouch}, the Hermitian part of $\rho_{AB}=\cE\star_L\rho$ (\EMref{EM:QSOT_products}). The interferometer also measures the imaginary parts of the corresponding correlators. The connection to two-time states is through weak measurements between preparation and postselection~\cite{AharonovBergmannLebowitz1964TimeSymmetry,AharonovEtAl2009MultipleTimeStates}. If an effect $\Pi$ is postselected at $B$, the same left product gives the weak value of an observable $X$ at $A$ as $\Tr[(X\otimes\Pi)\rho_{AB}]/\Tr[(\mds{1}\otimes\Pi)\rho_{AB}]$.

\faqbeside{5.6cm}{These connections have a common origin. When a process underlies the events, its shadow governs the first-order change in the probability of an outcome coherently close to the trivial tester, which leaves both events undisturbed (\SMref{SM:shadow_map}). The interferometer reads this response exactly because normalization fixes the quadratic term for unitary insertions. A light-touch observable squares to a multiple of the identity~\cite{FullwoodParzygnat2024OperatorRepresentation}, so the quadratic terms cancel in its outcome-weighted L\"uders update. Its two-event correlator thus depends only on the Hermitian part of the shadow. A weak measurement yields the first-order response when higher orders in the coupling are negligible. Thus the same spacetime state describes any probe sensitive only to this coherent first-order response.}{\faqcartoon{%
    \includegraphics{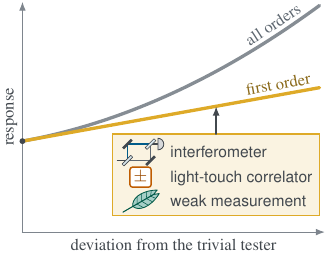}}}

However, a pseudo-density operator, as a table of correlators, does not specify how they are measured. Measuring a Pauli product jointly or qubit by qubit can leave different states between the two times~\cite{LiuQiuDahlstenVedral2025LightTouch}. The correspondence with the FP product presupposes the L\"uders update rule.
\end{faq}

\begin{faq}{Why are pseudo-density operators Hermitian when some spacetime states are not?}
The two differ in what they assume about the direction of time. In our view, the pseudo-density operator presupposes a fundamental time-reversal symmetry. There can be several kinds of time-reversal symmetry, and the one meant here lies at a more fundamental level. That is, it is assumed that, apart from examining the correlators, there is inherently no way of finding out which of the events came first. This is why inferring the causal relation from a pseudo-density operator has been treated as an important problem~\cite{LiuQiuDahlstenVedral2025LightTouch,LiuChenDahlsten2024ArrowOfTime}. The time-reversal symmetry examined in those works, a property of particular data or of the boundary conditions behind them, is one level less fundamental than the one meant here.

\faqbeside{5.6cm}{By contrast, the time reversal discussed in Ref.~\cite{LieKwon2025Interferometry} is of the more fundamental kind. It is assumed there that, in certain situations, the order of the events can already be settled even if no measurement is made, as when a temporal reference frame is available. In the macroscopic world, for instance, yesterday and today are fundamentally distinct without reference to any probability distribution defined on them. The forward and backward evolutions are then described by the left and right products (\EMref{EM:QSOT_products}), and the state need not be Hermitian. Of course, the claim is that the order can be settled, not that it always is. Without temporal reference frame, the two directions may well be indistinguishable, and the state is then their even mixture, which is Hermitian. This is why the FP product is introduced, and why its agreement with the pseudo-density operator in such a situation is natural. Definition~\ref{def:interfero_state} covers both situations, since it presupposes neither a temporal order of the events nor a channel between them.}{\faqcartoon{%
    \includegraphics{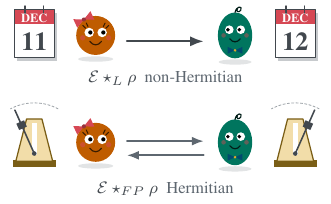}}}
\end{faq}

\begin{faq}{Does the pseudo-density operator still agree with the FP product for three or more events?}
\faqbeside*{5.6cm}{It does, provided the FP product is extended step by step. A Markovian sequence of $n$ events has $n-1$ steps. Under time-reversal symmetry each step can be taken toward the future or toward the past, that is, with the left or with the right product. The sequence thus branches at every step into the $2^{n-1}$ operators $\cE_{n-1}\star_{s_{n-1}}(\cdots(\cE_1\star_{s_1}\rho))$ with $s_k\in\{L,R\}$. Consequently the FP product has many extensions to $n$ events. Their number grows exponentially with $n$~\cite{LieFullwood2025MultipartiteQSOT}, and the known ones are mixtures of these branches, which differ in how many of them they admit~\cite{LieFullwood2025MultipartiteQSOT,JiaXiao2026SpatiotemporalEntanglement}. Two extensions are natural. If the direction is left open independently at every step, the mixture assigns equal weight to every branch. This is the iterated FP product, with $\star_{FP}$ at every step. It is the extension singled out by linearity in the initial state and quantum conditionability~\cite{LieFullwood2025MultipartiteQSOT}, and it is the pseudo-density operator (PDO) of sequential L\"uders measurements at any number of events~\cite{LiuQiuDahlstenVedral2025LightTouch,Fullwood2025QuantumDynamicsPDM,JiaXiao2026SpatiotemporalEntanglement}. If the direction is instead left open only once, for the sequence as a whole, the mixture contains only the fully forward and the fully backward branches. This is the even mixture of two oppositely directed states, the Markovian state of Eq.~\eqref{eqn:multipartite_extension} and its adjoint. The two extensions coincide for two events and differ from three events on.}{\faqcartoon{%
    \includegraphics{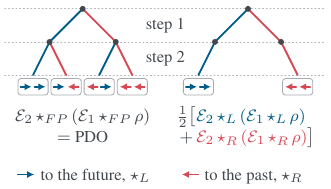}}}

Beyond two times, the pseudo-density operator has been reported to depart from the Margenau--Hill state, which for two events is the FP product~\cite{JiaModiKaszlikowski2026TemporalKD}. This is, however, a consequence of the extension chosen there and not a limit of the correspondence. The Margenau--Hill state of that work is the Hermitian part of the Kirkwood--Dirac state, which here is the Markovian state of Eq.~\eqref{eqn:multipartite_extension}, and thus the second of the two extensions above. Compared with the first, which conditionability singles out, the pseudo-density operator remains an FP product at any number of events. The reported departure is therefore one between two extensions of the FP product, not between the FP product and the pseudo-density operator.

Operationally, the two extensions differ in whether the events share a control. A single control that passes all the events fixes one direction for the whole sequence, and its fringes give one of the two oppositely directed states. A projective measurement of a light-touch observable $O$, normalized so that $O^2=\mds{1}$, is instead an interferometric test of one event alone, since the Kraus operators $(\mds{1}\pm O)/2$ of an interferometer with the insertion $O$ are the projectors of $O$. Sequential measurements thus use one control per event and leave the direction of every step open independently. From three events on, the second-order terms that reduce to first order in a two-event correlator survive as the branches of mixed direction, and the pseudo-density operator is no longer the even mixture of the two oppositely directed states.
\end{faq}

\begin{faq}{How should the names ``spacetime state'' and ``pseudo-density operator'' be used?}
\faqbeside*{5.6cm}{It is somewhat regrettable that the communities studying pseudo-density operators and spacetime states have remained apart from each other, so that terms have proliferated. The left product alone appears as the Kirkwood--Dirac state over time~\cite{Fullwood2026SpacetimeStates}, as the spacetime state of unitary dynamics~\cite{DiazMateraRossignoli2025PathIntegrals,DiazRossignoli2026SpacetimeQM}, and, up to an adjoint, as the spacetime density matrix~\cite{MilekhinAdamskaPreskill2025EntanglementInTime,Guo2026SpacetimeDensityMatrix} (\EMref{EM:QSOT_products}). Our suggestion to researchers in these fields is the following. A quantum state and a density operator are often identified although, strictly speaking, they are different things. In the same way, the abstract quantum state on a set of events could from now on be called the spacetime state, and its operator representation the pseudo-density operator. This would require redefining the pseudo-density operator through the first-order response of quantum experiments instead of through correlators, and admitting non-Hermitian pseudo-density operators. For three or more events, the redefined operator would also differ from the present one in its Hermitian part, as the preceding answer shows. In this paper the two are not yet distinguished, and ``spacetime state'' also denotes the operator (Definition~\ref{def:interfero_state}).}{\faqcartoon{%
    \includegraphics[trim=0 0 14459sp 13373sp]{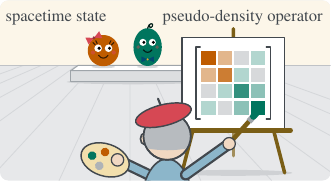}}}

Of course, there are also states over time in the line of Leifer and Spekkens, which are not linear in the initial state~\cite{Leifer2006QuantumDynamicsConditionalProbability,LeiferSpekkens2013CausallyNeutral} and are important in the study of the Petz recovery map~\cite{ParzygnatFullwood2023BayesRules}. In the study of spacetime states, however, the canonical status of the state-linear construction appears to have been sufficiently established by Refs.~\cite{LieNg2024QSOTUnique,LieFullwood2025MultipartiteQSOT,ParzygnatFullwoodBuscemiChiribella2024VirtualBroadcasting,LieKwon2025Interferometry,FullwoodParzygnat2024OperatorRepresentation}.
\end{faq}

\begin{faq}{Does the acausality of a spacetime state imply indefinite causal order?}
\faqbeside*{5.6cm}{No. Causal nonseparability is a property of a process, which specifies the response to arbitrary local instruments. However, the shadow map is a linear projection that discards part of the process and outputs a spacetime state. Hence, while an acausal shadow certifies that its process is causally nonseparable (\SMref{SM:ordered_shadows}), the converse fails. For instance, the Oreshkov--Costa--Brukner process violates a causal inequality, yet its shadow is bidirected (\SMref{SM:shadow_map}). Moreover, a spacetime state need not be the shadow of any process. The acausal states $\zeta^{(t)}$ with $|t|>t_{\rm ps}$ have no process behind them, so that no statement about the causal order of a process applies to them (\SMref{SM:acausal_shadow}).}{\faqcartoon[A process with no definite order can still cast a causal shadow.]{%
    \includegraphics[trim=0 0 14459sp 13373sp]{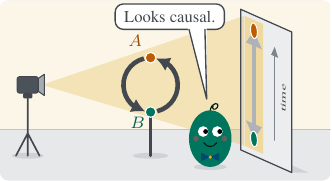}}}

What does the spacetime state offer in return for the discarded information? It is determined by the fringes alone, without the response to every instrument that a process matrix requires. Compatibility with a temporal order and the need for memory are then decided directly from these data. For a specified order this takes the positivity test of a single block matrix, where a search over ordered combs ranges over a larger matrix that includes responses the data leave undetermined (\SMref{SM:reconstruction_cost}).
\end{faq}

\begin{faq}[cartoon=5.6cm]{How can a single control probe two events at spacelike separation?}
The control need not be a single carrier. For two spatially distributed carriers the logical arm states can be encoded as $\ket{00}$ and $\ket{11}$. Each laboratory then controls its insertion with its own carrier. Bringing the carriers together in their common future and undoing the encoding returns the arm label to a single qubit for the $\ket{\pm}$ measurement. In this geometry there is also a local readout. With a shared phase reference, measuring both carriers in the $\ket{\pm}$ basis and multiplying the recorded signs gives the same outcome statistics (\SMref{SM:shadow_map}).
\tcblower
\faqcartoon{%
    \includegraphics{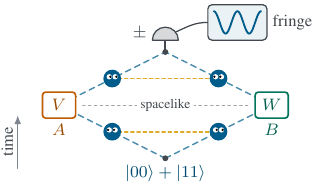}}
\end{faq}

\begin{faq}[cartoon=5.6cm]{Other works find no causal explanation for a Bell pair. Why is every ordinary density operator bidirected here, and what does the directional test then establish?}
Either member of the pair can be held for the later event (\EMref{EM:common_past}). Even a Bell pair therefore gives the same interference terms when probed successively as at spacelike separation. However, requiring a channel on the observed input alone to reproduce those terms under a fixed QSOT product imposes a further condition~\cite{SongParzygnat2025BipartiteCausalExplanation}. A Bell pair fails it even when such realizations are mixed by a shared classical label~\cite{HoogstederRiera2026ConeHierarchies}. Directedness is therefore compatibility with a temporal order and not evidence that one event influenced the other. Passing the $A\to B$ test shows that some preparation and evolution with $A$ first, possibly with memory, reproduces the fringes. The informative outcome is a failure, which excludes the proposed order for every channel and every initial environment.
\tcblower
\faqcartoon{%
    \includegraphics{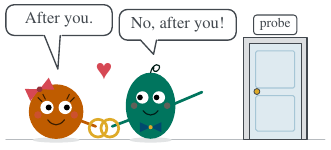}}
\end{faq}

\begin{faq}{Does the directional test depend on the bases chosen for the reshuffling?}
No. In Eq.~\eqref{eqn:reshuffling}, only the complex conjugation on the unprimed factors $A$ and $B$ depends on the chosen bases. Passing to other bases therefore multiplies $\rho^R_{AB}$ by a unitary on $A$ from the left and by a unitary on $B$ from the right. The block matrix of Eq.~\eqref{eqn:block_positivity} then changes by a unitary congruence that leaves its diagonal blocks unchanged, since these carry the identity on $A$ and on $B$. Hence its positivity does not depend on the bases, as it must not, because Theorem~\ref{thm:directed_QSOT_charac} characterizes the existence of a realization, which refers to no basis.
\end{faq}

\begin{faq}{Does the test tell us whether the actual process used memory?}
For a compatible temporal order, failure of the test for an initially independent environment [Eq.~\eqref{eqn:memoryless_compatibility}] shows that every realization in that order requires memory. If the test succeeds, a memoryless realization exists, but the actual process may still have used memory. Further interventions can distinguish processes with the same fringes~\cite{PollockEtAl2018NonMarkovian,MilzModi2021QuantumStochasticProcesses}.
\end{faq}

\begin{faq}{If some spacetime states cannot be realized by any process, in what sense are they states?}
The operational starting point is a set of tests and their outcome probabilities. For a single event, normalization and consistency of all interferometric tests already imply positivity of the density operator. At two events the accessible insertions are products of local unitaries. Consistency of their fringes defines a larger set of normalized operators. A specific experiment described by a process matrix always gives a member of the shadow subset. The extension problem asks whether there exists a process matrix that reproduces all the assigned fringes and gives valid probabilities for arbitrary local quantum instruments. At $t=0.867$ the obstruction to such an extension persists even after all tests with shared entanglement have been passed. The larger state space therefore distinguishes two physical consistency requirements, as shown in Fig.~\ref{fig:state-classification}.
\end{faq}

\begin{faq}{Is a spacetime state with no process behind it a mere mathematical artifact?}
In our view it is a state in its own right, a snapshot of the correlations accessible to interferometry for a given set of events. A process matrix assigns probabilities to pairs of local operations independently of the instruments to which they belong~\cite{OreshkovCostaBrukner2012NoCausalOrder}. Even if a source varies the process from run to run, its average still gives a single process matrix provided the choice is independent of the probes.

\faqbeside{5.6cm}{Suppose, however, that the source chooses its preparation according to the probes, a form of superdeterminism~\cite{HossenfelderPalmer2020RethinkingSuperdeterminism}. We may call such a source a ``metaprocess.'' For probes on two qubits alone, it can reproduce each fringe of any spacetime state by choosing a pure input and a unitary evolution for that pair of probes (\SMref{SM:probe_dependent}). An incomplete state assigns an invalid probability to at least one test with shared entanglement. For a complete state, reproducing all such fringes with a metaprocess would require a further construction. A painter can match the shade on each wall even when no single solid casts them all.}{\faqcartoon[Both shades give valid fringes even with shared entanglement. Only one is the shadow of a process.]{%
    \includegraphics[trim=0 0 14459sp 0]{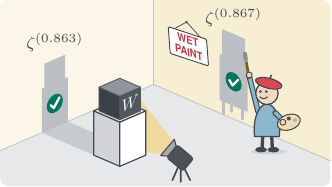}}}
\end{faq}

\begin{faq}[cartoon=5.6cm]{Does any message from $A$ to $B$ make the two events temporally entangled?}
Not every message does, but a message can. Separability asks whether a source in the common past could reproduce the fringes with shared randomness and no communication between the events (\EMref{EM:common_past}). A message from $A$ to $B$ is itself a temporal correlation, so it counts as a resource here, just as a quantum channel between two laboratories would in the spatial theory. Whether it entangles the events depends on what is sent. If a system prepared in a state $\rho$ is measured and only the outcome is forwarded, the record is separable from the input exactly when $\rho$ commutes with every effect of the measurement (\SMref{SM:classical_record}). A bit copied in the basis in which $\rho$ is diagonal, for example, gives the separable state $\sum_x p_x\dyad{x}_A\otimes\dyad{x}_B$ however strong the correlation. By contrast, the identity channel entangles its input and output for every input, since $\id\star_L\rho=(\rho_A\otimes\mds{1}_B)\swap_{AB}$ is never a positive operator. Conversely, a Bell pair distributed from the common past is entangled with no message at all. Temporal entanglement thus marks correlations that no shared randomness can reproduce, as spatial entanglement does, and not the mere presence of signaling.
\tcblower
\faqcartoon[What matters is whether shared dice could fake it.]{%
    \includegraphics{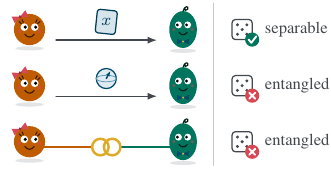}}
\end{faq}

\begin{faq}[cartoon=5.6cm]{How can the interferometer probe a classical event, which cannot be placed in a superposition?}
The interferometer prepares its control in a superposition of the two arms and lets the classical value set the phase of the probe arm. In that arm, applying a unitary diagonal in the basis of classical values produces exactly this phase shift. Control and target thus exchange their roles, while the fringe remains that of the diagonal unitary inserted at the event. Such unitaries are also all that is needed, since a classical event has only diagonal states, which they determine completely (\SMref{SM:classical_probe}). In Eq.~\eqref{eqn:classical_record_witness}, for example, $Z_B$ changes the sign of the probe arm when the record is $1$.
\tcblower
\faqcartoon[The recorded value sets the phase shift.]{%
    \includegraphics{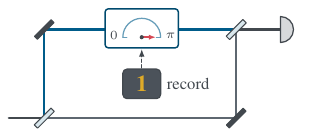}}
\end{faq}

\begin{faq}{How can the classical record of an entanglement-breaking measurement be temporally entangled with its input?}
A classical measurement record has a definite value $x$ in each run. If shared randomness could reproduce its correlations with the earlier quantum input, one could draw $x$ in advance and prepare the input accordingly (\EMref{EM:common_past}). The block of the spacetime state labeled by $x$ would then be a density operator weighted by the probability of $x$. For a measurement on an input $\rho$, this block is $\rho M_x$, where $M_x$ is the effect for outcome $x$. When $\rho$ commutes with every effect, the blocks are positive and give just such a preparation. If even one effect fails to commute with $\rho$, its block is non-Hermitian. No preparation by shared randomness can then reproduce all the fringes, so the classical record is temporally entangled with the input (\SMref{SM:classical_record}).

This does not conflict with the entanglement-breaking property of the measurement, which concerns the \emph{output} of the channel together with a reference initially entangled with its input. The two events tested here are, however, the input itself and the later record. A phase conditioned on the record can interfere with an insertion made before the measurement, including one that does not commute with the measured observable. In Eq.~\eqref{eqn:classical_record_witness}, the imaginary part of the $Y_A\otimes Z_B$ correlator distinguishes the experiment from every preparation by a shared random label. Dephasing the input $\dyad{+}$ in the measurement basis before the earlier insertion removes that imaginary part and gives the spacetime state $(\dyad{00}+\dyad{11})/2$. The record is classical in both experiments.
\end{faq}

\begin{faq}[cartoon=5.6cm]{Does spacetime monogamy establish that the two remaining events belong to the same particle?}
The inference concerns their observable correlations. A familiar way to realize the causal case is to prepare a maximally entangled pair, observe one member at $A$, and probe its partner twice, at $B$ and at $C$, with a unitary evolution in between. However, a perfect transfer of the partner's state to a different carrier gives the same fringes. The theorem thus fixes the effective unitary relation without distinguishing these implementations. When the triple may be acausal, a non-Hermitian $BC$ marginal requires a mixture of opposite temporal directions. Even a Hermitian $BC$ marginal can coexist with acausality detectable only in a three-event correlator (\SMref{SM:monogamy_sharpness}).
\tcblower
\faqcartoon{%
    \includegraphics[trim=0 0 67084sp 0]{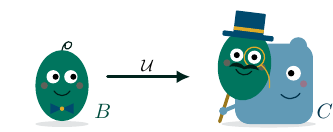}}
\end{faq}

\begin{faq}{Which conclusions can be tested without assuming experimental data are exact?}
The imaginary part of the correlator in Eq.~\eqref{eqn:classical_record_witness} vanishes on the entire separable set, and the witness of Eq.~\eqref{eqn:tight_causal_witness} bounds a measured coherence for the entire causal set. A violation exceeding the uncertainty in the respective correlators can therefore exclude the corresponding class. For a reconstruction one can instead ask whether any state in a confidence region for the data passes the compatibility test. However, the monogamy theorem assumes exactly pure maximally entangled marginals. Applying a quantitative version to near-maximal entanglement would require a stability bound.
\end{faq}

\end{document}